\documentclass[11pt,letterpaper]{article}

\usepackage{amsmath, amsfonts,amsthm}
\IfFileExists{dsfont.sty}{\usepackage{dsfont}}{}
\IfFileExists{bbm.sty}{\usepackage{bbm}}{}

\usepackage[english]{babel}
\IfFileExists{ulem.sty}{\usepackage[normalem]{ulem}}{}

\usepackage{latexsym,amssymb,graphicx}
\usepackage{verbatim}
\usepackage{mathrsfs}
\usepackage{epsfig}

\usepackage{xcolor}
\usepackage{tikz}
\usepackage{pgfplots}
\usepgfplotslibrary{fillbetween}

\usepackage{url}
\usepackage{bm}
\usepackage[numbers]{natbib}

\usepackage[colorlinks,linkcolor=blue,citecolor=blue,anchorcolor=blue]{hyperref}

\usepackage{comment}

\newtheorem{theorem}{Theorem}[section]

\newtheorem{lemma}[theorem]{Lemma}
\newtheorem{proposition}[theorem]{Proposition}

\newtheorem{definition}[theorem]{Definition}

\theoremstyle{remark}
\newtheorem*{proofidea}{Remark}
\theoremstyle{plain}

\numberwithin{equation}{section}

\definecolor{Red}{rgb}{1.00, 0.00, 0.00}

\definecolor{DRed}{rgb}{0.5, 0.00, 0.00}

\definecolor{Blue}{rgb}{0.00, 0.00, 1.00}

\definecolor{Green}{rgb}{0.0, 0.4, 0.0}

\definecolor{Gray}{rgb}{0.7421875,0.7421875,0.7421875}

\definecolor{mycolor1}{rgb}{0.00000,0.44700,0.74100}%
\definecolor{mycolor2}{rgb}{0.85000,0.32500,0.09800}%
\definecolor{mycolor3}{rgb}{0.92900,0.69400,0.12500}%
\definecolor{mycolor4}{rgb}{0.49400,0.18400,0.55600}%
\definecolor{mycolor5}{rgb}{0.46600,0.67400,0.18800}%
\definecolor{mycolor6}{rgb}{0.00000,1.00000,1.00000}%

\allowdisplaybreaks[4]
\pgfplotsset{compat=newest}

\def\beq{\begin{eqnarray}}
\def\eeq{\end{eqnarray}}
\def\be*{\begin{eqnarray*}}
\def\ee*{\end{eqnarray*}}

\def \P{\mathbb{P}}
\def \Q{\mathbb{Q}}

\def \m {\mu}

\def\P{\mathbb{P}}

\def\namedlabel#1#2{\begingroup
	#2%
	\def\@currentlabel{#2}%
	\phantomsection\label{#1}\endgroup
}

\def \1 {{\mathbf 1}}

\title{\Large \bf
Continuous-time informed trading with a back-runner: transaction costs restore Nash
}
\date{\vspace{-5ex}}

\author{Shuoqing Deng
\thanks{
{\small The Hong Kong University of Science and Technology, Department of Mathematics (masdeng@ust.hk). S. Deng is supported by Hong Kong RGC Early Career Scheme (ECS) Grant No. 26307125. }}%
\and
Xihao He
\thanks{
{\small University of Southern California, Department of Mathematics (xihaohe@usc.edu). }}%
\and
Zhichao Luo
\thanks{
{\small The Hong Kong University of Science and Technology, Department of Mathematics\newline (zluoav@connect.ust.hk). }}%
\and
Tianyang Nie
\thanks{
{\small Shandong University, School of Mathematics (nietianyang@sdu.edu.cn). }}%
}

\begin{document}

\maketitle

\begin{abstract}
We study a Kyle--Back model in which an additional back-runner privately observes a noisy signal of the informed trader's orders, initialized by \cite{YangZhu20} in the discrete-time context. In \cite{DengHeLuoWang26}, it is shown that straightforward extension to continuous time admits no classical linear-Gaussian equilibrium. In this paper, we prove that when both traders incur quadratic trading costs, the equilibrium can be restored for sufficiently weak private signals. The equilibrium construction leads to a coupled system of forward and backward ordinary differential equations, which admits a regular solution for any positive signal precision and a unique one for sufficiently weak signals. This equilibrium leads to similar and interesting financial interpretations as \cite{YangZhu20}: in a weak-signal regime, greater signal precision slows price discovery at the outset but makes the terminal price more informative.  When the precision is small, we can show that a lower trading cost coefficient increases the back-runner's expected net profit but reduces its informational advantage at maturity.


%
%
\vspace{0.2 cm}
\end{abstract}

\section{Introduction}
\label{sec:introduction}

In the Kyle--Back model, an informed trader knows the fundamental
value of an asset and trades strategically to maximize expected
profit. The market maker observes only the aggregate order flow,
which combines informed and noise orders, and sets the price equal
to the conditional expectation of the fundamental value given this
order flow. By concealing informed orders, noise trading allows the
informed trader to exploit private information gradually. Kyle
\cite{Kyle85} studies this problem in a sequence of auctions, and
Back \cite{Back92} develops the continuous-time model for general
distributions of the fundamental value.

One line of research examines how risk aversion affects the
Kyle--Back equilibrium. The informed trader is risk averse in
\cite{Cho03,BoseEkren23}, whereas \c{C}etin and Danilova
\cite{CetinDanilova16} allow for risk-averse market makers. In \cite{DengLuoWang26}, we consider an informed
trader with dynamic mean--variance preferences, which lead to a
time-inconsistent trading problem. Other extensions allow for
stochastic liquidity
\cite{CollinDufresneFos16,EkrenMostowskiZitkovic25} and a terminal
trading constraint \cite{ChoiKwonLarsen23}. \c{C}etin and Danilova
\cite{CetinDanilova21} examine how the class of admissible
strategies affects the informed trader's optimization problem and
derive necessary conditions for a pricing rule to be consistent with
equilibrium. When several traders receive correlated signals of the
fundamental value, each must also anticipate how quickly the others
will reveal their information through trading
\cite{BackCaoWillard00}.

An informed trader may face competition even from a trader who
initially has no private information about the asset. By observing
some of the informed trader's orders, a competitor may infer whether
the asset is underpriced or overpriced and trade in the same
direction while the informed trader is still buying or selling.
Huddart, Hughes and Levine \cite{HuddartHughesLevine01} show how
public disclosure of past trades affects an insider's strategy.
Brunnermeier \cite{Brunnermeier05} examines the implications of
information leakage for market efficiency. Empirical studies
document the role of brokers in the diffusion of information about
client orders \cite{BarbonEtAl19,DiMaggioEtAl19}. During the
execution of large orders, high-frequency traders may also trade in
the same direction as informed institutions
\cite{vanKervelMenkveld19}.

Yang and Zhu \cite{YangZhu20} introduce back-running into a
two-period Kyle model. Back-runners receive noisy signals of the fundamental investors'
aggregate first-period orders and trade on these signals in the second period.
The fundamental investors anticipate this response when choosing
their first-period orders. In our continuous-time formulation
\cite{DengHeLuoWang26}, the back-runner can trade on information as
it arrives. Without trading costs, the model admits no equilibrium
in the regular linear Gaussian candidate class. Optimality and
rational pricing would require the back-runner to sell when the
estimated fundamental value exceeds the market
price and to buy when the estimate falls below the price.
Either the back-runner earns a negative expected profit or the
candidate strategy pair fails to be admissible.

In this paper, we ask whether a Nash equilibrium can be restored
when both traders incur quadratic trading costs and each maximizes
expected trading profit net of costs. Spreading a given order evenly
over a longer period reduces the cost of execution. As observed in
\cite{DengHeLuoWang26}, the quadratic cost makes the back-runner's
Hamiltonian strictly concave in the trading rate. It remains to
determine whether the two traders' optimal strategies and the market
maker's rational pricing rule can be found simultaneously.

Carr\'e, Collin-Dufresne and Gabriel
\cite{CarreCollinDufresneGabriel22} consider a single auction
with penalties that increase with order size. In continuous time, Barger and Donnelly
\cite{BargerDonnelly21} study temporary price impact, and \c{C}etin
\cite{Cetin25} considers trading penalties for general distributions
of the fundamental value. Neither model yields full revelation at
maturity. Quadratic trading costs also enter the mean-field model of
Armilio, Campi and \c{C}etin \cite{ArmilioCampiCetin26}, where a
large number of informed traders receive correlated private signals.

In our model, the informed trader can influence what the back-runner
learns. The back-runner observes the public order flow and a private
signal whose drift is the informed trader's trading rate. The
informed trader knows the fundamental value but does not observe
this signal. By deviating from the proposed strategy, the informed
trader can alter both the public order flow and the back-runner's
private observations. Applying the same trading rule to these new
observations may lead the back-runner to submit different orders.
The informed trader must account for this response when evaluating a
deviation.

Our contributions are threefold. First, using the filtering results of
\cite{DengHeLuoWang26}, we derive and solve a coupled system of
forward and backward ordinary differential equations for the
coefficients of the linear feedback strategies and the pricing rule. The public and private conditional variances of the
fundamental value evolve forward from a common initial value, while
the two traders' optimality conditions determine the backward
equations and their terminal conditions. We establish a priori bounds and
use the Leray--Schauder degree to prove that the system admits a
regular solution for arbitrary positive trading cost coefficients
and signal precision. Starting from the explicit solution at zero
precision, we combine the implicit function theorem with a
compactness argument to prove uniqueness of the regular solution for
sufficiently weak private signals.

Second, we establish the existence of a market equilibrium for any
given positive trading cost coefficients and sufficiently weak
private signals. We derive an explicit upper bound on signal precision
under which every regular solution yields such an equilibrium. The
back-runner trades actively, and the market price does not fully
reveal the fundamental value at maturity. The verification covers
all admissible unilateral deviations. At any positive signal
precision, the candidate strategies are admissible, pricing is
rational and the back-runner's loss from a deviation has an exact
quadratic representation. In verifying equilibrium, the precision
bound is needed only for the informed trader's optimality. Using the informed trader's
estimate of the back-runner's trading rate, we bound the potential
gain from influencing the back-runner's subsequent orders. For
sufficiently weak signals, a negative quadratic term in the
deviation from the informed trader's feedback rule dominates this
potential gain.

Third, we study how back-running affects price discovery and trading
profits. For sufficiently weak private signals, several findings of
Yang and Zhu \cite[Proposition~7]{YangZhu20} carry over to
continuous time. With equal trading cost coefficients, a more
precise signal induces the informed trader to trade less
aggressively at the outset to preserve future trading profits.
Initial price pressure falls and price discovery slows down. As the
back-runner learns from the informed trader's orders, the
back-runner's own trades also convey information about the
fundamental value to the market maker. Despite the initial slowdown,
the terminal price is more informative when the signal is more
precise. For any positive trading cost coefficients, an increase in
precision within the weak-signal range lowers the informed trader's
expected gross and net profits and raises those of the back-runner.
How fully the back-runner exploits this information also depends on
the cost of trading. At a fixed, sufficiently low positive signal
precision, a lower trading cost coefficient allows the back-runner
to trade more actively and earn a higher expected net profit.
At maturity, however, the back-runner has a smaller
informational advantage over the market.

The paper is organized as follows. Section~\ref{sec:model}
introduces the market model and defines the equilibrium.
Section~\ref{sec:main} presents the equilibrium construction and the
main results. We discuss the financial implications in
Section~\ref{sec:financial} and prove the main results in
Section~\ref{sec:proof}.
Appendices~\ref{app:marginal_value_equations}--%
\ref{app:financial}
contain the derivation of the marginal-value equations, the
regularity analysis of the shooting map and the proofs of the
comparative statics, respectively.

\section{Market model and equilibrium}
\label{sec:model}

\subsection{Market and information}
\label{subsec:market_information}

Consider a continuous-time market over a finite horizon $[0,T]$, with
$T>0$. The market consists of a risk-neutral market maker, an informed
trader, a back-runner, and noise traders. A single risky asset pays a
random value $V$ at time $T$. The informed trader observes $V$ at time
zero. The back-runner has no initial private information about $V$
and learns from a noisy observation of the informed trader's orders.
The market maker observes only aggregate order flow and quotes the
public price.

Let $(\Omega,\mathcal F,\mathbb P)$ be a complete probability space
supporting a random variable $V$ and two standard Brownian motions
$W^Y$ and $W^R$. We assume that $V,W^Y,W^R$ are mutually
independent and that $V\sim\mathcal N(\mu,\Sigma_0)$, where $\mu\in\mathbb R$ and
$\Sigma_0>0$. Let $\mathbb G$ be the completed, right-continuous
filtration generated by $V,W^Y,W^R$, with $V$ included at time zero.
We construct the market processes on $\mathbb G$. The cumulative order submitted by noise traders is $Z_t:=\sigma W_t^Y$, where $\sigma>0$. The informed trader and the back-runner submit orders continuously, with trading rates $\alpha_t$ and $\beta_t$, respectively. Their cumulative orders are $X_t^I:=\int_0^t\alpha_s\,\mathrm ds$ and $X_t^B:=\int_0^t\beta_s\,\mathrm ds$. The aggregate order flow is $Y_t:=X_t^I+X_t^B+Z_t$.

The market maker observes only $Y$. The back-runner additionally observes a private noisy signal $R$ of the informed trader's cumulative orders. For a constant $\sigma_\varepsilon>0$, the observation processes satisfy
\begin{equation}
    \begin{aligned}
        &\mathrm dY_t=(\alpha_t+\beta_t)\,\mathrm dt+\sigma\,\mathrm dW_t^Y,\qquad Y_0=0,\\
        &\mathrm dR_t=\alpha_t\,\mathrm dt+\sigma_\varepsilon\,\mathrm dW_t^R,\qquad R_0=0.
    \end{aligned}
    \label{eq:observations}
\end{equation}
Thus, the back-runner learns about $V$ from the information contained in the informed trader's orders. We denote the private observation precision by $\varepsilon:=\sigma_\varepsilon^{-2}$. A smaller $\varepsilon$ corresponds to a noisier signal.

We write $\sigma(\cdot)$ for the sigma-algebra generated by the
indicated random variables.
Let $\mathbb F^Y=(\mathcal F_t^Y)_{0\leq t\leq T}$ denote the market
maker's information filtration, with raw information
$\sigma(Y_s:0\leq s\leq t)$ at time $t$.
The informed trader observes $V$ and $Y$ and uses
$\mathbb F^I=(\mathcal F_t^I)_{0\leq t\leq T}$, with raw information
$\sigma(V,Y_s:0\leq s\leq t)$.
The back-runner observes $Y$ and $R$ and uses
$\mathbb F^B=(\mathcal F_t^B)_{0\leq t\leq T}$, with raw information
$\sigma(Y_s,R_s:0\leq s\leq t)$.
All observation filtrations are completed
using the null sets of the underlying probability space and are taken
to be right-continuous. At $T$, each participant's information is the
completed sigma-algebra generated by the corresponding observations
through $T$.

\subsection{Pricing and trading profits}
\label{subsec:pricing_trading_profits}

A pricing rule $(H,\lambda)$ determines the quoted price by
\begin{equation}
    P_t=H(t,\xi_t),
    \qquad
    \xi_t:=\int_0^t\lambda(s)\,\mathrm dY_s,
    \label{eq:pricing_rule}
\end{equation}
where $H:[0,T]\times\mathbb R\to\mathbb R$ and
$\lambda:[0,T]\to(0,\infty)$ are deterministic and continuous.

Both strategic traders incur quadratic trading costs.
For possibly different constants $\kappa_I,\kappa_B>0$, trading at
rates $\alpha_t$ and $\beta_t$ incurs costs
$\kappa_I\alpha_t^2/2$ and $\kappa_B\beta_t^2/2$ per unit time,
respectively. Both traders execute their orders at $P_t$ and incur
these costs separately. The costs do not enter the observation
equations \eqref{eq:observations}.

For a given strategy pair $(\alpha,\beta)$, we define the cumulative
net trading profits from zero initial cash and inventory,
valuing $X_t^I$ and $X_t^B$ at $V$ per share, by
\begin{equation}
    \begin{aligned}
        W_t^\alpha
        &:=\int_0^t\left[(V-P_s)\alpha_s-\frac{\kappa_I}{2}\alpha_s^2\right]\mathrm ds,\\
        W_t^\beta
        &:=\int_0^t\left[(V-P_s)\beta_s-\frac{\kappa_B}{2}\beta_s^2\right]\mathrm ds.
    \end{aligned}
    \label{eq:net_profit}
\end{equation}
Here $P$ is generated by \eqref{eq:observations}--\eqref{eq:pricing_rule} under $(\alpha,\beta)$. The wealth notation suppresses the dependence on the opponent's
strategy and the pricing rule $(H,\lambda)$.
Since the back-runner does not observe $V$, $W_t^\beta$ need not
be $\mathcal F_t^B$-measurable for $t<T$.

\subsection{Unilateral deviations and admissible strategies}
\label{subsec:deviations_admissibility}

The trading strategies $\alpha$ and $\beta$ are jointly measurable,
real-valued, nonanticipating functions of time and the respective
observation histories. The resulting trading rates are
$\alpha_t=\alpha(t,V,Y_{[0,t]})$ and
$\beta_t=\beta(t,Y_{[0,t]},R_{[0,t]})$.
Under a unilateral deviation, the opponent's trading rule,
including its internal updates and initial values, and the pricing
rule remain fixed.
If the informed trader deviates, the back-runner applies the original trading rule
to the new histories of $Y$ and $R$.
If the back-runner deviates, the informed trader applies the original trading rule
to $V$ and the new history of $Y$.
The market maker applies $(H,\lambda)$ to the resulting public
order flow.

The following admissibility conditions apply to both candidate
strategy pairs and strategy pairs generated by unilateral deviations.

\begin{definition}
\label{def:admissible_strategies}
For a fixed pricing rule $(H,\lambda)$, a strategy pair
$(\alpha,\beta)$ is admissible if the following conditions hold.
\begin{enumerate}
    \item The observation equations \eqref{eq:observations}, coupled
    with the trading rules and the pricing rule
    \eqref{eq:pricing_rule}, admit a nonexplosive $\mathbb G$-adapted
    strong solution on the given probability space over $[0,T]$,
    with pathwise uniqueness. The resulting trading rate processes
    $(\alpha_t)_{0\leq t\leq T}$ and $(\beta_t)_{0\leq t\leq T}$
    are progressively measurable with respect to $\mathbb F^I$ and
    $\mathbb F^B$, respectively.

    \item The actual trading rates satisfy
    $\mathbb E\int_0^T(\alpha_t^2+\beta_t^2)\,\mathrm dt<\infty$.

    \item The quoted price $P$ defined by \eqref{eq:pricing_rule} satisfies
    $\mathbb E\sup_{0\leq t\leq T}|P_t|^2<\infty$.
\end{enumerate}
\end{definition}

These conditions imply integrability of the quadratic costs.
By the Cauchy--Schwarz inequality, the terminal profits
$W_T^\alpha,W_T^\beta$ defined in \eqref{eq:net_profit}
also belong to $L^1(\Omega)$.

For a fixed back-runner strategy $\beta$, let
$\mathcal A_I(\beta;H,\lambda)$ denote the set of informed
trading strategies $\alpha$ for which $(\alpha,\beta)$ is
admissible under $(H,\lambda)$.
Define $\mathcal A_B(\alpha;H,\lambda)$ analogously for a fixed
informed trading strategy $\alpha$.
These classes include admissible nonlinear and history-dependent
strategies.

\subsection{Market equilibrium}
\label{subsec:market_equilibrium}

A market equilibrium requires optimal trading strategies and rational pricing.
Each trader maximizes expected terminal wealth for a fixed strategy
of the other trader and a fixed pricing rule.
The market maker sets the price equal to the conditional expectation
of the fundamental value given the public order flow.

We denote the maximal expected terminal wealth of each trader by
\begin{equation}
    J_I(\beta;H,\lambda)
    :=\sup_{\alpha\in\mathcal A_I(\beta;H,\lambda)}
    \mathbb E\bigl[W_T^\alpha\bigr],
    \qquad
    J_B(\alpha;H,\lambda)
    :=\sup_{\beta\in\mathcal A_B(\alpha;H,\lambda)}
    \mathbb E\bigl[W_T^\beta\bigr].
    \label{eq:trader_values}
\end{equation}
Both optimization problems are evaluated at time zero over
complete trading rules on $[0,T]$.

For a strategy pair $(\alpha,\beta)$ admissible in the sense of
Definition~\ref{def:admissible_strategies}, a pricing rule
$(H,\lambda)$ is \textit{rational} if
\begin{equation}
    H(t,\xi_t)=\mathbb E[V\mid\mathcal F_t^Y],
    \qquad 0\leq t\leq T,
    \label{eq:rational_pricing}
\end{equation}
almost surely for every $t$. The information contained in $Y$
depends on both traders' strategies, which may in turn depend
on the price inferred from $Y$.

Condition \eqref{eq:rational_pricing} is required under the candidate strategy pair. Under a unilateral deviation, $(H,\lambda)$ remains fixed and is applied to the resulting order flow. The filtering formulas used in the construction are stated in Section~\ref{subsec:filtering_pricing}.

We first define a feedback Nash equilibrium between the two traders.

\begin{definition}
\label{def:feedback_nash}
For a fixed pricing rule $(H,\lambda)$, an admissible pair $(\widehat\alpha,\widehat\beta)$ is a feedback Nash equilibrium if
\begin{equation}
    \mathbb E\bigl[W_T^{\widehat\alpha}\bigr]
    =J_I(\widehat\beta;H,\lambda),
    \qquad
    \mathbb E\bigl[W_T^{\widehat\beta}\bigr]
    =J_B(\widehat\alpha;H,\lambda),
    \label{eq:feedback_nash}
\end{equation}
where $W_T^{\widehat\alpha}$ and $W_T^{\widehat\beta}$ are evaluated
under $(\widehat\alpha,\widehat\beta)$.
\end{definition}

Thus, neither trader can increase expected terminal wealth by
unilaterally changing the entire trading strategy while the other
trader's strategy and the pricing rule remain fixed.
Combining these best-response conditions with rational pricing
leads to the following definition of a market equilibrium.

\begin{definition}
\label{def:market_equilibrium}
A triple $\bigl((H^*,\lambda),\widehat\alpha,\widehat\beta\bigr)$ is called a market equilibrium if $(\widehat\alpha,\widehat\beta)$ is a feedback Nash equilibrium under $(H^*,\lambda)$ in the sense of Definition~\ref{def:feedback_nash}, and rational pricing holds,
\[
    H^*(t,\xi_t^*)=\mathbb E[V\mid\mathcal F_t^{Y^*}],
    \qquad 0\leq t\leq T,
\]
almost surely for every $t$, where $Y^*$ and $R^*$ denote the observation processes generated by \eqref{eq:observations} under $(\widehat\alpha,\widehat\beta)$, and $\xi_t^*:=\int_0^t\lambda(s)\,\mathrm dY_s^*$.
\end{definition}

We impose no terminal full-revelation condition $P_T=V$.

\section{Equilibrium construction and main results}
\label{sec:main}

We seek an equilibrium with linear feedback trading rules
and an affine pricing function.
The filtering results in
\cite[Section~3.2 and Appendix~A]{DengHeLuoWang26}
allow us to formulate the traders'
Hamilton--Jacobi--Bellman (HJB) equations on $[0,T]$.
The resulting optimality conditions, together with rational pricing,
lead to a coupled system of deterministic coefficient equations.

For every $\varepsilon>0$, this system admits a regular solution.
For each such solution, we establish admissibility of the candidate
strategies, rational pricing and optimality of the back-runner's strategy.
For sufficiently small $\varepsilon>0$, we also prove uniqueness of
the regular solution and optimality of the informed trader's strategy.

\subsection{Linear Gaussian ansatz}
\label{subsec:gaussian_feedback}

We seek an equilibrium with an affine pricing function of the form
\begin{equation}
    H(t,\xi)=\mu+\xi,
    \qquad
    \mathrm dP_t=\lambda(t)\,\mathrm dY_t,
    \qquad P_0=\mu.
    \label{eq:linear_price_candidate}
\end{equation}
Under this pricing rule, $\lambda$ measures the instantaneous price pressure.

The informed trader knows the pricing error $V-P_t$. The back-runner does not observe $V$. We seek a feedback rule
based on an estimate $m_t$ and set $q_t:=m_t-P_t$.
Under the candidate strategies, $m_t=\mathbb E[V\mid\mathcal F_t^B]$,
so $q_t$ is the back-runner's conditional expectation of the pricing
error $V-P_t$.
For deterministic functions $A,b\in C([0,T];\mathbb R)$, we consider the feedback rules
\begin{equation}
    \widehat\alpha_t=A(t)(V-P_t),
    \qquad
    \widehat\beta_t=b(t)q_t.
    \label{eq:gaussian_trading_strategies}
\end{equation}

\subsection{Filtering and rational pricing}
\label{subsec:filtering_pricing}

The three market participants face different filtering
problems. The back-runner observes $Y$ and $R$ and estimates
the fundamental value $V$. The informed trader knows $V$
but does not observe $R$. Since the back-runner's orders
affect the price, the informed trader must estimate $q_t$
from $V$ and the public order flow $Y$.
The market maker observes only $Y$ and estimates both
$V$ and the back-runner's conditional mean $m_t$.

We use the filtering formulas in
\cite[Section~3.2]{DengHeLuoWang26}, applying the fixed-horizon
results in \cite[Appendix~A]{DengHeLuoWang26} with $T_0=T$.
The hypotheses of these results are verified for the candidate
strategies and admissible unilateral deviations in
Section~\ref{subsec:verification}.

\paragraph{The back-runner's filter.}
Fix the informed trader's rule
$\widehat\alpha_t=A(t)(V-P_t)$ and the pricing rule
\eqref{eq:linear_price_candidate}, and let
$\beta\in\mathcal A_B(\widehat\alpha;H,\lambda)$.
Under these trading and pricing rules, the observation equations
\eqref{eq:observations} admit a nonexplosive $\mathbb G$-adapted
strong solution and
$\mathbb E\int_0^T\beta_t^2\,\mathrm dt<\infty$ by
Definition~\ref{def:admissible_strategies}.
Set $m_t^\beta:=\mathbb E[V\mid\mathcal F_t^B]$ and
$q_t^\beta:=m_t^\beta-P_t$.
The hidden state $V$ satisfies $\mathrm dV=0$, and the observations
$(Y,R)$ satisfy \eqref{eq:observations} with the fixed rule
$\widehat\alpha_t=A(t)(V-P_t)$ and the chosen $\beta$.
To state the back-runner's filtering equations, define
\begin{equation}
    \chi:=\sigma^{-2}+\varepsilon,
    \qquad
    K(t):=\operatorname{Var}(V\mid\mathcal F_t^B).
    \label{eq:private_filter_parameters}
\end{equation}
The conditional law of $V$ given $\mathcal F_t^B$ is Gaussian
with mean $m_t^\beta$ and deterministic variance $K(t)$ satisfying
\begin{equation}
    K'(t)=-\chi A(t)^2K(t)^2,
    \qquad K(0)=\Sigma_0.
    \label{eq:private_filter_variance}
\end{equation}
Throughout, a prime denotes differentiation with respect to
the argument of a function of one variable.
Define the filtering gains $g$ and $j$ associated with $Y$ and $R$,
respectively, by
\begin{equation}
    g(t):=\frac{K(t)A(t)}{\sigma^2},
    \qquad
    j(t):=\varepsilon K(t)A(t).
    \label{eq:private_filter_gains}
\end{equation}
With $m_0^\beta=\mu$, the conditional mean satisfies
\begin{equation}
    \mathrm dm_t^\beta
    =g(t)\bigl[\mathrm dY_t-(\beta_t+A(t)q_t^\beta)\,\mathrm dt\bigr]
      +j(t)\bigl[\mathrm dR_t-A(t)q_t^\beta\,\mathrm dt\bigr].
    \label{eq:controlled_private_mean}
\end{equation}
The conditional variance $K$ does not depend on the
back-runner's trading strategy $\beta$.
\cite[Lemma~A.2]{DengHeLuoWang26} also implies
$\mathbb E\sup_{0\leq t\leq T}
(|P_t|^2+|m_t^\beta|^2+|q_t^\beta|^2)<\infty$.

Under the candidate pair $(\widehat\alpha,\widehat\beta)$ in
\eqref{eq:gaussian_trading_strategies}, we write
$m_t=m_t^{\widehat\beta}$. Then
\eqref{eq:controlled_private_mean} yields the back-runner's
updating rule
\begin{equation}
    \mathrm dm_t=g(t)\bigl[\mathrm dY_t-(A(t)+b(t))q_t\,\mathrm dt\bigr]
        +j(t)\bigl[\mathrm dR_t-A(t)q_t\,\mathrm dt\bigr],
    \qquad m_0=\mu.
    \label{eq:private_estimate_update}
\end{equation}
After an informed-trader deviation,
\eqref{eq:private_estimate_update} is applied to the new
observations, and the internal state $m$ need not remain
the true conditional mean.

\paragraph{The informed trader's filter.}
Fix the back-runner's trading rule
$\widehat\beta_t=b(t)q_t$, its updating rule
\eqref{eq:private_estimate_update}, and the pricing rule
\eqref{eq:linear_price_candidate}, and let
$\alpha\in\mathcal A_I(\widehat\beta;H,\lambda)$.
Under these trading and pricing rules, the observation equations
\eqref{eq:observations} admit a nonexplosive $\mathbb G$-adapted
strong solution and
$\mathbb E\int_0^T\alpha_t^2\,\mathrm dt<\infty$ by
Definition~\ref{def:admissible_strategies}.
Define the deterministic coefficients
\begin{equation}
    h(t):=\chi K(t)A(t)-\lambda(t),
    \qquad
    C(t):=-\chi K(t)A(t)^2-\lambda(t)b(t).
    \label{eq:informed_drift_coefficients}
\end{equation}
Substituting \eqref{eq:observations}, with
$\widehat\beta_t=b(t)q_t$, into
\eqref{eq:private_estimate_update} and subtracting the price dynamics,
we obtain
\begin{equation}
    \mathrm dq_t=(h(t)\alpha_t+C(t)q_t)\,\mathrm dt
       +\sigma(g(t)-\lambda(t))\,\mathrm dW_t^Y
       +\sigma_\varepsilon j(t)\,\mathrm dW_t^R,
    \qquad q_0=0.
    \label{eq:informed_hidden_state}
\end{equation}
Under an informed-trader deviation, $A,b,K,g,j,\lambda$
remain fixed. In particular, $K(t)$ need no longer equal
$\operatorname{Var}(V\mid\mathcal F_t^B)$.
The back-runner continues to trade at rate
$\widehat\beta_t=b(t)q_t$, with
$q$ determined by~\eqref{eq:informed_hidden_state}.
The corresponding public observation is
$\mathrm dY_t=(\alpha_t+b(t)q_t)\,\mathrm dt+\sigma\,\mathrm dW_t^Y$,
with $Y_0=0$.
To filter $q_t$ using $\mathbb F^I$, define
\begin{equation}
    f_t:=\mathbb E[q_t\mid\mathcal F_t^I],
    \quad
    \Gamma(t):=\operatorname{Var}(q_t\mid\mathcal F_t^I),
    \quad
    L(t):=g(t)-\lambda(t)+\frac{b(t)\Gamma(t)}{\sigma^2}.
    \label{eq:informed_filter_definitions}
\end{equation}
The conditional variance $\Gamma$ is deterministic, independent of
$\alpha$, and satisfies
\begin{equation}
    \Gamma'(t)=2C(t)\Gamma(t)+\sigma^2(g(t)-\lambda(t))^2
                     +\sigma_\varepsilon^2j(t)^2-\sigma^2L(t)^2,
    \qquad \Gamma(0)=0.
    \label{eq:informed_filter_variance}
\end{equation}
Define the innovation process by
\begin{equation}
    \mathcal I_t^I
    :=\frac{1}{\sigma}
      \left[Y_t-\int_0^t(\alpha_s+b(s)f_s)\,\mathrm ds\right].
    \label{eq:informed_innovation}
\end{equation}
Then $\mathcal I^I$ is an $\mathbb F^I$-Brownian motion, and
\begin{equation}
    \mathrm df_t=(h(t)\alpha_t+C(t)f_t)\,\mathrm dt
                    +\sigma L(t)\,\mathrm d\mathcal I_t^I,
    \qquad f_0=0.
    \label{eq:informed_separated_state}
\end{equation}
\cite[Lemma~A.3]{DengHeLuoWang26} also implies
$\mathbb E\sup_{0\leq t\leq T}
(|P_t|^2+|q_t|^2+|m_t|^2+|f_t|^2)<\infty$.
Define the pricing error by
\begin{equation}
    e_t:=V-P_t.
    \label{eq:pricing_error}
\end{equation}
Equations \eqref{eq:linear_price_candidate} and
\eqref{eq:informed_innovation} imply
\begin{equation}
    \mathrm de_t=-\lambda(t)(\alpha_t+b(t)f_t)\,\mathrm dt
                  -\sigma\lambda(t)\,\mathrm d\mathcal I_t^I,
    \qquad e_0=V-\mu.
    \label{eq:informed_pricing_error_dynamics}
\end{equation}

\paragraph{The market maker's filter.}
Return to the candidate pair
\eqref{eq:gaussian_trading_strategies}.
The market maker observes $Y$ and filters the hidden vector $(V,m)$.
Here $\mathrm dV=0$, and substituting the candidate strategies
$(\widehat\alpha,\widehat\beta)$ into
\eqref{eq:observations} and \eqref{eq:private_estimate_update} yields
\[
    \begin{aligned}
        &\mathrm dm_t=A(t)(g(t)+j(t))(V-m_t)\,\mathrm dt
          +\sigma g(t)\,\mathrm dW_t^Y
          +\sigma_\varepsilon j(t)\,\mathrm dW_t^R,
        \qquad m_0=\mu,\\
        &\mathrm dY_t=[A(t)V+b(t)m_t-(A(t)+b(t))P_t]\,\mathrm dt
          +\sigma\,\mathrm dW_t^Y,
        \qquad Y_0=0.
    \end{aligned}
\]
Together with \eqref{eq:linear_price_candidate}, these equations
form an affine linear system for $(V,P,m)$ with deterministic
coefficients.
The Gaussian prior and Brownian noises therefore imply that
$(V,P,m,Y,R)$ are jointly Gaussian under the candidate strategies.

Under rational pricing, with $K$ as defined in
\eqref{eq:private_filter_parameters}, define
\begin{equation}
    S(t):=\operatorname{Var}(V\mid\mathcal F_t^Y),
    \qquad
    Q(t):=S(t)-K(t).
    \label{eq:public_variance_definitions}
\end{equation}
By the tower property and the conditional variance
decomposition,
$\operatorname{Var}(m_t\mid\mathcal F_t^Y)
=\operatorname{Cov}(V,m_t\mid\mathcal F_t^Y)=Q(t)$.
Thus, given $K$, the market maker's filtering problem
requires only one additional variance equation, for $S$.
The public filtering dynamics are
\begin{equation}
    \begin{aligned}
        &\mathrm dP_t=\frac{A(t)S(t)+b(t)Q(t)}{\sigma^2}\,\mathrm dY_t,
        \qquad P_0=\mu,\\
        &S'(t)=-\frac{(A(t)S(t)+b(t)Q(t))^2}{\sigma^2},
        \qquad S(0)=\Sigma_0.
    \end{aligned}
    \label{eq:public_filter_dynamics}
\end{equation}
Comparing \eqref{eq:public_filter_dynamics} with
\eqref{eq:linear_price_candidate} yields
\begin{equation}
    \sigma^2\lambda(t)=A(t)S(t)+b(t)Q(t),
    \qquad S'(t)=-\sigma^2\lambda(t)^2,
    \qquad S(0)=\Sigma_0.
    \label{eq:public_pricing_compatibility}
\end{equation}
Conversely, \cite[Lemma~A.4]{DengHeLuoWang26} shows that a
deterministic function $S$ satisfying
\eqref{eq:public_pricing_compatibility}, with $Q=S-K$, ensures
$P_t=\mathbb E[V\mid\mathcal F_t^Y]$ for every $t\in[0,T]$.
Under these conditions, $S\geq K>0$.
Moreover,
$\mathbb E[\widehat\alpha_t+\widehat\beta_t\mid\mathcal F_t^Y]=0$,
so $Y/\sigma$ is a standard Brownian motion with respect
to $\mathbb F^Y$.

Define the variance ratio by
\begin{equation}
    r(t):=\frac{Q(t)}{S(t)}.
    \label{eq:variance_ratio}
\end{equation}
On the candidate path satisfying \eqref{eq:rational_pricing},
with $e$ defined in \eqref{eq:pricing_error},
the filtering results in
\cite[Section~3.2 and Lemma~A.4]{DengHeLuoWang26} imply
\begin{equation}
    \mathbb E[e_t\mid\mathcal F_t^B]=q_t,
    \qquad
    \mathbb E[q_t^2]=\mathbb E[e_tq_t]=Q(t),
    \label{eq:candidate_conditional_moments}
\end{equation}
and, with $f$, $\Gamma$, and $L$ defined in
\eqref{eq:informed_filter_definitions},
\begin{equation}
    f_t=r(t)e_t,
    \qquad
    \Gamma(t)=\frac{K(t)Q(t)}{S(t)},
    \qquad
    L(t)=-r(t)\lambda(t).
    \label{eq:candidate_informed_filter}
\end{equation}
Since $\Gamma(t)$ is determined by $S(t)$ and $K(t)$,
the three filtering problems contribute only two forward
equations to the coupled coefficient system, for $K$ in
\eqref{eq:private_filter_variance} and $S$ in
\eqref{eq:public_pricing_compatibility}.

Under an admissible informed-trader deviation, $\Gamma$
satisfies the same initial-value problem
\eqref{eq:informed_filter_variance}.
Uniqueness therefore implies that the expressions for
$\Gamma$ and $L$ in \eqref{eq:candidate_informed_filter}
remain valid.
However, $f$ follows \eqref{eq:informed_separated_state}
and need not satisfy $f_t=r(t)e_t$.

\subsection{The back-runner's control problem}
\label{subsec:back_runner_hjb}

Fix the informed trader's rule
$\widehat\alpha_t=A(t)(V-P_t)$ and the pricing rule
\eqref{eq:linear_price_candidate}, and let
$\beta\in\mathcal A_B(\widehat\alpha;H,\lambda)$.
Define the innovation processes by
\begin{equation}
    \mathcal I_t^{B,Y}
    :=\frac{Y_t-\int_0^t[\beta_s+A(s)q_s^\beta]\,\mathrm ds}{\sigma},
    \qquad
    \mathcal I_t^{B,R}
    :=\frac{R_t-\int_0^t A(s)q_s^\beta\,\mathrm ds}{\sigma_\varepsilon}.
    \label{eq:back_runner_innovations}
\end{equation}
By \cite[Lemma~A.2]{DengHeLuoWang26},
$(\mathcal I^{B,Y},\mathcal I^{B,R})$ is a standard two-dimensional
Brownian motion with respect to $\mathbb F^B$.
Subtracting
\eqref{eq:linear_price_candidate} from
\eqref{eq:controlled_private_mean} yields
\begin{equation}
    \mathrm dq_t^\beta=-\lambda(t)(A(t)q_t^\beta+\beta_t)\,\mathrm dt
      +\sigma(g(t)-\lambda(t))\,\mathrm d\mathcal I_t^{B,Y}
      +\sigma_\varepsilon j(t)\,\mathrm d\mathcal I_t^{B,R},
    \qquad q_0^\beta=0.
    \label{eq:back_runner_separated_state}
\end{equation}
Since $\beta_s$ is $\mathcal F_s^B$-measurable, we have
$\mathbb E[(V-P_s)\beta_s\mid\mathcal F_s^B]=q_s^\beta\beta_s$
for almost every $s$.
Under the integrability conditions in
Definition~\ref{def:admissible_strategies}, we apply the conditional
Fubini theorem and the tower property to \eqref{eq:net_profit} to obtain
\[
    \mathbb E[W_T^\beta\mid\mathcal F_t^B]
    =\mathbb E[W_t^\beta\mid\mathcal F_t^B]
     +\mathbb E\left[
       \int_t^T\left(q_s^\beta\beta_s-\frac{\kappa_B}{2}\beta_s^2\right)
       \mathrm ds\,\biggm|\,\mathcal F_t^B\right].
\]

For a given trading rate $\beta_s$, the integrand
$q_s^\beta\beta_s-\kappa_B\beta_s^2/2$ depends on
$m_s^\beta$ and $P_s$ only through $q_s^\beta$.
The dynamics of $q_t^\beta$ in
\eqref{eq:back_runner_separated_state} involve no
additional state variables.
We therefore consider the following one-dimensional
auxiliary control problem to construct the back-runner's
feedback rule.
Fix $t\in[0,T]$ and $q\in\mathbb R$.
Let $(B^1,B^2)$ be a standard two-dimensional Brownian motion
on $[t,T]$ starting from zero at time $t$.
Let $\mathcal U_B(t)$ denote the set of trading rates $u$
progressively measurable with respect to its completed natural
filtration and satisfying
$\mathbb E\int_t^T u_s^2\,\mathrm ds<\infty$.
For $u\in\mathcal U_B(t)$, consider the state dynamics
\[
    \mathrm dq_s^u
    =-\lambda(s)(A(s)q_s^u+u_s)\,\mathrm ds
     +\sigma(g(s)-\lambda(s))\,\mathrm dB_s^1
     +\sigma_\varepsilon j(s)\,\mathrm dB_s^2,
    \qquad q_t^u=q.
\]
Define the continuation value by
\begin{equation}
    U_B(t,q):=\sup_{u\in\mathcal U_B(t)}\mathbb E_{t,q}
    \int_t^T\left(q_s^u u_s-\frac{\kappa_B}{2}u_s^2\right)\mathrm ds.
    \label{eq:back_runner_continuation_value}
\end{equation}
Throughout, $\mathbb E_{t,\cdot}$ denotes expectation for the
state process started at time $t$ from the indicated state.
We verify the resulting trading rule directly over
$\mathcal A_B(\widehat\alpha;H,\lambda)$ in
Section~\ref{subsec:verification}.

Define the sum of the squared diffusion coefficients in
\eqref{eq:back_runner_separated_state} by
\begin{equation}
    D_B(t)^2:=\sigma^2(g(t)-\lambda(t))^2
              +\sigma_\varepsilon^2j(t)^2.
    \label{eq:back_runner_diffusion_variance}
\end{equation}
Throughout, $\partial_x$ denotes partial differentiation with respect
to $x$, and $\partial_{xy}:=\partial_x\partial_y$.
Assuming that $U_B$ is finite and of class $C^{1,2}$ for $t<T$,
the back-runner's formal HJB equation associated with
\eqref{eq:back_runner_continuation_value} is
\begin{equation}
    0=\partial_t U_B+\frac{D_B(t)^2}{2}\partial_{qq} U_B
      +\sup_{u\in\mathbb R}
       \left\{qu-\frac{\kappa_B}{2}u^2-\lambda(t)(A(t)q+u)\partial_q U_B\right\},
    \label{eq:back_runner_hjb}
\end{equation}
with $U_B(T,q)=0$, where $u$ denotes the back-runner's
current trading rate.
The Hamiltonian has second derivative $-\kappa_B<0$ in $u$, so its
unique maximizing rate is $u=(q-\lambda(t)\partial_q U_B)/\kappa_B$.
In Section~\ref{subsec:coefficient_system}, we seek a quadratic
form for $U_B$ and derive the corresponding coefficient equations.

\subsection{The informed trader's control problem}
\label{subsec:informed_hjb}

Fix the back-runner's trading rule
$\widehat\beta_t=b(t)q_t$, its updating rule
\eqref{eq:private_estimate_update}, and the pricing rule
\eqref{eq:linear_price_candidate}, and let
$\alpha\in\mathcal A_I(\widehat\beta;H,\lambda)$.
The state $(e,f)$ follows \eqref{eq:informed_pricing_error_dynamics}
and \eqref{eq:informed_separated_state}.
Since $W_t^\alpha$ is $\mathcal F_t^I$-measurable,
\eqref{eq:net_profit} and \eqref{eq:pricing_error} imply
\[
    \mathbb E[W_T^\alpha\mid\mathcal F_t^I]
    =W_t^\alpha+\mathbb E\left[
       \int_t^T\left(e_s\alpha_s-\frac{\kappa_I}{2}\alpha_s^2\right)
       \mathrm ds\,\biggm|\,\mathcal F_t^I\right].
\]

For a given trading rate $\alpha_s$, the integrand
$e_s\alpha_s-\kappa_I\alpha_s^2/2$ depends only on
the pricing error $e_s$.
However, the dynamics of $e_t$ in
\eqref{eq:informed_pricing_error_dynamics} also depend
on the informed trader's estimate $b(t)f_t$ of the
back-runner's trading rate.
Since $f_t=r(t)e_t$ need not hold under a deviation,
we consider the following two-dimensional auxiliary
control problem to construct the informed trader's
feedback rule.
Fix $t\in[0,T]$ and $(e,f)\in\mathbb R^2$.
Let $B$ be a standard one-dimensional Brownian motion on $[t,T]$
starting from zero at time $t$.
Let $\mathcal U_I(t)$ denote the set of trading rates $u$
progressively measurable with respect to its completed natural
filtration and satisfying
$\mathbb E\int_t^T u_s^2\,\mathrm ds<\infty$.
For $u\in\mathcal U_I(t)$, consider the state dynamics
\[
    \begin{aligned}
        \mathrm de_s^u
        &=-\lambda(s)(u_s+b(s)f_s^u)\,\mathrm ds
          -\sigma\lambda(s)\,\mathrm dB_s,
        &\qquad e_t^u&=e,\\
        \mathrm df_s^u
        &=(h(s)u_s+C(s)f_s^u)\,\mathrm ds
          +\sigma L(s)\,\mathrm dB_s,
        &\qquad f_t^u&=f.
    \end{aligned}
\]
Define the continuation value by
\begin{equation}
    U_I(t,e,f):=\sup_{u\in\mathcal U_I(t)}\mathbb E_{t,e,f}
    \int_t^T\left(e_s^u u_s-\frac{\kappa_I}{2}u_s^2\right)\mathrm ds.
    \label{eq:informed_continuation_value}
\end{equation}
Assuming that $U_I$ is finite and that
$U_I,\partial_e U_I,\partial_f U_I\in C^{1,2}$
for $t<T$, the informed trader's formal HJB equation
associated with
\eqref{eq:informed_continuation_value} is
\begin{equation}
    \begin{aligned}
        0={}&\partial_t U_I-\lambda(t) b(t) f\partial_e U_I+C(t)f\partial_f U_I\\
        &+\frac{\sigma^2}{2}
          \left[\lambda(t)^2\partial_{ee} U_I-2\lambda(t) L(t)\partial_{ef} U_I
                         +L(t)^2\partial_{ff} U_I\right]\\
        &+\sup_{u\in\mathbb R}
          \left\{\bigl(e-\lambda(t)\partial_e U_I+h(t)\partial_f U_I\bigr)u
                              -\frac{\kappa_I}{2}u^2\right\},
    \end{aligned}
    \label{eq:informed_hjb}
\end{equation}
with $U_I(T,e,f)=0$, where $u$ denotes the informed trader's
current trading rate.
The Hamiltonian has second derivative $-\kappa_I<0$ in $u$, so its
unique maximizing rate is
$u=(e-\lambda(t)\partial_e U_I+h(t)\partial_f U_I)/\kappa_I$.

In Section~\ref{subsec:coefficient_system}, we use
\eqref{eq:informed_hjb} to derive coefficient equations for $\partial_e U_I$
and $\partial_f U_I$ along the candidate trajectory.
In Section~\ref{subsec:verification}, we verify optimality from the
initial state by comparing payoffs over
$\mathcal A_I(\widehat\beta;H,\lambda)$.

\subsection{The coupled coefficient system}
\label{subsec:coefficient_system}

For the back-runner, we consider a candidate value function
of the form
\begin{equation}
    \widehat U_B(t,q):=\frac{H_B(t)}{2}q^2+c_B(t),
    \label{eq:back_runner_value_ansatz}
\end{equation}
where $H_B,c_B\in C^1([0,T])$ are deterministic.
The back-runner's maximizing trading rate is linear in $q$,
with $b(t)=[1-\lambda(t)H_B(t)]/\kappa_B$.
Substituting \eqref{eq:back_runner_value_ansatz} into
\eqref{eq:back_runner_hjb} yields
\begin{equation}
    \begin{aligned}
        &H_B'(t)-2\lambda(t)A(t)H_B(t)
          +\frac{[1-\lambda(t)H_B(t)]^2}{\kappa_B}=0,
        &&H_B(T)=0,\\
        &c_B'(t)+\frac12 H_B(t)D_B(t)^2=0,
        &&c_B(T)=0.
    \end{aligned}
    \label{eq:back_runner_coefficient_equations}
\end{equation}
For the informed trader, we seek marginal values of the form
\begin{equation}
    (\partial_e U_I)(t,e,r(t)e)=v(t)e,
    \qquad
    (\partial_f U_I)(t,e,r(t)e)=w(t)e,
    \label{eq:informed_marginal_ansatz}
\end{equation}
on the candidate state $f=r(t)e$ for $0\leq t\leq T$,
where $v,w\in C^1([0,T])$ are deterministic and
$r$ is defined in \eqref{eq:variance_ratio}.
Define the deterministic coefficient
\begin{equation}
    \theta(t):=\lambda(t)[A(t)+b(t)r(t)].
    \label{eq:theta_definition}
\end{equation}

Under the candidate strategies $(\widehat\alpha,\widehat\beta)$
and rational pricing \eqref{eq:rational_pricing},
\eqref{eq:informed_pricing_error_dynamics} and
\eqref{eq:candidate_informed_filter} imply
$\mathrm de_t=-\theta(t)e_t\,\mathrm dt
-\sigma\lambda(t)\,\mathrm d\mathcal I_t^I$.
Assuming that the maximizing rate in
\eqref{eq:informed_hjb} is $A(t)e$ along $f=r(t)e$,
the formal HJB equation and
\eqref{eq:informed_marginal_ansatz} yield
the following coefficient equations, as derived in
Appendix~\ref{app:marginal_value_equations}.
\begin{equation}
    \begin{aligned}
        &v'(t)=-A(t)+\theta(t)v(t),
        &&v(T)=0,\\
        &w'(t)=\lambda(t)b(t)v(t)+[\theta(t)-C(t)]w(t),
        &&w(T)=0.
    \end{aligned}
    \label{eq:informed_marginal_equations}
\end{equation}
Moreover, the first-order condition at $\widehat\alpha_t=A(t)e_t$
becomes $\kappa_I A(t)=1-\lambda(t)v(t)+h(t)w(t)$.

To write the informed trader's first-order condition as a linear
relation in $A$ and $\lambda$, define
\begin{equation}
    n(t):=v(t)+w(t),
    \qquad
    D(t):=\kappa_I-\chi K(t)w(t).
    \label{eq:algebraic_coefficient_definitions}
\end{equation}
The candidate first-order conditions and
\eqref{eq:public_pricing_compatibility} yield
\begin{equation}
    D(t)A(t)+n(t)\lambda(t)=1,
    \qquad
    \kappa_B b(t)+H_B(t)\lambda(t)=1,
    \qquad
    S(t)A(t)+Q(t)b(t)=\sigma^2\lambda(t).
    \label{eq:algebraic_compatibility}
\end{equation}
To solve \eqref{eq:algebraic_compatibility} for $A,b,\lambda$,
define the common denominator
\begin{equation}
    \Delta(t):=\kappa_B\sigma^2D(t)+Q(t)H_B(t)D(t)
               +\kappa_B S(t)n(t).
    \label{eq:coefficient_denominator}
\end{equation}
When $\Delta(t)\ne0$, the solution is
\begin{equation}
    \begin{aligned}
        A(t)&=\frac{\kappa_B\sigma^2+Q(t)[H_B(t)-n(t)]}{\Delta(t)},\\
        b(t)&=\frac{\sigma^2D(t)+S(t)[n(t)-H_B(t)]}{\Delta(t)},\\
        \lambda(t)&=\frac{\kappa_B S(t)+Q(t)D(t)}{\Delta(t)}.
    \end{aligned}
    \label{eq:coefficient_recovery}
\end{equation}
Combining \eqref{eq:private_filter_variance},
\eqref{eq:public_pricing_compatibility},
\eqref{eq:back_runner_coefficient_equations}, and
\eqref{eq:informed_marginal_equations} with
\eqref{eq:coefficient_recovery}, we obtain the five-dimensional
system
\begin{equation}
    \left\{
    \begin{aligned}
        S'(t)&=-\sigma^2\lambda(t)^2,\\
        K'(t)&=-\chi A(t)^2K(t)^2,\\
        v'(t)&=-A(t)+\theta(t)v(t),\\
        w'(t)&=\lambda(t)b(t)v(t)+[\theta(t)-C(t)]w(t),\\
        H_B'(t)&=2\lambda(t)A(t)H_B(t)-\kappa_B b(t)^2,
    \end{aligned}
    \right.
    \qquad
    \begin{gathered}
        S(0)=K(0)=\Sigma_0,\\
        v(T)=w(T)=H_B(T)=0,
    \end{gathered}
    \label{eq:coupled_coefficient_system}
\end{equation}
where $Q,r,C,\theta$ are defined in
\eqref{eq:public_variance_definitions},
\eqref{eq:variance_ratio},
\eqref{eq:informed_drift_coefficients}, and
\eqref{eq:theta_definition}, respectively.
The coefficients $A,b,\lambda$ are determined by
\eqref{eq:coefficient_recovery}.
Once the system is solved, we recover the constant term $c_B$
from the second equation and its terminal condition in
\eqref{eq:back_runner_coefficient_equations}.

To state the main results, we use the following regularity requirements.

\begin{definition}
\label{def:regular_coefficient_solution}
A regular coefficient solution is a function
$(S,K,v,w,H_B)\in C^1([0,T];\mathbb R^5)$ satisfying
\eqref{eq:coupled_coefficient_system}, with $\Delta$ defined by
\eqref{eq:coefficient_denominator} and $A,b,\lambda$ determined by
\eqref{eq:coefficient_recovery}, such that
$S(t)>0$, $K(t)>0$, and $\Delta(t)\ne0$ for every $t\in[0,T]$.
\end{definition}

The coefficient system combines the conditions from filtering,
rational pricing and the traders' HJB equations. The existence of a
regular coefficient solution alone does not establish a market equilibrium.
We must also prove admissibility of the candidate strategies
and verify rational pricing and both traders' optimality.

\subsection{Main results}
\label{subsec:main_results}

We first establish existence and bounds for the coefficient system.
Define
\begin{equation}
    \Lambda_{\max}:=\frac{\Sigma_0}{\sigma^2}
                         \left(\frac1{\kappa_I}+\frac1{\kappa_B}\right),
    \qquad
    k_{\min}:=\left(\Sigma_0^{-1}+\frac{\chi T}{\kappa_I^2}\right)^{-1}.
    \label{eq:coefficient_bound_constants}
\end{equation}

\begin{proposition}
\label{prop:coefficient_existence}
For every $T,\Sigma_0,\sigma,\kappa_I,\kappa_B,\varepsilon>0$, system \eqref{eq:coupled_coefficient_system} admits at least one regular solution. Every regular solution satisfies, for all $t\in[0,T]$,
\begin{equation}
    \begin{gathered}
        0<A(t)\leq\kappa_I^{-1},\qquad
        0<b(t)\leq\kappa_B^{-1},\qquad
        0<\lambda(t)\leq\Lambda_{\max},\\
        k_{\min}\leq K(t)\leq S(t)\leq\Sigma_0,
        \qquad \Delta(t)\geq\kappa_B\sigma^2\kappa_I,\\
        0\leq v(t)\leq\frac{T-t}{\kappa_I},\qquad
        -v(t)\leq w(t)\leq0,\qquad
        0\leq H_B(t)\leq\frac{T-t}{\kappa_B}.
    \end{gathered}
    \label{eq:coefficient_bounds}
\end{equation}
In addition, $Q(0)=0$ and $Q(t)>0$ for every $t\in(0,T]$.
\end{proposition}

\begin{proofidea}
The forward equations for $S,K$ and the backward equations for
$v,w,H_B$ are coupled through $A,b,\lambda$, so neither group
can be solved independently of the other.
We vary the trading horizon from zero to $T$ and formulate the
problem on the fixed interval $[0,1]$.
At zero horizon, the associated integral operator reduces to
the constant map with value $(\Sigma_0,\Sigma_0,0,0,0)$.
The a priori bounds in \eqref{eq:coefficient_bounds} keep all
fixed points in the interior of a common bounded domain and
away from the singularity in \eqref{eq:coefficient_recovery}.
The Leray--Schauder degree therefore remains equal to one as
the horizon varies, ensuring existence at $T$.
This argument requires no contraction property of the integral
operator and imposes no smallness restriction on the trading
horizon or signal precision.
\end{proofidea}

The regular coefficient solution is unique when the back-runner's
private-signal precision is sufficiently small.

\begin{proposition}
\label{prop:coefficient_uniqueness}
Fix $T,\Sigma_0,\sigma,\kappa_I,\kappa_B>0$. There exists
$\varepsilon_{\mathrm{uni}}>0$ such that, for every
$0<\varepsilon\leq\varepsilon_{\mathrm{uni}}$, system
\eqref{eq:coupled_coefficient_system} has exactly one regular solution in
the sense of Definition~\ref{def:regular_coefficient_solution}.
The recovered coefficients $A,b,\lambda,g,j$ and the candidate
specified by \eqref{eq:linear_price_candidate},
\eqref{eq:gaussian_trading_strategies}, and
\eqref{eq:private_estimate_update} are therefore unique within this construction.
\end{proposition}

\begin{proofidea}
At zero precision, the back-runner has no informational
advantage over the market, so that $Q^0\equiv0$.
This simplifies the coupling in \eqref{eq:coupled_coefficient_system}
and allows us to determine the unique regular solution at zero precision.
The implicit function theorem applied to the shooting equations
ensures uniqueness only in a neighborhood of this solution.
The key is to exclude other regular solutions outside this neighborhood.
By the uniform bounds in \eqref{eq:coefficient_bounds} and a
compactness argument, any sequence of regular solutions with
signal precision tending to zero has a subsequence converging
uniformly to the unique zero-precision solution.
Thus, for sufficiently small signal precision, local uniqueness
extends to the entire class of regular solutions.
\end{proofidea}

We next establish the admissibility of the candidate strategies.

\begin{proposition}
\label{prop:candidate_implementation}
Let $(S,K,v,w,H_B)$ be a regular coefficient solution in the
sense of Definition~\ref{def:regular_coefficient_solution}.
Under the pricing rule \eqref{eq:linear_price_candidate},
let $\widehat\alpha_t=A(t)(V-P_t)$ and
$\widehat\beta_t=b(t)(m_t-P_t)$, with $m$ determined by
\eqref{eq:private_estimate_update}.
Then $(\widehat\alpha,\widehat\beta)$ is admissible
in the sense of Definition~\ref{def:admissible_strategies}.
\end{proposition}

It remains to verify rational pricing and both traders' optimality.
To state the precision bound used in the informed trader's
payoff comparison, define
\begin{equation}
    \begin{aligned}
        C_J&:=\Sigma_0\max\{\kappa_I^{-1},\kappa_B^{-1}\},
        \qquad
        N_{\max}:=\frac{\Lambda_{\max}T}{\kappa_I},
        \qquad
        R_{\max}:=\frac{2\Lambda_{\max}T}{\kappa_B\kappa_I},\\
        \gamma_*&:=
        \frac{\kappa_I/2}
        {N_{\max}+\sqrt{N_{\max}^2+(\kappa_I/2)R_{\max}}},
        \qquad
        \varepsilon_*:=\frac{\gamma_*}{C_JT}>0.
    \end{aligned}
    \label{eq:precision_threshold}
\end{equation}

\begin{theorem}
\label{thm:market_equilibrium_existence}
Fix $T,\Sigma_0,\sigma,\kappa_I,\kappa_B>0$ and $\mu\in\mathbb R$.
Let $0<\varepsilon\leq\varepsilon_*$, with $\varepsilon_*$
defined in \eqref{eq:precision_threshold}, and let
$(S,K,v,w,H_B)$ be any regular coefficient solution
as defined in Definition~\ref{def:regular_coefficient_solution}.
Set $H^*(t,\xi)=\mu+\xi$ and let
$(\widehat\alpha,\widehat\beta)$ be the corresponding candidate
strategies in Proposition~\ref{prop:candidate_implementation}.
Then $\bigl((H^*,\lambda),\widehat\alpha,\widehat\beta\bigr)$
is a market equilibrium in the sense of
Definition~\ref{def:market_equilibrium}.

Under $(\widehat\alpha,\widehat\beta)$, the public and private
conditional moments satisfy, for every $t\in[0,T]$ almost surely,
\[
    \begin{aligned}
        P_t&=\mathbb E[V\mid\mathcal F_t^Y],
        &\operatorname{Var}(V\mid\mathcal F_t^Y)&=S(t),\\
        m_t&=\mathbb E[V\mid\mathcal F_t^B],
        &\operatorname{Var}(V\mid\mathcal F_t^B)&=K(t).
    \end{aligned}
\]
In particular, $S(T)\geq K(T)\geq k_{\min}>0$.

For an admissible informed-trader deviation $\alpha$, let $P^\alpha$
denote the quoted price generated by $\alpha$ and the fixed back-runner
and pricing rules.
For an admissible back-runner deviation $\beta$, let
$q_t^\beta=\mathbb E[V-P_t\mid\mathcal F_t^B]$
under $\beta$ and the fixed informed trader and pricing rules.
For every
$\alpha\in\mathcal A_I(\widehat\beta;H^*,\lambda)$ and
$\beta\in\mathcal A_B(\widehat\alpha;H^*,\lambda)$,
\begin{align}
    \mathbb E[W_T^\alpha]-\mathbb E[W_T^{\widehat\alpha}]
    &\leq-\frac{\kappa_I}{4}\,
       \mathbb E\int_0^T
         \bigl|\alpha_t-A(t)(V-P_t^\alpha)\bigr|^2\,\mathrm dt,
    \label{eq:informed_complete_comparison}\\
    \mathbb E[W_T^\beta]-\mathbb E[W_T^{\widehat\beta}]
    &=-\frac{\kappa_B}{2}\,
       \mathbb E\int_0^T
         \bigl|\beta_t-b(t)q_t^\beta\bigr|^2\,\mathrm dt.
    \label{eq:back_runner_complete_comparison}
\end{align}
Moreover, the back-runner trades actively in equilibrium, since
\[
    \mathbb E[\widehat\beta_t^2]=b(t)^2Q(t)>0,
    \qquad 0<t<T.
\]
\end{theorem}

The threshold in Proposition~\ref{prop:coefficient_uniqueness}
is chosen so that $\varepsilon_{\mathrm{uni}}\leq\varepsilon_*$.
Rational pricing and the back-runner's payoff identity
\eqref{eq:back_runner_complete_comparison} hold for every regular
coefficient solution at any $\varepsilon>0$.
The restriction $0<\varepsilon\leq\varepsilon_*$ is used to prove
\eqref{eq:informed_complete_comparison} for all admissible
informed-trader deviations.
Section~\ref{sec:proof} contains the proofs of these results.

\section{Financial implications}
\label{sec:financial}

For sufficiently weak private signals, we examine how an increase
in the precision of the back-runner's signal affects informed
trading, price discovery and trading profits.
Several findings of Yang and Zhu
\cite[Proposition~7]{YangZhu20} continue to hold in continuous time.
We then ask how trading costs affect the back-runner's use of
private information at a given signal precision.

We use the superscript $\varepsilon=\sigma_\varepsilon^{-2}$
to indicate the precision of the back-runner's private signal. At zero precision, the back-runner has no
informational advantage over the market and does not trade,
as $Q^0\equiv0$ by Lemma~\ref{lem:zero_precision_coefficients}.
To make the effects of back-running more visible,
Figures~\ref{fig:weak_learning} and~\ref{fig:weak_profits}
report differences from this zero-precision benchmark.

All positive signal precisions used in the numerical illustrations
satisfy the bound $\varepsilon\leq\varepsilon_*$ in
\eqref{eq:precision_threshold}.
We solve \eqref{eq:coupled_coefficient_system} by collocation
and obtain nearly identical solutions by shooting for selected
parameter values.
We prove the propositions in this section in
Appendix~\ref{app:financial}.

\subsection{Informed trading and price discovery}

The public conditional variance $S(t)=\mathbb E[(V-P_t)^2]$ measures
the uncertainty about $V$ that remains after observing the order flow
up to time $t$. A higher $S(t)$ means that less information about $V$
has been incorporated into the price.

\begin{proposition}
\label{prop:weak_learning}
Suppose $\kappa_I=\kappa_B=\kappa>0$.
There exist $0<\delta_d\leq\varepsilon_{\mathrm{uni}}$ and $0<\tau<T$ such that,
for any $0\leq\varepsilon_1<\varepsilon_2\leq\delta_d$,
\[
 A^{\varepsilon_2}(t)<A^{\varepsilon_1}(t),\qquad
 \lambda^{\varepsilon_2}(t)<\lambda^{\varepsilon_1}(t),
 \qquad 0\leq t\leq\tau.
\]
Moreover, $S^{\varepsilon_2}(t)>S^{\varepsilon_1}(t)$ for $0<t\leq\tau$,
whereas $S^{\varepsilon_2}(T)<S^{\varepsilon_1}(T)$.
\end{proposition}

The conclusions of Proposition~\ref{prop:weak_learning} extend to arbitrary
positive trading cost coefficients, but the proof requires more delicate
estimates and is not presented here.

Proposition~\ref{prop:weak_learning} shows that a more precise private
signal slows price discovery at the outset but makes the terminal
price more informative. Greater precision makes it easier for the
back-runner to infer the direction of the informed trader's orders.
Upon inferring that the asset is underpriced, the back-runner buys,
pushing up the price at which the informed trader can buy later.
The same argument applies to sales. To preserve future trading
profits, the informed trader therefore trades less aggressively
at the outset.

At the opening, the back-runner has yet to learn from the informed
trader's orders, so $Q(0)=0$ and
\eqref{eq:public_pricing_compatibility} implies
$\sigma^2\lambda(0)=\Sigma_0 A(0)$.
With noise trading unchanged, the reduction in $A(0)$ makes the
order flow less informative and thus lowers price pressure.
Since $-S'(t)=\sigma^2\lambda(t)^2$, lower price pressure slows
price discovery.

As trading proceeds, the back-runner learns about $V$ from the
informed trader's orders and trades on this information.
By \eqref{eq:gaussian_trading_strategies},
\eqref{eq:candidate_conditional_moments} and
Proposition~\ref{prop:coefficient_existence},
we have $\mathbb E[(V-P_t)\widehat\beta_t]=b(t)Q(t)>0$
for $\varepsilon>0$ and $t>0$.
Thus the back-runner's trading rate is positively correlated
with the pricing error $V-P_t$ and conveys information
about $V$ beyond that contained in the public order flow.
Proposition~\ref{prop:weak_learning} shows that the subsequent
improvement in price discovery more than offsets the initial
loss by time $T$.

\begin{figure}[!htb]
\centering
\includegraphics[width=\linewidth]{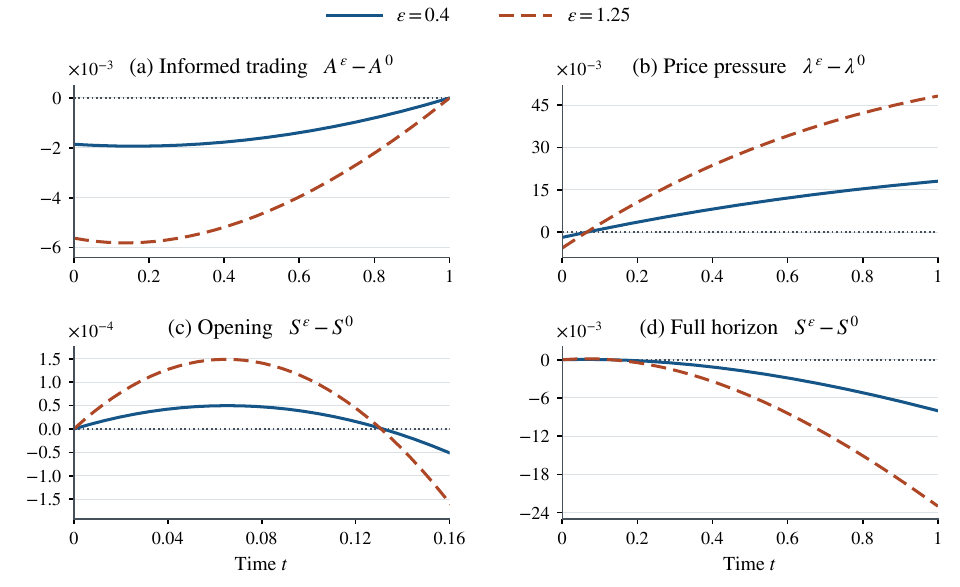}
\caption{Informed trading, price pressure and public variance relative to
zero precision. Here $T=\Sigma_0=\sigma=1$ and $\kappa_I=\kappa_B=2$,
so that $\varepsilon_*\approx1.46$.
Panels (c) and (d) show the same variance difference over the opening
interval and the full trading horizon, respectively, on different scales.}
\label{fig:weak_learning}
\end{figure}

In the special case of one fundamental investor and one back-runner,
Yang and Zhu \cite[Proposition~7]{YangZhu20} likewise find that a more
precise signal reduces the investor's first-period trading intensity,
lowers first-period price pressure and leaves greater uncertainty
about the asset value after the first auction.
The terminal price becomes more informative if the ratio of
second- to first-period noise order variances is below their
threshold of approximately $3.06$.
This condition holds, in particular, when the two variances
are equal, as they are over equal time intervals in our model.

Figure~\ref{fig:weak_learning} compares $\varepsilon=0.4$ and
$\varepsilon=1.25$ with the zero-precision benchmark.
In panel (a), the informed trader trades less aggressively
for both signal precisions, with a larger reduction at the
higher precision. As $t$ approaches $T$, there are fewer future
trading opportunities to protect and $A^\varepsilon(t)-A^0(t)$
tends to zero. In panel (b), price pressure initially
falls below the benchmark but subsequently exceeds it even
though the informed trader continues to trade less aggressively.
This reflects the information conveyed by the back-runner's
orders.

For both signal precisions, the difference
$S^\varepsilon(t)-S^0(t)$ in panel (c) initially increases
and then decreases. By \eqref{eq:public_pricing_compatibility},
this difference reaches its maximum when
$\lambda^\varepsilon(t)=\lambda^0(t)$.
For example, at $\varepsilon=0.4$, this occurs at about
$0.065T$ in panel (b), whereas $S^\varepsilon(t)$ returns
to its benchmark level $S^0(t)$ at about $0.132T$ in panel (c).
Between these two times, the market learns faster than in
the benchmark, yet the price is still less accurate.
Panel (d) shows that the subsequent improvement in price discovery
is more pronounced at the higher signal precision. At the terminal
date, the public variance is approximately $0.008$ below the
benchmark for $\varepsilon=0.4$ and $0.023$ below it for
$\varepsilon=1.25$.

\subsection{Trading profits}

By \eqref{eq:gaussian_trading_strategies} and
\eqref{eq:candidate_conditional_moments}, the expected gross profits
of the informed trader and the back-runner are, respectively,
\begin{equation}
    G_I:=\int_0^T A(t)S(t)\,\mathrm dt,\qquad
    G_B:=\int_0^T b(t)Q(t)\,\mathrm dt.
    \label{eq:gross_trading_profits}
\end{equation}
At equilibrium, the expected net profits in \eqref{eq:trader_values} satisfy
\begin{equation}
    J_I=G_I-\frac{\kappa_I}{2}\int_0^T A(t)^2S(t)\,\mathrm dt,\qquad
    J_B=G_B-\frac{\kappa_B}{2}\int_0^T b(t)^2Q(t)\,\mathrm dt.
    \label{eq:net_trading_profits}
\end{equation}

\begin{proposition}
\label{prop:weak_profits}
For any $\kappa_I,\kappa_B>0$, there exists
$0<\delta_p\leq\varepsilon_{\mathrm{uni}}$ such that $G_I$ and $J_I$
are strictly decreasing in $\varepsilon$ on $[0,\delta_p]$, while $G_B$
and $J_B$ are strictly increasing on this interval.
Moreover, $J_I^\varepsilon<J_I^0$ for every $0<\varepsilon\leq\varepsilon_*$
and every equilibrium obtained from a regular solution in
Theorem~\ref{thm:market_equilibrium_existence}.
\end{proposition}

For $\varepsilon>0$, \eqref{eq:coefficient_bounds} implies
$0<b(t)\leq1/\kappa_B$. It follows from
\eqref{eq:gross_trading_profits} and \eqref{eq:net_trading_profits}
that $J_B\geq G_B/2$. At zero precision, $J_B^0=G_B^0=0$.
A more precise signal helps the back-runner identify whether
the asset is underpriced or overpriced.
By \eqref{eq:precision_gap_variation}, the informational
advantage $Q(t)$ increases to first order at zero precision
for every $t>0$.
Since $Q^0\equiv0$, changes in $b$ have no first-order
effect on $G_B$ or $J_B$ at zero precision.
Thus, by \eqref{eq:back_runner_profit_variations}, the increase
in $Q$ accounts for the increase in both $G_B$ and $J_B$
to first order.

By inferring the direction of informed trading, the back-runner
competes with the informed trader for information rents.
As the back-runner's orders reveal part of the private information
to the market maker, the informed trader has fewer opportunities
to profit from it before it is reflected in prices.

\begin{figure}[!htb]
\centering
\includegraphics[width=\linewidth]{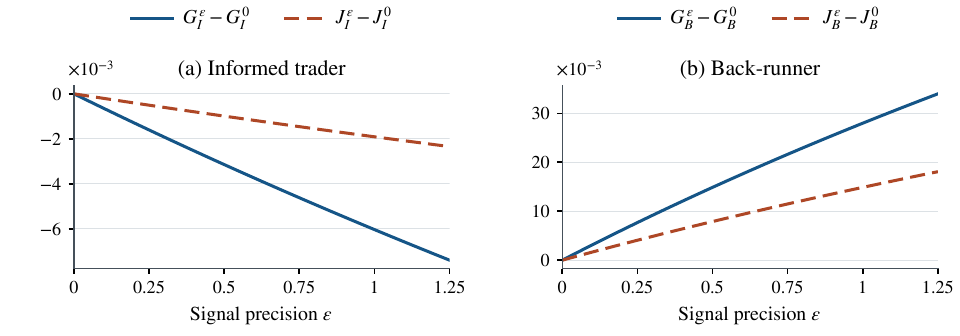}
\caption{Changes in expected gross and net profits from zero precision.
The two panels use different vertical scales.
Here $T=\Sigma_0=\sigma=1$ and $\kappa_I=\kappa_B=2$.}
\label{fig:weak_profits}
\end{figure}

Yang and Zhu \cite[Proposition~7, equation~(84)]{YangZhu20}
find that a more precise private signal reduces the fundamental
investor's expected profit and increases the back-runner's
expected profit. Since their model has no explicit quadratic
trading costs, these profits correspond to $G_I$ and $G_B$
in our model. Proposition~\ref{prop:weak_profits} shows that
the same conclusions hold in continuous time, both before
and after trading costs are deducted.

Figure~\ref{fig:weak_profits} suggests that both gross and
net profits decrease for the informed trader and increase
for the back-runner throughout the numerical range
$\varepsilon\in[0,1.25]$.
As signal precision increases, the informed trader trades
less aggressively to limit the information revealed to the
back-runner, thereby saving on trading costs.
These savings partly offset the loss in gross profit in
panel (a). The back-runner trades more actively on the additional
information, incurring higher trading costs that absorb
part of the increase in gross profit in panel (b).

\subsection{Trading costs and the use of private information}

A precise signal helps the back-runner identify profitable trades.
To examine how actively the back-runner exploits this information,
we vary $\kappa_B$ while holding signal precision fixed.

By \eqref{eq:public_variance_definitions} and
\eqref{eq:candidate_conditional_moments},
\[
 Q(t)=S(t)-K(t)=\mathbb E[(m_t-P_t)^2].
\]
While $S(t)$ measures public uncertainty, $Q(t)$ measures
the back-runner's informational advantage over the market
in estimating the asset value.
We measure the back-runner's trading activity by the expected
integrated squared trading rate
$\mathbb E\int_0^T\widehat\beta_t^2\,\mathrm dt
=\int_0^T b(t)^2Q(t)\,\mathrm dt$.

\begin{proposition}
\label{prop:cost_use}
Fix $\kappa_I>0$ and $0<\kappa_B^{(1)}<\kappa_B^{(2)}$.
We use superscripts $(1)$ and $(2)$ to distinguish the
corresponding equilibria.
There exists $\delta_c>0$ such that, for all
$0<\varepsilon\leq\delta_c$,
\[
 J_B^{(1)}>J_B^{(2)},\qquad
 \mathbb E\int_0^T(\widehat\beta_t^{(1)})^2\,\mathrm dt>
 \mathbb E\int_0^T(\widehat\beta_t^{(2)})^2\,\mathrm dt.
\]
Moreover, for each $0<\tau<T$, there exists $\delta_\tau>0$
such that $Q^{(1)}(t)<Q^{(2)}(t)$ for all $t\in[\tau,T]$
and $0<\varepsilon\leq\delta_\tau$.
\end{proposition}

\begin{figure}[!htb]
\centering
\includegraphics[width=\linewidth]{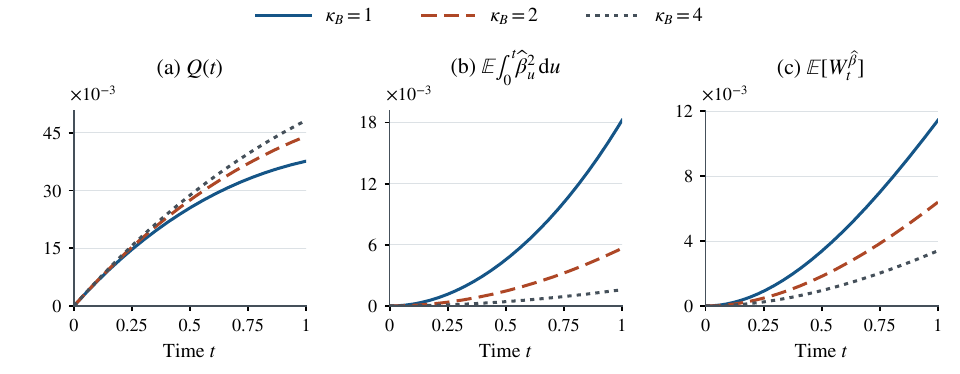}
\caption{Panel~(a) shows the informational advantage $Q(t)$.
Panel~(b) shows the expected integrated squared trading rate
$\mathbb E\int_0^t\widehat\beta_u^2\,\mathrm du$.
Panel~(c) shows the expected cumulative net trading profit
$\mathbb E[W_t^{\widehat\beta}]$, where $W_t^\beta$ is
defined in \eqref{eq:net_profit}.
Here $T=\Sigma_0=\sigma=1$, $\kappa_I=2$,
$\varepsilon=0.4$ and $\kappa_B=1,2,4$.}
\label{fig:cost_use}
\end{figure}

A lower trading cost coefficient $\kappa_B$ encourages
the back-runner to trade more aggressively for a given
difference $m_t-P_t$.
By \eqref{eq:proof_variance_gap}, an increase in the
back-runner's trading intensity $b(t)$ reduces $Q'(t)$ for
given $A(t)$, $K(t)$ and $Q(t)>0$.
The back-runner's orders therefore reveal more private
information to the market maker, reducing the informational
advantage over the market.

Figure~\ref{fig:cost_use} illustrates this mechanism.
As $\kappa_B$ decreases, the back-runner's remaining informational
advantage is smaller in panel~(a), yet the back-runner trades
more actively in panel~(b) and earns a higher expected
cumulative net profit in panel~(c).
A lower $\kappa_B$ also strengthens the informed trader's incentive
to trade less aggressively, as the back-runner can more readily
exploit the information revealed by informed trading.
By \eqref{eq:observations}, a decrease in $|\alpha_t|$
can make the private signal $R_t$ less informative about
$V$, even when $\sigma_\varepsilon$ is unchanged.
In the numerical solutions underlying
Figure~\ref{fig:cost_use}, reducing $\kappa_B$ from $4$
to $1$ raises $K(T)$ slightly from $0.7758$ to $0.7770$
and lowers $S(T)$ from $0.8241$ to $0.8147$.
Both changes reduce the back-runner's remaining
informational advantage $Q(T)=S(T)-K(T)$.
Although the increase in $K(T)$ indicates a slightly less
accurate terminal estimate of $V$, the back-runner earns
more by exploiting private information more actively.

\section{Proof of the main results}
\label{sec:proof}

Throughout this section, fix
$T,\Sigma_0,\sigma,\kappa_I,\kappa_B>0$,
and use $\chi$ defined in \eqref{eq:private_filter_parameters}.
The auxiliary functions $Q,r$ are defined in
\eqref{eq:public_variance_definitions} and \eqref{eq:variance_ratio},
respectively. We use $n,D$ defined in
\eqref{eq:algebraic_coefficient_definitions} and $\Delta$ defined in
\eqref{eq:coefficient_denominator}.
The coefficients $h,C$ are defined in
\eqref{eq:informed_drift_coefficients}, and $\theta$ in
\eqref{eq:theta_definition}.
The filtering gains $g,j$ are defined in \eqref{eq:private_filter_gains}.
The constants $k_{\min},\Lambda_{\max}$ are defined in
\eqref{eq:coefficient_bound_constants}.

Throughout the paper, $|\cdot|$ denotes the Euclidean norm of
vectors and $\|\cdot\|$ the induced operator norm of matrices.
For a continuous vector-valued path $x$ and a continuous
matrix-valued path $M$, write
$\|x\|_\infty:=\sup_t|x(t)|$ and
$\|M\|_\infty:=\sup_t\|M(t)\|$,
with each supremum taken over the corresponding time domain.

We first prove Propositions~\ref{prop:coefficient_existence}
and~\ref{prop:coefficient_uniqueness} on the existence and uniqueness
of regular coefficient solutions.
We then establish admissibility in
Proposition~\ref{prop:candidate_implementation}.
Finally, we verify rational pricing and both traders' optimality
to prove Theorem~\ref{thm:market_equilibrium_existence}.

\subsection{Existence and uniqueness of the coefficient system}
\label{subsec:coefficient_existence}

We begin with several variance inequalities, sign properties and
differential identities for the coefficient system
\eqref{eq:coupled_coefficient_system}.

\begin{lemma}
\label{lem:coefficient_variance_gap}
For $\varepsilon>0$, let $A,b,\lambda\in C([0,T])$ and
$S,K\in C^1([0,T])$ satisfy
\begin{equation}
    \begin{gathered}
        S'(t)=-\sigma^2\lambda(t)^2,\qquad
        K'(t)=-\chi A(t)^2K(t)^2,\\
        \sigma^2\lambda(t)=S(t)A(t)+(S(t)-K(t))b(t),\qquad
        S(0)=K(0)=\Sigma_0.
    \end{gathered}
    \label{eq:variance_pricing_assumptions}
\end{equation}
Then $S\geq K>0$ on $[0,T]$.

If, in addition, $(S,K,v,w,H_B)$ is a regular coefficient
solution in the sense of
Definition~\ref{def:regular_coefficient_solution},
with $A,b,\lambda$ determined by
\eqref{eq:coefficient_recovery}, then
$\Delta>0$, $H_B\geq0$, $Q(0)=0$, and $Q(t)>0$ for $0<t\leq T$.
Moreover,
\begin{align}
    Q'(t)&=\varepsilon A(t)^2K(t)^2
        -\frac{2A(t)K(t)(A(t)+b(t))}{\sigma^2}Q(t)
        -\frac{(A(t)+b(t))^2}{\sigma^2}Q(t)^2,
    \label{eq:proof_variance_gap}\\
    n'(t)&=-A(t)+\lambda(t)(A(t)+b(t)+b(t)r(t))n(t)
        +\chi K(t)A(t)^2w(t).
    \label{eq:proof_n_equation}
\end{align}
\end{lemma}

\begin{proof}
Since $K(0)=\Sigma_0>0$, the equation for $K$ in
\eqref{eq:variance_pricing_assumptions} yields
$(1/K)'(t)=\chi A(t)^2$ before any possible first zero of $K$.
Integrating, we obtain
\[
    K(t)=\left[\Sigma_0^{-1}
             +\chi\int_0^t A(s)^2\,\mathrm ds\right]^{-1}.
\]
The continuity of $A$ on $[0,T]$ makes the right-hand side bounded away
from zero. Hence $K$ cannot reach zero, and this formula holds throughout
$[0,T]$.

The pricing relation in \eqref{eq:variance_pricing_assumptions} implies
$\sigma^2\lambda(t)=A(t)K(t)+(A(t)+b(t))Q(t)$. Hence,
\[
    \begin{aligned}
        Q'(t)&=S'(t)-K'(t)=\chi A(t)^2K(t)^2-\sigma^2\lambda(t)^2\\
        &=\varepsilon A(t)^2K(t)^2
          -\frac{2A(t)K(t)(A(t)+b(t))}{\sigma^2}Q(t)
          -\frac{(A(t)+b(t))^2}{\sigma^2}Q(t)^2.
    \end{aligned}
\]
Along a solution of \eqref{eq:variance_pricing_assumptions}, define
$\zeta(t):=[2A(t)K(t)(A(t)+b(t))+(A(t)+b(t))^2Q(t)]/\sigma^2$. Variation of constants yields
\begin{equation}
    Q(t)=\varepsilon\int_0^t A(s)^2K(s)^2
           \exp\left(-\int_s^t\zeta(u)\,\mathrm du\right)\mathrm ds.
    \label{eq:proof_variance_gap_representation}
\end{equation}
Thus $Q\geq0$ and $S=K+Q\geq K>0$.

For a regular coefficient solution, $v(T)=w(T)=H_B(T)=0$.
Hence \eqref{eq:algebraic_coefficient_definitions} and
\eqref{eq:coefficient_denominator} imply
$n(T)=0$, $D(T)=\kappa_I$, and
$\Delta(T)=\kappa_B\sigma^2\kappa_I>0$. By
Definition~\ref{def:regular_coefficient_solution}, $\Delta$ is continuous
and never vanishes, so it is positive on $[0,T]$.
With $Q(0)=0$, the third identity in
\eqref{eq:algebraic_compatibility} implies that $A(0)=0$ would force
$\lambda(0)=0$, contradicting the first identity
$D(0)A(0)+n(0)\lambda(0)=1$. Therefore $A$ is nonzero
on an initial interval. Since $K>0$ and $\varepsilon>0$,
\eqref{eq:proof_variance_gap_representation} implies $Q(t)>0$ for every $t>0$.

Using the equation for $H_B$ in \eqref{eq:coupled_coefficient_system}
and $H_B(T)=0$, we obtain
\begin{equation}
    H_B(t)=\kappa_B\int_t^T b(s)^2
          \exp\left(-2\int_t^s\lambda(u)A(u)\,\mathrm du\right)\mathrm ds
          \geq0.
    \label{eq:proof_HB_representation}
\end{equation}
Finally, adding the equations in
\eqref{eq:informed_marginal_equations} and using
\eqref{eq:algebraic_coefficient_definitions}
yields \eqref{eq:proof_n_equation}.
\end{proof}

For each fixed $\varepsilon>0$, the next lemma establishes
$A,b,\lambda>0$ and bounds uniform over all regular
coefficient solutions.

\begin{lemma}
\label{lem:coefficient_apriori_bounds}
For $\varepsilon>0$, every regular coefficient solution in the sense of
Definition~\ref{def:regular_coefficient_solution} satisfies
\eqref{eq:coefficient_bounds}.
In addition, $0\leq n\leq v$ and $D\geq\kappa_I$ on $[0,T]$.
\end{lemma}

\begin{proof}
At $t=T$, \eqref{eq:algebraic_compatibility} yields
\[
    A(T)=\frac1{\kappa_I},\qquad
    b(T)=\frac1{\kappa_B},\qquad
    \lambda(T)=\frac{S(T)/\kappa_I+Q(T)/\kappa_B}{\sigma^2}>0.
\]
Let $(t_0,T]$ be the maximal interval extending backwards from $T$ on which
$A,b>0$. On this interval, the third identity in
\eqref{eq:algebraic_compatibility} and
Lemma~\ref{lem:coefficient_variance_gap} imply $\lambda>0$ and $r\geq0$.
With the terminal conditions $v(T)=w(T)=0$, and hence $n(T)=0$,
equations \eqref{eq:informed_marginal_equations} and
\eqref{eq:proof_n_equation} yield
\begin{equation}
    \begin{aligned}
        v(t)&=\int_t^T A(s)
            \exp\left(-\int_t^s\theta(u)\,\mathrm du\right)\mathrm ds,\\
        w(t)&=-\int_t^T\lambda(s)b(s)v(s)
            \exp\left(-\int_t^s(\theta(u)-C(u))\,\mathrm du\right)\mathrm ds,\\
        n(t)&=\int_t^T\bigl(A(s)-\chi K(s)A(s)^2w(s)\bigr)
            \exp\left(-\int_t^s\lambda(u)(A(u)+b(u)+b(u)r(u))
                 \,\mathrm du\right)\mathrm ds.
    \end{aligned}
    \label{eq:proof_backward_representations}
\end{equation}
For $t\in(t_0,T]$, the first two representations imply
$v(t)\geq0$ and $w(t)\leq0$.
The third then implies $n(t)\geq0$, while
$D(t)=\kappa_I-\chi K(t)w(t)\geq\kappa_I$.
These inequalities also hold at $t_0$ by continuity.

Suppose that this interval does not extend to $0$ with strictly positive
$A,b$. At its left endpoint, at least one of $A,b$ vanishes. They cannot
both vanish: the third identity in \eqref{eq:algebraic_compatibility}
would imply $\lambda(t_0)=0$, contradicting its second identity
$\kappa_Bb(t_0)+H_B(t_0)\lambda(t_0)=1$.
To examine the numerators of $A$ and $b$ in
\eqref{eq:coefficient_recovery}, set
$\eta(t):=n(t)-H_B(t)$.

If $A(t_0)=0$, then $b(t_0)>0$.
The first and third identities in
\eqref{eq:algebraic_compatibility} yield
$\lambda(t_0)n(t_0)=1$ and
$\lambda(t_0)=Q(t_0)b(t_0)/\sigma^2$.
Since $Q(t_0)\geq0$, these identities imply $Q(t_0)>0$.
Equations \eqref{eq:proof_variance_gap}, \eqref{eq:proof_n_equation},
and the equation for $H_B$ in \eqref{eq:coupled_coefficient_system}
imply, at $t_0$,
\[
    Q'(t_0)=-\sigma^2\lambda(t_0)^2,\qquad
    n'(t_0)=b(t_0)(1+r(t_0)),\qquad
    H_B'(t_0)=-\kappa_Bb(t_0)^2.
\]
The numerator of $A$ in \eqref{eq:coefficient_recovery} is
$\kappa_B\sigma^2-Q\eta$, which vanishes at $t_0$. Using
$\eta(t_0)=\kappa_B\sigma^2/Q(t_0)$ and
$\eta'(t_0)=n'(t_0)-H_B'(t_0)=b(t_0)(1+r(t_0))+\kappa_Bb(t_0)^2$,
we obtain
\[
    \begin{aligned}
        (\kappa_B\sigma^2-Q\eta)'(t_0)
        &=-Q'(t_0)\eta(t_0)-Q(t_0)\eta'(t_0)\\
        &=\kappa_BQ(t_0)b(t_0)^2
          -Q(t_0)\bigl[b(t_0)(1+r(t_0))+\kappa_Bb(t_0)^2\bigr]\\
        &=-Q(t_0)b(t_0)(1+r(t_0)).
    \end{aligned}
\]
As the numerator vanishes at $t_0$, the quotient rule yields
$A'(t_0)=-Q(t_0)b(t_0)(1+r(t_0))/\Delta(t_0)<0$,
contradicting $A(t)>0$ immediately to the right of $t_0$.

If $b(t_0)=0$, then $A(t_0)>0$.
By \eqref{eq:algebraic_compatibility}, we have
$\lambda(t_0)H_B(t_0)=1$ and
$\sigma^2\lambda(t_0)=S(t_0)A(t_0)$.
The equations for $K,w$ in
\eqref{eq:coupled_coefficient_system} imply
$D'(t_0)=-\chi K(t_0)\lambda(t_0)A(t_0)w(t_0)$.
Equation \eqref{eq:proof_n_equation} and the equations for $H_B,S$
in \eqref{eq:coupled_coefficient_system} imply, at $t_0$,
\[
    \begin{gathered}
        H_B'(t_0)=2A(t_0),\qquad S'(t_0)=-\sigma^2\lambda(t_0)^2,\\
        n'(t_0)=-A(t_0)+\lambda(t_0)A(t_0)n(t_0)
                  +\chi K(t_0)A(t_0)^2w(t_0).
    \end{gathered}
\]
The numerator of $b$ in \eqref{eq:coefficient_recovery} is
$\sigma^2D+S\eta$, which vanishes at $t_0$.
Hence $\eta(t_0)=-\sigma^2D(t_0)/S(t_0)$.
Differentiating the numerator and using $\eta'(t_0)=n'(t_0)-H_B'(t_0)$,
$\sigma^2\lambda(t_0)=S(t_0)A(t_0)$, and
$D(t_0)A(t_0)+n(t_0)\lambda(t_0)=1$, we obtain
\[
    \begin{aligned}
        (\sigma^2D+S\eta)'(t_0)
        &=\sigma^2D'(t_0)+S'(t_0)\eta(t_0)+S(t_0)\eta'(t_0)\\
        &=-\sigma^2\chi K(t_0)\lambda(t_0)A(t_0)w(t_0)
          -\sigma^2\lambda(t_0)^2\eta(t_0)\\
        &\quad+S(t_0)\bigl[-3A(t_0)+\lambda(t_0)A(t_0)n(t_0)
                         +\chi K(t_0)A(t_0)^2w(t_0)\bigr]\\
        &=S(t_0)A(t_0)\bigl[D(t_0)A(t_0)+\lambda(t_0)n(t_0)-3\bigr]\\
        &=-2S(t_0)A(t_0).
    \end{aligned}
\]
As the numerator vanishes at $t_0$, the quotient rule yields
$b'(t_0)=-2S(t_0)A(t_0)/\Delta(t_0)<0$,
contradicting $b(t)>0$ immediately to the right of $t_0$.
The same argument
applies at $t_0=0$ with right derivatives. Hence $A,b,\lambda>0$ on
$[0,T]$, and \eqref{eq:proof_backward_representations} holds throughout.

Since $n,H_B\geq0$ and $D\geq\kappa_I$, the first two equations in
\eqref{eq:algebraic_compatibility} imply
$A\leq1/\kappa_I$ and $b\leq1/\kappa_B$.
Using $A\leq1/\kappa_I$ and the definition of $k_{\min}$ in
\eqref{eq:coefficient_bound_constants}, we obtain
\begin{equation}
    K(t)=\left(\Sigma_0^{-1}
                 +\chi\int_0^t A(s)^2\,\mathrm ds\right)^{-1}
          \geq k_{\min}.
    \label{eq:proof_private_variance_floor}
\end{equation}
Because $S'\leq0$ and $Q\geq0$, we have
$k_{\min}\leq K\leq S\leq\Sigma_0$. The third identity in
\eqref{eq:algebraic_compatibility} then implies
\[
    0<\lambda(t)=\frac{S(t)A(t)+Q(t)b(t)}{\sigma^2}
       \leq\frac{\Sigma_0}{\sigma^2}
                     \left(\frac1{\kappa_I}+\frac1{\kappa_B}\right)
       =\Lambda_{\max}.
\]
By \eqref{eq:proof_backward_representations}, $\theta(u)\geq0$ on $[t,T]$ implies
$0\leq v(t)\leq(T-t)/\kappa_I$.
Since $n(t)=v(t)+w(t)\geq0$ and $w(t)\leq0$,
we have $-v(t)\leq w(t)\leq0$ and $0\leq n(t)\leq v(t)$.
By \eqref{eq:proof_HB_representation}, $\lambda(u)A(u)\geq0$ and
$\kappa_B b(s)^2\leq1/\kappa_B$ imply
$0\leq H_B(t)\leq(T-t)/\kappa_B$. Finally,
$\Delta(t)=\kappa_B\sigma^2D(t)+Q(t)H_B(t)D(t)
+\kappa_BS(t)n(t)\geq\kappa_B\sigma^2\kappa_I$.
This proves all the bounds in \eqref{eq:coefficient_bounds}.
\end{proof}

The preceding estimates place every regular solution strictly inside a bounded
domain on which the coefficient functions are smooth.
We use these estimates in a Leray--Schauder degree argument
\cite{LeraySchauder34}.

\begin{proof}[Proof of Proposition~\ref{prop:coefficient_existence}]
We vary the time horizon $\tau$ from $0$ to $T$. For $\tau>0$, the
change of variables $s=t/\tau$ maps $[0,\tau]$ onto $[0,1]$.
We work in the Banach space $\mathcal X:=C([0,1];\mathbb R^5)$
with the supremum norm. For $z\in\mathcal X$ and $s\in[0,1]$, write
$z(s)=(\widetilde S(s),\widetilde K(s),\widetilde v(s),\widetilde w(s),
\widetilde H_B(s))$.
Define $\widetilde Q$ by the second
identity in \eqref{eq:public_variance_definitions},
$\widetilde n,\widetilde D$ by \eqref{eq:algebraic_coefficient_definitions},
and $\widetilde\Delta$ by \eqref{eq:coefficient_denominator},
replacing $(S,K,v,w,H_B)$ by
$(\widetilde S,\widetilde K,\widetilde v,\widetilde w,\widetilde H_B)$
pointwise throughout.
Set $\Delta_0:=\kappa_B\sigma^2\kappa_I$ and define
\begin{equation}
    \mathcal O:=
    \left\{
    z\in\mathcal X:
    \begin{array}{l}
        k_{\min}/2<\widetilde S(s),\widetilde K(s)<\Sigma_0+1,\\
        |\widetilde v(s)|,|\widetilde w(s)|<T/\kappa_I+1,\\
        |\widetilde H_B(s)|<T/\kappa_B+1,\quad \widetilde\Delta(s)>\Delta_0/2
    \end{array}
    \quad\forall s\in[0,1]
    \right\}.
    \label{eq:proof_degree_domain}
\end{equation}
Since $z$ and $\widetilde\Delta$ are continuous on
the compact interval $[0,1]$ for each $z\in\mathcal O$,
the strict inequalities in \eqref{eq:proof_degree_domain}
hold uniformly in $s$. Hence $\mathcal O$ is a bounded
open subset of $\mathcal X$.
On $\overline{\mathcal O}$, $\widetilde S,\widetilde K,\widetilde\Delta$
have strictly positive lower bounds. For each $z\in\overline{\mathcal O}$,
define $\widetilde r$ by \eqref{eq:variance_ratio},
$\widetilde A,\widetilde b,\widetilde\lambda$ by
\eqref{eq:coefficient_recovery}, and $\widetilde C,\widetilde\theta$
by \eqref{eq:informed_drift_coefficients} and
\eqref{eq:theta_definition}, respectively, replacing each function
on the right-hand side by its tilded counterpart.

For $\tau>0$, applying the change of variables $t=\tau s$ to
\eqref{eq:coupled_coefficient_system} with horizon $\tau$ and integrating
yields the fixed point equation $z=\mathcal T_\tau z$, where the operator
$\mathcal T_\tau:\overline{\mathcal O}\to\mathcal X$
is~defined~for~$0\leq\tau\leq T$~by
\begin{equation}
    (\mathcal T_\tau z)(s)=
    \begin{pmatrix}
        \displaystyle\Sigma_0-\tau\int_0^s\sigma^2\widetilde\lambda(u)^2\,\mathrm du\\[1ex]
        \displaystyle\Sigma_0-\tau\int_0^s\chi\widetilde A(u)^2\widetilde K(u)^2\,\mathrm du\\[1ex]
        \displaystyle\tau\int_s^1\bigl(\widetilde A(u)-\widetilde\theta(u)\widetilde v(u)\bigr)\,\mathrm du\\[1ex]
        \displaystyle-\tau\int_s^1
          \bigl(\widetilde\lambda(u)\widetilde b(u)\widetilde v(u)
          +(\widetilde\theta(u)-\widetilde C(u))\widetilde w(u)\bigr)\,\mathrm du\\[1ex]
        \displaystyle\tau\int_s^1
          \bigl(\kappa_B\widetilde b(u)^2-2\widetilde\lambda(u)\widetilde A(u)\widetilde H_B(u)\bigr)\,\mathrm du
    \end{pmatrix}.
    \label{eq:proof_mixed_integral_map}
\end{equation}
For $x=(S,K,v,w,H_B)\in\mathbb R^5$, let $\Delta(x,\varepsilon)$ denote
the expression in \eqref{eq:coefficient_denominator} evaluated at $x$
and $\varepsilon$. Define
\[
    \mathcal D:=
    \left\{
    x\in\mathbb R^5:
    \begin{array}{l}
        k_{\min}/2\leq S,K\leq\Sigma_0+1,\\
        |v|,|w|\leq T/\kappa_I+1,\\
        |H_B|\leq T/\kappa_B+1,\quad \Delta(x,\varepsilon)\geq\Delta_0/2
    \end{array}
    \right\}.
\]
Then $\mathcal D$ is compact and $z(s)\in\mathcal D$ for every
$z\in\overline{\mathcal O}$ and $s\in[0,1]$.
Let $\mathbf F(x,\varepsilon)\in\mathbb R^5$ denote the right-hand
side of the differential equations in \eqref{eq:coupled_coefficient_system}
evaluated at $x$.
Since $S$ and $\Delta(x,\varepsilon)$ have strictly positive lower bounds on
$\mathcal D$, the map $x\mapsto\mathbf F(x,\varepsilon)$ is smooth
in a neighborhood of $\mathcal D$ and hence uniformly continuous
and bounded on $\mathcal D$.
It follows from \eqref{eq:proof_mixed_integral_map} that
$(\tau,z)\mapsto\mathcal T_\tau z$ is continuous in the supremum norm.

Set $M:=\sup_{x\in\mathcal D}|\mathbf F(x,\varepsilon)|$.
By \eqref{eq:proof_mixed_integral_map}, the paths $\mathcal T_\tau z$
are uniformly bounded for $\tau\in[0,T]$ and $z\in\overline{\mathcal O}$
and satisfy
\[
    (\mathcal T_\tau z)'(s)=\tau\mathbf F(z(s),\varepsilon),
    \qquad \|(\mathcal T_\tau z)'\|_\infty\leq TM.
\]
Thus they are equicontinuous. By the Arzel\`a--Ascoli theorem,
$(\tau,z)\mapsto\mathcal T_\tau z$ is a compact homotopy.

Suppose that $\tau>0$ and $z\in\overline{\mathcal O}$ satisfies
$z=\mathcal T_\tau z$. Then $z\in C^1([0,1];\mathbb R^5)$ and
$z'(s)=\tau\mathbf F(z(s),\varepsilon)$.
For $0\leq t\leq\tau$, define $(S,K,v,w,H_B)(t):=z(t/\tau)$.
By the chain rule, $(S,K,v,w,H_B)$ satisfies the differential
equations in \eqref{eq:coupled_coefficient_system}.
Moreover, \eqref{eq:proof_mixed_integral_map} implies
$S(0)=K(0)=\Sigma_0$ and $v(\tau)=w(\tau)=H_B(\tau)=0$.
Since the time change preserves the range
of each component, $S,K,\Delta$ remain strictly positive.
Thus $(S,K,v,w,H_B)$ is a regular coefficient solution on $[0,\tau]$.

Applying Lemmas~\ref{lem:coefficient_variance_gap} and
\ref{lem:coefficient_apriori_bounds} on $[0,\tau]$ and using
$\tau\leq T$, we obtain, for every $s\in[0,1]$,
\[
    k_{\min}\leq\widetilde K(s)\leq\widetilde S(s)\leq\Sigma_0,\qquad
    |\widetilde v(s)|,|\widetilde w(s)|\leq T/\kappa_I,\qquad
    0\leq\widetilde H_B(s)\leq T/\kappa_B,\qquad
    \widetilde\Delta(s)\geq\Delta_0.
\]
Comparing these bounds with \eqref{eq:proof_degree_domain}, we conclude
that every such fixed point lies in $\mathcal O$.
At $\tau=0$, $\mathcal T_0z=z_0$ for every $z\in\overline{\mathcal O}$,
where $z_0(s):=(\Sigma_0,\Sigma_0,0,0,0)$ for $s\in[0,1]$.
At $z_0$, $\widetilde Q=\widetilde n=0$ and $\widetilde D=\kappa_I$,
so $\widetilde\Delta=\Delta_0$ and $z_0\in\mathcal O$.
Hence no $\mathcal T_\tau$ has a fixed point on $\partial\mathcal O$.

We write $\deg_{\mathrm{LS}}(F,\mathcal O,0)$ for the Leray--Schauder
degree of $F$ on $\mathcal O$ at $0$, and let $I$ denote the identity
operator on $\mathcal X$. By homotopy invariance and normalization,
\[
    \deg_{\mathrm{LS}}(I-\mathcal T_T,\mathcal O,0)
    =\deg_{\mathrm{LS}}(I-\mathcal T_0,\mathcal O,0)
    =\deg_{\mathrm{LS}}(I,\mathcal O,z_0)=1.
\]
The nonzero degree ensures the existence of a
fixed point of $\mathcal T_T$, hence a regular solution of
\eqref{eq:coupled_coefficient_system} on $[0,T]$.
For every regular coefficient solution,
Lemmas~\ref{lem:coefficient_variance_gap} and
\ref{lem:coefficient_apriori_bounds} establish
\eqref{eq:coefficient_bounds}, $Q(0)=0$, and $Q(t)>0$ for $0<t\leq T$.
\end{proof}

To prove Proposition~\ref{prop:coefficient_uniqueness}, we first
consider the deterministic coefficient system at $\varepsilon=0$
under the regularity requirements of
Definition~\ref{def:regular_coefficient_solution}.
This extension concerns only the coefficient equations and does
not require defining an observation process at zero precision.

\begin{lemma}
\label{lem:zero_precision_coefficients}
At $\varepsilon=0$, we have $\chi=\sigma^{-2}$.
System \eqref{eq:coupled_coefficient_system} has exactly one regular
solution in the sense of Definition~\ref{def:regular_coefficient_solution},
denoted by $z^0$.
\end{lemma}

\begin{proof}
Let $(S,K,v,w,H_B)$ be any regular solution at $\varepsilon=0$.
Repeating the calculation leading to
\eqref{eq:proof_variance_gap_representation} with
$\varepsilon=0$ yields $Q\equiv0$. Thus $S=K$, $r=0$, and
\eqref{eq:algebraic_compatibility} reduces to
\begin{equation}
    \lambda(t)=S(t)A(t)/\sigma^2,\qquad
    \kappa_I A(t)+v(t)\lambda(t)=1,\qquad
    \kappa_Bb(t)+H_B(t)\lambda(t)=1.
    \label{eq:zero_precision_compatibility}
\end{equation}
In the first identity of \eqref{eq:algebraic_compatibility}, the terms
involving $w$ cancel because $\chi K(t)A(t)=\lambda(t)$.
The first two identities in \eqref{eq:zero_precision_compatibility}
exclude $A(t)=0$, since this would imply $\lambda(t)=0$ and contradict
$\kappa_I A(t)+v(t)\lambda(t)=1$. Continuity of $A$ and $A(T)=1/\kappa_I>0$
therefore imply $A>0$ on $[0,T]$. The first identity in
\eqref{eq:zero_precision_compatibility} and $S>0$ then imply $\lambda>0$.

Combining \eqref{eq:zero_precision_compatibility} with the equations for
$S,v$ in \eqref{eq:coupled_coefficient_system} yields
\[
    v'(t)=-\kappa_I A(t)^2,\qquad
    S'(t)=-S(t)^2A(t)^2/\sigma^2.
\]
Set $c(t):=v(t)+\kappa_I\sigma^2/S(t)$. Then
\[
    c'(t)=v'(t)-\frac{\kappa_I\sigma^2S'(t)}{S(t)^2}
          =-\kappa_I A(t)^2+\kappa_I A(t)^2=0,
\]
so $c$ is constant. Moreover, the first two identities in
\eqref{eq:zero_precision_compatibility} yield
\[
    \lambda(t)c=\lambda(t)\left(v(t)+\frac{\kappa_I\sigma^2}{S(t)}\right)
                =v(t)\lambda(t)+\kappa_I A(t)=1.
\]
Hence $\lambda=1/c$.
Write $s:=S(T)>0$. The terminal condition $v(T)=0$ implies
$c=\kappa_I\sigma^2/s$ and
$\lambda=1/c=s/(\kappa_I\sigma^2)$. Integrating
$S'(t)=-\sigma^2\lambda^2$ with $S(0)=\Sigma_0$ yields
$S(t)=\Sigma_0-\sigma^2\lambda^2t$.
Substituting $t=T$ and $\lambda=s/(\kappa_I\sigma^2)$
into the expression for $S(t)$ yields the quadratic equation
and its unique positive root
\begin{equation}
    s+\frac{Ts^2}{\sigma^2\kappa_I^2}=\Sigma_0,\qquad
    s=\frac{2\Sigma_0}
       {1+\sqrt{1+4T\Sigma_0/(\sigma^2\kappa_I^2)}}.
    \label{eq:zero_precision_terminal_variance}
\end{equation}
We denote the zero-precision coefficients by a superscript $0$.
The first two identities in
\eqref{eq:zero_precision_compatibility} determine $A^0,v^0$
from $S^0,\lambda^0$.
Thus every regular zero-precision solution must satisfy
\begin{equation}
    \begin{aligned}
        &S^0(t)=K^0(t)=\Sigma_0-\sigma^2(\lambda^0)^2t,\qquad
        \lambda^0=\frac{s}{\kappa_I\sigma^2},\\
        &A^0(t)=\frac{s}{\kappa_I S^0(t)},\qquad
        v^0(t)=\kappa_I\sigma^2
                    \left(\frac1s-\frac1{S^0(t)}\right).
    \end{aligned}
    \label{eq:zero_precision_coefficients}
\end{equation}

The functions in \eqref{eq:zero_precision_coefficients} satisfy
$S^0(t)=K^0(t)\geq s>0$, so that $v^0(t)\geq0$.
We next solve the first equation in
\eqref{eq:back_runner_coefficient_equations} for $H_B^0$,
determine $b^0(t)=(1-\lambda^0H_B^0(t))/\kappa_B$
from the third identity in
\eqref{eq:zero_precision_compatibility},
and then solve the equation for $w$ in
\eqref{eq:informed_marginal_equations}.
At $\varepsilon=0$, these terminal equations become
\begin{equation}
    \begin{aligned}
        (H_B^0)'(t)&=2\lambda^0 A^0(t)H_B^0(t)
                       -(1-\lambda^0 H_B^0(t))^2/\kappa_B,
        &H_B^0(T)&=0,\\
        (w^0)'(t)&=\lambda^0 b^0(t)v^0(t)
                   +(2\lambda^0 A^0(t)+\lambda^0 b^0(t))w^0(t),
        &w^0(T)&=0.
    \end{aligned}
    \label{eq:zero_precision_remaining_coefficients}
\end{equation}
Reversing time, set $\widetilde H_B(u):=H_B^0(T-u)$. Then
\[
    \widetilde H_B'(u)=\frac{(1-\lambda^0\widetilde H_B(u))^2}{\kappa_B}
           -2\lambda^0A^0(T-u)\widetilde H_B(u),\qquad \widetilde H_B(0)=0.
\]
The right-hand side is continuous in $u$ and locally Lipschitz in
$\widetilde H_B$, so the Picard--Lindel\"of theorem ensures a unique local
solution. At $\widetilde H_B=0$ and $\widetilde H_B=1/\lambda^0$,
the corresponding values of $\widetilde H_B'(u)$ are
$1/\kappa_B>0$ and $-2A^0(T-u)<0$, respectively.
These signs keep the solution nonnegative and prevent it
from reaching $\widetilde H_B=1/\lambda^0$ from below.
By the ODE continuation theorem, the bound
$0\leq\widetilde H_B<1/\lambda^0$ ensures that the solution
extends to $[0,T]$. Thus
$0\leq H_B^0<1/\lambda^0$ and $b^0>0$.
By variation of constants, the linear terminal equation for $w^0$
in \eqref{eq:zero_precision_remaining_coefficients}
has a unique solution with the same integral form as the second
identity in \eqref{eq:proof_backward_representations}.
Since $\lambda^0b^0v^0\geq0$, this representation implies
$w^0\leq0$.

The constructed coefficients $S^0,A^0,v^0,b^0,H_B^0,\lambda^0$
satisfy \eqref{eq:zero_precision_compatibility}. Moreover,
\[
    \Delta^0(t)=\kappa_B\sigma^2D^0(t)+\kappa_BS^0(t)n^0(t)
                =\kappa_B(\sigma^2\kappa_I+S^0(t)v^0(t))
                \geq\kappa_B\sigma^2\kappa_I>0.
\]
Since $\Delta^0>0$, these algebraic relations imply that
$A^0,b^0,\lambda^0$ satisfy \eqref{eq:coefficient_recovery}.
Substitution verifies \eqref{eq:coupled_coefficient_system}
and its initial and terminal conditions.
Thus $(S^0,K^0,v^0,w^0,H_B^0)$ is a regular coefficient solution.
Uniqueness follows from
\eqref{eq:zero_precision_coefficients} and the uniqueness of the two terminal
problems \eqref{eq:zero_precision_remaining_coefficients}.
\end{proof}

To study uniqueness for sufficiently small positive precisions,
we use a shooting argument.
Keeping $S(0)=K(0)=\Sigma_0$, we treat
$a:=(v(0),w(0),H_B(0))\in\mathbb R^3$
as the shooting parameter.
For $a=(a_1,a_2,a_3)$, let $z(t;a,\varepsilon)$ denote
the solution of the differential equations in
\eqref{eq:coupled_coefficient_system} with
$z(0)=(\Sigma_0,\Sigma_0,a_1,a_2,a_3)$.
Whenever the solution exists on $[0,T]$, define the shooting map
$\mathcal R(a,\varepsilon):=(v(T),w(T),H_B(T))$.
The terminal conditions in
\eqref{eq:coupled_coefficient_system} hold if and only if
$\mathcal R(a,\varepsilon)=0$.
The zero-precision solution corresponds to
$a^0:=(v^0(0),w^0(0),H_B^0(0))$.
For a vector-valued function $F$ of a vector variable $x$,
$\partial_x F$ denotes its Jacobian matrix.

For $z=(S,K,v,w,H_B)$, let $\Delta(z,\varepsilon)$ denote
the expression in \eqref{eq:coefficient_denominator}
evaluated at $z$ and $\varepsilon$.
Let $\mathbf F(z,\varepsilon)\in\mathbb R^5$ denote the
right-hand side of the differential equations in
\eqref{eq:coupled_coefficient_system}.
Thus $\partial_a\mathcal R\in\mathbb R^{3\times3}$ and
$\partial_z\mathbf F\in\mathbb R^{5\times5}$.
The following lemma establishes that $\mathcal R$ is $C^1$ and
$\partial_a\mathcal R(a^0,0)$ is invertible, allowing us to apply the implicit
function theorem.

\begin{lemma}
\label{lem:zero_precision_nondegeneracy}
Let $z^0$ be the solution in
Lemma~\ref{lem:zero_precision_coefficients},
with initial parameter $a^0$.
The shooting map $\mathcal R$ is $C^1$ near $(a^0,0)$, and
$\partial_a\mathcal R(a^0,0)$ is invertible.
\end{lemma}

\begin{proof}
Set $p:=(a,\varepsilon)\in\mathbb R^4$ and write $z_p(t):=z(t;a,\varepsilon)$.
Lemma~\ref{lem:residual_map_regularity} in
Appendix~\ref{app:residual_map_regularity} establishes that,
for $p$ sufficiently close to $(a^0,0)$,
the initial-value problem \eqref{eq:shooting_initial_value_problem}
has a unique solution $z_p$ on $[0,T]$.
This solution satisfies $S,K,\Delta>0$ and is continuously
differentiable with respect to $p$.
In particular, $\mathcal R$ is $C^1$ near $(a^0,0)$.

Let $\delta a\in\mathbb R^3$ be a vector in the kernel of
$\partial_a\mathcal R(a^0,0)$.
With $\varepsilon=0$ fixed, we use $\delta$ to denote first variations
with respect to $a$ at $a^0$ in the direction $\delta a$. In particular,
\[
    \delta z(t):=\left.\frac{\mathrm d}{\mathrm d\iota}
    z(t;a^0+\iota\delta a,0)\right|_{\iota=0}
    =\partial_a z(t;a^0,0)\delta a.
\]
Write $\delta z(t)=(\delta S(t),\delta K(t),\delta v(t),
\delta w(t),\delta H_B(t))^\top$.
Set $M_p(t):=\partial_p z_p(t)\in\mathbb R^{5\times4}$.
Then $\delta z(t)=M_{(a^0,0)}(t)\binom{\delta a}{0}$.
Multiplying \eqref{eq:residual_parameter_variations} at
$p=(a^0,0)$ on the right by $\binom{\delta a}{0}$, we obtain
\[
    (\delta z)'(t)=\partial_z\mathbf F(z^0(t),0)\delta z(t),
    \qquad
    \delta z(0)=(0,0,\delta a_1,\delta a_2,\delta a_3)^\top.
\]
Since $\delta a$ lies in the kernel of
$\partial_a\mathcal R(a^0,0)$, we have
\[
    (\delta v(T),\delta w(T),\delta H_B(T))^\top
    =\partial_a\mathcal R(a^0,0)\delta a=0.
\]
For every nearby initial-value solution at $\varepsilon=0$,
the calculation leading to
\eqref{eq:proof_variance_gap_representation} yields $Q\equiv0$.
As in the proof of Lemma~\ref{lem:zero_precision_coefficients},
set $c(t):=v(t)+\kappa_I\sigma^2/S(t)$.
The identities $c'=0$ and $\lambda=1/c$ hold for these solutions,
since their derivation does not use the terminal conditions.
Since $Q=S-K=0$ and $c'=0$, we have
$\delta K=\delta S$ and $(\delta c)'=0$.
Taking first variations of $\lambda=1/c$,
$S'(t)=-\sigma^2\lambda^2$, and
$c=v(T)+\kappa_I\sigma^2/S(T)$,
and using $\delta S(0)=\delta v(T)=0$, we obtain
\begin{equation}
    \delta\lambda=-(\lambda^0)^2\delta c,\qquad
    \delta S(t)=-2\sigma^2\lambda^0 t\,\delta\lambda,\qquad
    \delta c=-\frac{\kappa_I\sigma^2}{s^2}\delta S(T),
    \label{eq:zero_precision_variations}
\end{equation}
where $s=S^0(T)$ is determined by
\eqref{eq:zero_precision_terminal_variance}.
Combining \eqref{eq:zero_precision_variations} with
$\lambda^0=s/(\kappa_I\sigma^2)$ from
\eqref{eq:zero_precision_coefficients}, we obtain
$\bigl(1+2Ts/(\sigma^2\kappa_I^2)\bigr)\delta c=0$.
Since $s>0$, it follows that
$\delta c=\delta\lambda=\delta S=\delta K=0$.
The definition of $c$ and the first identity in
\eqref{eq:zero_precision_compatibility} then imply
$\delta v=\delta A=0$.

The third identity in \eqref{eq:zero_precision_compatibility}
implies $\delta b(t)=-(\lambda^0/\kappa_B)\delta H_B(t)$.
Taking the first variation of the equation for $H_B$ in
\eqref{eq:coupled_coefficient_system}, we obtain
\[
    (\delta H_B)'(t)
    =2\lambda^0 A^0(t)\delta H_B(t)-2\kappa_B b^0(t)\delta b(t)
    =2\lambda^0(A^0(t)+b^0(t))\delta H_B(t),
    \qquad \delta H_B(T)=0.
\]
Uniqueness for this linear terminal-value problem implies
$\delta H_B=0$, and hence $\delta b=0$.
The first variation of the second equation in
\eqref{eq:zero_precision_remaining_coefficients} now yields
\[
    (\delta w)'(t)=\lambda^0(2A^0(t)+b^0(t))\delta w(t),
    \qquad \delta w(T)=0.
\]
By the same argument, $\delta w=0$.
Thus
$\delta a=(\delta v(0),\delta w(0),\delta H_B(0))^\top=0$.
The Jacobian $\partial_a\mathcal R(a^0,0)$ is a $3\times3$
matrix with trivial kernel and is therefore invertible.
\end{proof}

Local uniqueness near $z^0$ alone does not exclude other regular solutions.
We use the uniform bounds of Proposition~\ref{prop:coefficient_existence}
to show that, for sufficiently small precision, every regular solution has
its initial parameter $a=(v(0),w(0),H_B(0))$ in the neighborhood where local
uniqueness applies.

\begin{proof}[Proof of Proposition~\ref{prop:coefficient_uniqueness}]
Let $\mathcal V_0$ be the open neighborhood of $(a^0,0)$
given by Lemma~\ref{lem:residual_map_regularity}.
By Lemma~\ref{lem:zero_precision_coefficients},
$\mathcal R(a^0,0)=0$.
Lemma~\ref{lem:zero_precision_nondegeneracy} shows that
$\mathcal R$ is $C^1$ near $(a^0,0)$ and that
$\partial_a\mathcal R(a^0,0)$ is invertible.
By the implicit function theorem, there exist an open
neighborhood $\mathcal V$ of $a^0$ and
$\delta_{\mathrm{loc}}>0$ with
$\mathcal V\times(-\delta_{\mathrm{loc}},\delta_{\mathrm{loc}})
\subseteq\mathcal V_0$
such that, for each $|\varepsilon|<\delta_{\mathrm{loc}}$,
the equation $\mathcal R(a,\varepsilon)=0$
has exactly one root $a(\varepsilon)$ in $\mathcal V$.
Moreover, the map $\varepsilon\mapsto a(\varepsilon)$ is $C^1$
and $a(0)=a^0$.

Set $\bar\varepsilon:=\sigma^{-2}$.
For $0<\varepsilon\leq\bar\varepsilon$, we have
$\chi\leq2\sigma^{-2}$, so \eqref{eq:coefficient_bound_constants}
implies
$k_{\min}\geq\underline k:=
(\Sigma_0^{-1}+2\sigma^{-2}T/\kappa_I^2)^{-1}>0$.
By \eqref{eq:coefficient_bounds}, every regular solution
takes values in the compact set
\begin{equation}
    \mathcal K:=\left\{(S,K,v,w,H_B)\in\mathbb R^5:
        \begin{gathered}
            \underline k\leq K\leq S\leq\Sigma_0,\qquad
            0\leq v\leq T/\kappa_I,\\
            -v\leq w\leq0,\qquad
            0\leq H_B\leq T/\kappa_B
        \end{gathered}\right\}.
    \label{eq:uniqueness_compact_set}
\end{equation}
For every $(z,\varepsilon)\in
\mathcal K\times[0,\bar\varepsilon]$,
\eqref{eq:uniqueness_compact_set} implies
$Q,n,H_B\geq0$ and $w\leq0$.
By \eqref{eq:algebraic_coefficient_definitions} and
\eqref{eq:coefficient_denominator}, we have
$D\geq\kappa_I$ and $\Delta\geq\kappa_B\sigma^2\kappa_I$.
Since $S$ and $\Delta$ are bounded away from zero,
$\mathbf F$ is continuous on the compact set
$\mathcal K\times[0,\bar\varepsilon]$.
Set $M_F:=\sup_{(z,\varepsilon)\in
\mathcal K\times[0,\bar\varepsilon]}
|\mathbf F(z,\varepsilon)|<\infty$.

Let $\varepsilon_m\downarrow0$, with
$0<\varepsilon_m\leq\bar\varepsilon$.
For each $m\geq1$, let $z^m$ be any regular coefficient
solution at $\varepsilon=\varepsilon_m$.
Since $z^m(t)\in\mathcal K$, the paths are uniformly bounded. Moreover,
\[
    |z^m(t)-z^m(s)|
    \leq\int_s^t|\mathbf F(z^m(u),\varepsilon_m)|\,\mathrm du
    \leq M_F|t-s|,\qquad 0\leq s\leq t\leq T.
\]
Thus the paths are equicontinuous.
By the Arzel\`a--Ascoli theorem, there exists a subsequence
$(z^{m_j})_{j\geq1}$ of $(z^m)_{m\geq1}$ converging uniformly
on $[0,T]$ to a continuous path
$\bar z=(\bar S,\bar K,\bar v,\bar w,\bar H_B)$
taking values in $\mathcal K$.
Uniform continuity of $\mathbf F$ on the compact set
$\mathcal K\times[0,\bar\varepsilon]$ implies
\[
    \sup_{t\in[0,T]}
    |\mathbf F(z^{m_j}(t),\varepsilon_{m_j})-\mathbf F(\bar z(t),0)|
    \longrightarrow0\qquad\text{as }j\to\infty.
\]
Integrating the differential equations in
\eqref{eq:coupled_coefficient_system} for $z^{m_j}$
from $0$ to $t$ and passing to the limit as $j\to\infty$,
we obtain
\[
    \bar z(t)=\bar z(0)+\int_0^t\mathbf F(\bar z(u),0)\,\mathrm du.
\]
The integrand is continuous, so $\bar z\in C^1$ and
$\bar z'(t)=\mathbf F(\bar z(t),0)$.
Uniform convergence also preserves the boundary conditions
$\bar S(0)=\bar K(0)=\Sigma_0$ and
$\bar v(T)=\bar w(T)=\bar H_B(T)=0$.
Since $\bar z(t)\in\mathcal K$, we have
$\bar S(t),\bar K(t)\geq\underline k>0$ and
$\Delta(\bar z(t),0)\geq\kappa_B\sigma^2\kappa_I>0$
for all $t\in[0,T]$.
Thus $\bar z$ is a regular solution at $\varepsilon=0$
and hence equals $z^0$ by Lemma~\ref{lem:zero_precision_coefficients}.

It follows that there exists $\delta_{\mathrm{all}}>0$ such that
the initial parameter $a$ of every regular coefficient solution
with $0<\varepsilon<\delta_{\mathrm{all}}$ belongs to $\mathcal V$.
Otherwise, there would exist $\varepsilon_m\downarrow0$
and corresponding regular coefficient solutions
$z^m=(S^m,K^m,v^m,w^m,H_B^m)$ with
$a^m:=(v^m(0),w^m(0),H_B^m(0))\notin\mathcal V$.
By the preceding argument, a subsequence
$(z^{m_j})_{j\geq1}$ converges uniformly to $z^0$ on $[0,T]$.
Hence $a^{m_j}\to a^0$.
Since $\mathcal V$ is an open neighborhood of $a^0$,
we have $a^{m_j}\in\mathcal V$ for all sufficiently large $j$,
a contradiction.

With $\varepsilon_*$ defined in
\eqref{eq:precision_threshold}, set
\begin{equation}
    \varepsilon_{\mathrm{uni}}
       :=\frac12\min\{\varepsilon_*,\bar\varepsilon,
                      \delta_{\mathrm{loc}},\delta_{\mathrm{all}}\}>0.
    \label{eq:uniqueness_precision_range}
\end{equation}
For $0<\varepsilon\leq\varepsilon_{\mathrm{uni}}$,
Proposition~\ref{prop:coefficient_existence} ensures the existence
of a regular coefficient solution.
Since $\varepsilon<\delta_{\mathrm{all}}$, the initial parameter
$a$ of every regular coefficient solution belongs to $\mathcal V$.
The terminal conditions imply $\mathcal R(a,\varepsilon)=0$.
As $\varepsilon<\delta_{\mathrm{loc}}$, the implicit function
theorem ensures that this equation has exactly one root in
$\mathcal V$.
Together with $S(0)=K(0)=\Sigma_0$, this root determines all five
initial values.
Since \eqref{eq:shooting_initial_value_problem} has a unique solution
by Lemma~\ref{lem:residual_map_regularity}, all regular coefficient
solutions coincide on $[0,T]$.
The coefficient formulas \eqref{eq:coefficient_recovery} and
\eqref{eq:private_filter_gains}, together with the initial
values $P_0=m_0=\mu$, then determine a unique candidate
within the stated construction.
\end{proof}

\subsection{Admissibility}
\label{subsec:filtering_admissibility}

\begin{proof}[Proof of Proposition~\ref{prop:candidate_implementation}]
Fix a regular coefficient solution $(S,K,v,w,H_B)$.
By Definition~\ref{def:regular_coefficient_solution},
$\Delta(t)\ne0$ for every $t\in[0,T]$.
Equations \eqref{eq:coefficient_recovery} and
\eqref{eq:private_filter_gains} then imply that
$A,b,\lambda,g,j\in C^1([0,T])$.
Hence these coefficients are bounded on $[0,T]$.
Moreover, $\lambda>0$ by \eqref{eq:coefficient_bounds}.

We first show that the candidate trading rates
$\widehat\alpha$ and $\widehat\beta$ can be written as
measurable functions of the traders' respective observation histories.
For $l\in C^1([0,T])$ and any continuous path $y$ with
$y_0=0$, integration by parts yields
\begin{equation}
    \int_0^t l(s)\,\mathrm dy_s
    =l(t)y_t-\int_0^t l'(s)y_s\,\mathrm ds.
    \label{eq:observation_integral_representation}
\end{equation}
The Riemann--Stieltjes integral on the left of
\eqref{eq:observation_integral_representation} exists since
$l$ has bounded variation and $y$ is continuous.
For the observation processes $Y$ and $R$ in
\eqref{eq:observations}, \eqref{eq:observation_integral_representation}
also holds almost surely when the integral on the left is
interpreted as an It\^o integral.
In particular, by \eqref{eq:linear_price_candidate},
\[
    P_t=\mu+\int_0^t\lambda(s)\,\mathrm dY_s
       =\mu+\lambda(t)Y_t-\int_0^t\lambda'(s)Y_s\,\mathrm ds,
\]
so $P_t$ is a measurable function of $Y_{[0,t]}$.

To recover $q_t=m_t-P_t$ from $(Y,R)$, set
$\Phi(t):=\exp\bigl(\int_0^t[g(s)(A(s)+b(s))+j(s)A(s)]\,\mathrm ds\bigr)$.
Subtracting \eqref{eq:linear_price_candidate} from
\eqref{eq:private_estimate_update} and using $\Phi$ as an
integrating factor, we obtain
\begin{equation}
    q_t=\frac{1}{\Phi(t)}
    \left(\int_0^t\Phi(s)[g(s)-\lambda(s)]\,\mathrm dY_s
          +\int_0^t\Phi(s)j(s)\,\mathrm dR_s\right).
    \label{eq:private_state_history}
\end{equation}
Since $\Phi(g-\lambda),\Phi j\in C^1([0,T])$,
\eqref{eq:observation_integral_representation} applies to both integrals.
Thus $P_t$ and $q_t$ are continuous in $t$ and Lipschitz continuous
in the observation paths under the supremum norm, uniformly in $t$.
Hence $\widehat\alpha_t$ and $\widehat\beta_t$ are jointly measurable
functions of $(t,V,Y_{[0,t]})$ and $(t,Y_{[0,t]},R_{[0,t]})$,
respectively.

Next, under \eqref{eq:gaussian_trading_strategies},
substituting
\eqref{eq:observations} into \eqref{eq:linear_price_candidate}
and \eqref{eq:private_estimate_update} yields
\begin{equation}
    \begin{aligned}
        \mathrm dP_t
        &=\lambda(t)[A(t)(V-P_t)+b(t)(m_t-P_t)]\,\mathrm dt
          +\sigma\lambda(t)\,\mathrm dW_t^Y,
          \qquad P_0=\mu,\\
        \mathrm dm_t
        &=A(t)[g(t)+j(t)](V-m_t)\,\mathrm dt
          +\sigma g(t)\,\mathrm dW_t^Y
          +\sigma_\varepsilon j(t)\,\mathrm dW_t^R,
          \qquad m_0=\mu.
    \end{aligned}
    \label{eq:candidate_state_system}
\end{equation}
Together with $\mathrm dV=0$,
\eqref{eq:candidate_state_system} is a linear system with
bounded deterministic coefficients.
Since $\mathbb E[V^2]<\infty$, standard results for linear
stochastic differential equations ensure a pathwise unique,
nonexplosive $\mathbb G$-adapted strong solution on $[0,T]$, with
$\mathbb E\sup_{0\leq t\leq T}(|P_t|^2+|m_t|^2)<\infty$.
The solution $(P,m)$ of \eqref{eq:candidate_state_system}
determines the candidate trading rates $\widehat\alpha$
and $\widehat\beta$. Substituting these rates into
\eqref{eq:observations}, we obtain $Y$ and $R$.
Applying \eqref{eq:linear_price_candidate} to $Y$ and
\eqref{eq:private_estimate_update} to $(Y,R)$ recovers
the same processes $P$ and $m$, respectively.
Conversely, any solution $(Y,R)$ of \eqref{eq:observations}
under the candidate strategies $(\widehat\alpha,\widehat\beta)$
and the pricing rule \eqref{eq:linear_price_candidate}
induces a solution $(P,m)$ of \eqref{eq:candidate_state_system}.
Pathwise uniqueness for $(P,m)$ therefore implies pathwise
uniqueness for $(Y,R)$.

Finally, the continuous rates $\widehat\alpha$ and $\widehat\beta$ are
adapted to $\mathbb F^I$ and $\mathbb F^B$, respectively, and hence
progressively measurable. By the second-moment bounds for $V$, $P$ and $m$ and
the boundedness of $A$ and $b$,
\[
    \mathbb E\int_0^T(\widehat\alpha_t^2+\widehat\beta_t^2)\,\mathrm dt
    =\mathbb E\int_0^T\bigl[A(t)^2(V-P_t)^2+
       b(t)^2(m_t-P_t)^2\bigr]\,\mathrm dt<\infty.
\]
Thus $(\widehat\alpha,\widehat\beta)$ is admissible in the sense
of Definition~\ref{def:admissible_strategies}.
\end{proof}

\subsection{Proof of the verification theorem}
\label{subsec:verification}

Fix a regular coefficient solution $(S,K,v,w,H_B)$ at
$\varepsilon>0$.
To establish the filtering formulas in
Section~\ref{subsec:filtering_pricing}, we apply
\cite[Lemmas~A.2--A.4]{DengHeLuoWang26} with $T_0=T$.
Since the observation equations \eqref{eq:observations} and
the information filtrations $\mathbb F^Y$, $\mathbb F^I$
and $\mathbb F^B$ are the same as in
\cite[Appendix~A]{DengHeLuoWang26},
it remains to check the conditions on the coefficients
and the resulting observation systems.

By Section~\ref{subsec:filtering_admissibility},
$A,b,\lambda,g,j\in C^1([0,T])$.
The integrands $\lambda$, $\Phi(g-\lambda)$ and $\Phi j$ in
\eqref{eq:linear_price_candidate} and \eqref{eq:private_state_history}
are therefore continuously differentiable.
Since these integrands have bounded variation, the increment sums
used in \cite[Lemma~A.1]{DengHeLuoWang26} converge to the
Riemann--Stieltjes integral in \eqref{eq:observation_integral_representation}
as the mesh tends to zero for every continuous path starting at zero.
Thus, for a given $\lambda$ and public history $Y_{[0,t]}$,
\eqref{eq:linear_price_candidate} yields the same price $P_t$
as in \cite{DengHeLuoWang26}.
For each history $(Y_{[0,t]},R_{[0,t]})$,
\eqref{eq:private_state_history} also implies
$q_t=\widetilde q_t$ and $m_t=P_t+q_t=\widetilde m_t$, where
$\widetilde q$ and $\widetilde m$ are defined in
\cite[Appendix~A.2]{DengHeLuoWang26} using the same coefficients.

\paragraph{Filtering under the candidate strategies.}
We first identify the back-runner's estimate of $V$ and verify
rational pricing.

\begin{lemma}
\label{lem:candidate_filtering}
Under the candidate pair $(\widehat\alpha,\widehat\beta)$ in
Proposition~\ref{prop:candidate_implementation} and the pricing rule
\eqref{eq:linear_price_candidate}, for each $t\in[0,T]$ we have almost surely
\[
    m_t=\mathbb E[V\mid\mathcal F_t^B],\qquad
    K(t)=\operatorname{Var}(V\mid\mathcal F_t^B),
\]
and
\[
    \mathbb E\left[\begin{pmatrix}V\\m_t\end{pmatrix}
        \Bigm|\mathcal F_t^Y\right]=\begin{pmatrix}P_t\\P_t\end{pmatrix},
    \qquad
    \operatorname{Cov}\left(\begin{pmatrix}V\\m_t\end{pmatrix}
        \Bigm|\mathcal F_t^Y\right)
        =\begin{pmatrix}S(t)&Q(t)\\Q(t)&Q(t)\end{pmatrix}.
\]
\end{lemma}

\begin{proof}
By Proposition~\ref{prop:candidate_implementation},
the observation equations \eqref{eq:observations} under
$(\widehat\alpha,\widehat\beta)$ admit a nonexplosive
$\mathbb G$-adapted strong solution on $[0,T]$, and
$\mathbb E\int_0^T\widehat\beta_t^2\,\mathrm dt<\infty$.
Hence \cite[Lemma~A.2]{DengHeLuoWang26} applies.
By \eqref{eq:proof_private_variance_floor},
$K(t)^{-1}=\Sigma_0^{-1}+\chi\int_0^t A(s)^2\,\mathrm ds$.
Thus $K(t)=\operatorname{Var}(V\mid\mathcal F_t^B)$,
with filtering gains $g,j$ as in \eqref{eq:private_filter_gains}.

With these filtering gains and the candidate trading rules,
\cite[Lemma~A.4]{DengHeLuoWang26} implies that the process
$m$ determined by \eqref{eq:private_estimate_update} satisfies
$m_t=\mathbb E[V\mid\mathcal F_t^B]$.
The last identity in \eqref{eq:algebraic_compatibility} and
the equation and initial condition for $S$ in
\eqref{eq:coupled_coefficient_system} imply
\eqref{eq:public_pricing_compatibility}.
By \cite[Lemma~A.4]{DengHeLuoWang26},
\eqref{eq:public_pricing_compatibility} implies rational
pricing and the stated conditional mean and covariance
matrix of $(V,m_t)^\top$ given $\mathcal F_t^Y$.
\end{proof}

\paragraph{Filtering under unilateral deviations.}
For any admissible unilateral deviation, the opponent's rule and the
pricing rule \eqref{eq:linear_price_candidate} are applied to the
new observations. By Definition~\ref{def:admissible_strategies},
the observation equations \eqref{eq:observations} admit a nonexplosive
$\mathbb G$-adapted strong solution on $[0,T]$, and the actual rates
satisfy $\mathbb E\int_0^T(\alpha_t^2+\beta_t^2)\,\mathrm dt<\infty$.

For $\beta\in\mathcal A_B(\widehat\alpha;H^*,\lambda)$, the informed
trader follows $\widehat\alpha_t=A(t)(V-P_t)$.
Thus \cite[Lemma~A.2]{DengHeLuoWang26} applies.
The conditional variance $K(t)$ and mean $m_t^\beta$ of $V$
given $\mathcal F_t^B$
satisfy \eqref{eq:private_filter_variance} and
\eqref{eq:controlled_private_mean}, respectively.
Moreover, the innovations in \eqref{eq:back_runner_innovations}
form a standard two-dimensional Brownian motion with respect to
$\mathbb F^B$, and
$\mathbb E\sup_{0\leq t\leq T}|q_t^\beta|^2<\infty$.

For $\alpha\in\mathcal A_I(\widehat\beta;H^*,\lambda)$, the back-runner
follows $\widehat\beta_t=b(t)q_t$, with $q$ computed from the new
observations by \eqref{eq:private_state_history}.
The conditions of \cite[Lemma~A.3]{DengHeLuoWang26} are therefore satisfied.
Since $g(t)+j(t)=\chi K(t)A(t)$, the coefficients $h_I$ and $C$
in the lemma coincide with $h$ and $C$ in
\eqref{eq:informed_drift_coefficients}, respectively.
The conditional variance $\Gamma(t)$ and mean $f_t$ of $q_t=m_t-P_t$
given $\mathcal F_t^I$ satisfy
\eqref{eq:informed_filter_variance} and
\eqref{eq:informed_separated_state}, respectively.
In particular, $\Gamma$ is independent of $\alpha$.
Moreover, the innovation $\mathcal I^I$ in
\eqref{eq:informed_innovation} is a standard Brownian motion
with respect to $\mathbb F^I$, and
$\mathbb E\sup_{0\leq t\leq T}|f_t|^2<\infty$.

As verified in the proof of Lemma~\ref{lem:candidate_filtering},
\cite[Lemma~A.4]{DengHeLuoWang26} applies to the candidate pair
and implies \eqref{eq:candidate_informed_filter}.
Since $\Gamma$ is independent of $\alpha$, we also have
$\Gamma(t)=K(t)Q(t)/S(t)$ under every admissible informed-trader deviation.
Substitution into \eqref{eq:informed_filter_definitions}
yields $L(t)=-r(t)\lambda(t)$.

\begin{proof}[Proof of Theorem~\ref{thm:market_equilibrium_existence}]
The candidate pair is admissible by
Proposition~\ref{prop:candidate_implementation}.
Rational pricing and the conditional moments of $V$ follow from
Lemma~\ref{lem:candidate_filtering}. By \eqref{eq:coefficient_bounds},
$S(T)\geq K(T)\geq k_{\min}>0$.

\medskip
\noindent\textit{The back-runner's optimality.}
Fix $\beta\in\mathcal A_B(\widehat\alpha;H^*,\lambda)$.
Since $\mathbb E[(V-P_t)\beta_t\mid\mathcal F_t^B]=q_t^\beta\beta_t$
for almost every $t\in[0,T]$, Fubini's theorem and
\eqref{eq:net_profit} imply
\[
    \mathbb E[W_T^\beta]
    =\mathbb E\int_0^T
       \left(q_t^\beta\beta_t-\frac{\kappa_B}{2}\beta_t^2\right)
       \mathrm dt.
\]
Consider the candidate value function $\widehat U_B$ in
\eqref{eq:back_runner_value_ansatz}.
By \eqref{eq:back_runner_coefficient_equations} and the
second identity in \eqref{eq:algebraic_compatibility},
\[
    \frac{H_B'(t)}2-\lambda(t)A(t)H_B(t)=-\frac{\kappa_B b(t)^2}2,\quad
    1-\lambda(t)H_B(t)=\kappa_B b(t),\quad
    c_B'(t)+\frac{H_B(t)D_B(t)^2}2=0.
\]
Applying It\^o's formula to $\widehat U_B(t,q_t^\beta)$
along \eqref{eq:back_runner_separated_state} and using
\eqref{eq:back_runner_diffusion_variance} and the three identities above,
we obtain
\[
    \begin{aligned}
        &\mathrm d\widehat U_B(t,q_t^\beta)
        +\left(q_t^\beta\beta_t-\frac{\kappa_B}{2}\beta_t^2\right)
           \mathrm dt\\
        &\quad=\Biggl[\left(\frac{H_B'(t)}2-\lambda(t)A(t)H_B(t)\right)(q_t^\beta)^2
        +(1-\lambda(t)H_B(t))q_t^\beta\beta_t\\
        &\qquad\qquad{}-\frac{\kappa_B}2\beta_t^2
        +c_B'(t)+\frac{H_B(t)D_B(t)^2}2
        \Biggr]\mathrm dt+\mathrm dM_t^B\\
        &\quad=-\frac{\kappa_B}{2}
        \bigl(\beta_t-b(t)q_t^\beta\bigr)^2\,\mathrm dt+\mathrm dM_t^B,
    \end{aligned}
\]
where
\[
    \mathrm dM_t^B=H_B(t)q_t^\beta
    \bigl[\sigma(g(t)-\lambda(t))\,\mathrm d\mathcal I_t^{B,Y}
          +\sigma_\varepsilon j(t)\,\mathrm d\mathcal I_t^{B,R}\bigr],
    \qquad M_0^B=0.
\]
The second-moment bound for $q^\beta$ and the boundedness of
$H_B,g,\lambda,j$ on $[0,T]$ ensure that $M^B$ is a
square-integrable martingale.
Integrating the identity for $\mathrm d\widehat U_B(t,q_t^\beta)$
over $[0,T]$, taking expectations and using
$\widehat U_B(0,q_0^\beta)=c_B(0)$ and
$\widehat U_B(T,q_T^\beta)=0$, we obtain
\[
    \mathbb E[W_T^\beta]=c_B(0)-\frac{\kappa_B}{2}
    \mathbb E\int_0^T\bigl(\beta_t-b(t)q_t^\beta\bigr)^2\,\mathrm dt.
\]
Under the candidate pair $(\widehat\alpha,\widehat\beta)$,
Lemma~\ref{lem:candidate_filtering} implies
$q_t^{\widehat\beta}=m_t^{\widehat\beta}-P_t=m_t-P_t=q_t$.
Since $\widehat\beta_t=b(t)q_t$, we have
$\mathbb E[W_T^{\widehat\beta}]=c_B(0)$,
which proves \eqref{eq:back_runner_complete_comparison}.

\medskip
\noindent\textit{The informed trader's payoff.}
Fix $\alpha\in\mathcal A_I(\widehat\beta;H^*,\lambda)$.
With $e_t=V-P_t^\alpha$ and $f_t=\mathbb E[q_t\mid\mathcal F_t^I]$
under this strategy, set
\begin{equation}
    k_t:=\alpha_t-A(t)e_t,\qquad
    \psi_t:=f_t-r(t)e_t.
    \label{eq:informed_deviation_variables}
\end{equation}
Here $k_t$ measures the deviation from the informed trader's
feedback rule at the actual price $P_t^\alpha$, while $\psi_t$
measures the departure from the relation $f_t=r(t)e_t$ in
\eqref{eq:candidate_informed_filter}.
Since $\mathbb E[V^2]<\infty$ and $A,r$ are bounded on $[0,T]$,
Definition~\ref{def:admissible_strategies} and the second-moment
bound for $f$ imply
\begin{equation}
    \mathbb E\int_0^T k_t^2\,\mathrm dt<\infty,\qquad
    \mathbb E\sup_{0\leq t\leq T}(|e_t|^2+|\psi_t|^2)<\infty.
    \label{eq:informed_deviation_moments}
\end{equation}

Differentiating $r(t)=1-K(t)/S(t)$ and using
\eqref{eq:variance_pricing_assumptions}, we obtain
$r'(t)=\chi A(t)^2K(t)^2/S(t)-\sigma^2\lambda(t)^2K(t)/S(t)^2$.
Since $\sigma^2\lambda(t)=S(t)[A(t)+b(t)r(t)]$ and $K(t)/S(t)=1-r(t)$
by \eqref{eq:public_pricing_compatibility} and \eqref{eq:variance_ratio},
we have $r'(t)=(1-r(t))[\chi K(t)A(t)^2-\lambda(t)(A(t)+b(t)r(t))]$.
Thus \eqref{eq:informed_drift_coefficients} and
\eqref{eq:theta_definition} imply $r'(t)=h(t)A(t)+C(t)r(t)+r(t)\theta(t)$.

Substituting $\alpha_t=A(t)e_t+k_t$ and $f_t=r(t)e_t+\psi_t$
into \eqref{eq:informed_pricing_error_dynamics} and using
\eqref{eq:theta_definition}, we obtain
\begin{equation}
    \mathrm de_t
    =-[\theta(t)e_t+\lambda(t)b(t)\psi_t+\lambda(t)k_t]\,\mathrm dt
      -\sigma\lambda(t)\,\mathrm d\mathcal I_t^I,
    \qquad e_0=V-\mu.
    \label{eq:informed_deviation_error}
\end{equation}
By \eqref{eq:informed_deviation_variables},
$\mathrm d\psi_t=\mathrm df_t-r(t)\,\mathrm de_t-r'(t)e_t\,\mathrm dt$.
Substituting \eqref{eq:informed_separated_state} and
\eqref{eq:informed_deviation_error} into this identity, we obtain
\[
    \begin{aligned}
        \mathrm d\psi_t
        ={}&\bigl[(h(t)A(t)+C(t)r(t)+r(t)\theta(t)-r'(t))e_t
        +(C(t)+r(t)\lambda(t)b(t))\psi_t\\
        &\quad +(h(t)+r(t)\lambda(t))k_t\bigr]\,\mathrm dt
        +\sigma(L(t)+r(t)\lambda(t))\,\mathrm d\mathcal I_t^I.
    \end{aligned}
\]
By the expression for $r'(t)$ above and $L(t)=-r(t)\lambda(t)$ from \eqref{eq:candidate_informed_filter},
the terms in $e_t$ and $\mathrm d\mathcal I_t^I$ vanish.
To express the remaining drift of $\psi$, define
\begin{equation}
    \mathcal B(t):=C(t)+r(t)\lambda(t)b(t),\qquad
    \mathcal J(t):=h(t)+r(t)\lambda(t).
    \label{eq:informed_response_coefficients}
\end{equation}
Since $r(0)=f_0=0$, we have
\begin{equation}
    \mathrm d\psi_t
    =[\mathcal B(t)\psi_t+\mathcal J(t)k_t]\,\mathrm dt,
    \qquad \psi_0=0.
    \label{eq:informed_deviation_dynamics}
\end{equation}

By the chain rule, the ansatz in
\eqref{eq:informed_marginal_ansatz} suggests
\mbox{$\mathrm dU_I(t,e,r(t)e)/\mathrm de=[v(t)+r(t)w(t)]e$}.
We therefore set $H_I(t):=v(t)+r(t)w(t)$.
To compare the profits under $\alpha$ and $\widehat\alpha$, define
the auxiliary function
\[
    F_I(t,e,\psi):=\frac{H_I(t)}2e^2+w(t)e\psi+c_I(t),
    \qquad c_I(t):=\frac{\sigma^2}{2}\int_t^T
                     \lambda(s)^2H_I(s)\,\mathrm ds.
\]

By the definitions of $D,n$ and $h$ in
\eqref{eq:algebraic_coefficient_definitions} and
\eqref{eq:informed_drift_coefficients}, the first identity in
\eqref{eq:algebraic_compatibility} is equivalent to
$\kappa_I A(t)=1-\lambda(t)v(t)+h(t)w(t)$.
Differentiating $H_I(t)=v(t)+r(t)w(t)$ and using
\eqref{eq:informed_marginal_equations}, \eqref{eq:theta_definition}
and $r'(t)=h(t)A(t)+C(t)r(t)+r(t)\theta(t)$, we obtain $H_I'(t)=2\theta(t)H_I(t)-A(t)+A(t)[h(t)w(t)-\lambda(t)v(t)]$.
We substitute $h(t)w(t)-\lambda(t)v(t)=\kappa_I A(t)-1$
into this expression.
In the equations for $w'(t)$ and $\kappa_I A(t)$, we use
$v(t)=H_I(t)-r(t)w(t)$ and
\eqref{eq:informed_response_coefficients}.
These substitutions yield
\begin{equation}
    \begin{aligned}
        H_I'(t)&=2\theta(t)H_I(t)-2A(t)+\kappa_I A(t)^2,\\
        w'(t)&=\lambda(t)b(t)H_I(t)+[\theta(t)-\mathcal B(t)]w(t),\\
        0&=1-\kappa_I A(t)-\lambda(t)H_I(t)+w(t)\mathcal J(t).
    \end{aligned}
    \label{eq:informed_comparison_coefficients}
\end{equation}
Applying It\^o's formula to $F_I(t,e_t,\psi_t)$ along
\eqref{eq:informed_deviation_error} and
\eqref{eq:informed_deviation_dynamics}, we obtain
\[
    \begin{aligned}
        \mathrm dF_I(t,e_t,\psi_t)
        ={}&\left(\frac{H_I'(t)}2e_t^2+w'(t)e_t\psi_t+c_I'(t)
        +\frac{\sigma^2\lambda(t)^2H_I(t)}2\right)\mathrm dt\\
        &+[H_I(t)e_t+w(t)\psi_t]\,\mathrm de_t+w(t)e_t\,\mathrm d\psi_t.
    \end{aligned}
\]
Substituting \eqref{eq:informed_deviation_error} and
\eqref{eq:informed_deviation_dynamics} and adding the running
profit in \eqref{eq:net_profit} with $\alpha_t=A(t)e_t+k_t$,
we find that the coefficients of $e_t^2$, $e_t\psi_t$ and
$e_tk_t$ in the drift vanish by
\eqref{eq:informed_comparison_coefficients}.
The constant term also vanishes since $c_I'(t)=-\sigma^2\lambda(t)^2H_I(t)/2$.
Thus
\begin{equation}
    \mathrm dF_I(t,e_t,\psi_t)
    +\left(e_t\alpha_t-\frac{\kappa_I}{2}\alpha_t^2\right)\mathrm dt
    =\left[-\frac{\kappa_I}{2}k_t^2-\lambda(t)w(t)\psi_t k_t
    -\lambda(t)b(t)w(t)\psi_t^2\right]\mathrm dt+\mathrm dM_t^I,
    \label{eq:informed_payoff_differential}
\end{equation}
where
\[
    \mathrm dM_t^I=-\sigma\lambda(t)[H_I(t)e_t+w(t)\psi_t]\,\mathrm d\mathcal I_t^I,
    \qquad M_0^I=0.
\]
By \eqref{eq:informed_deviation_moments} and the boundedness
of $\lambda,H_I,w$ on $[0,T]$, $M^I$ is a square-integrable
martingale with $\mathbb E[M_T^I]=0$.
Since $b$ is also bounded and $2|\psi_tk_t|\leq\psi_t^2+k_t^2$,
the drift terms on the right-hand side of
\eqref{eq:informed_payoff_differential} are integrable.

Since $v(T)=w(T)=c_I(T)=0$, we have $F_I(T,e,\psi)=0$ for all $(e,\psi)$.
For every admissible $\alpha$, $e_0=V-\mu$ and $\psi_0=r(0)=0$.
Since $H_I(0)=v(0)$ and
$\mathbb E[(V-\mu)^2]=\Sigma_0$, we have
$\mathbb E[F_I(0,e_0,0)]=\Sigma_0v(0)/2+c_I(0)$.
Integrating \eqref{eq:informed_payoff_differential}
over $[0,T]$ and taking expectations, we obtain
\[
    \mathbb E[W_T^\alpha]=\frac{\Sigma_0 v(0)}2+c_I(0)
    +\mathbb E\int_0^T\left[-\frac{\kappa_I}{2}k_t^2
       -\lambda(t)w(t)\psi_t k_t
       -\lambda(t)b(t)w(t)\psi_t^2\right]\mathrm dt.
\]
Under the candidate pair $(\widehat\alpha,\widehat\beta)$,
$k_t=\psi_t=0$ by \eqref{eq:gaussian_trading_strategies} and
\eqref{eq:candidate_informed_filter}.
Hence $\mathbb E[W_T^{\widehat\alpha}]=\Sigma_0 v(0)/2+c_I(0)$.
Subtracting this expected profit yields
\begin{equation}
    \mathbb E[W_T^\alpha]-\mathbb E[W_T^{\widehat\alpha}]
    =\mathbb E\int_0^T\left[-\frac{\kappa_I}{2}k_t^2
       -\lambda(t)w(t)\psi_t k_t
       -\lambda(t)b(t)w(t)\psi_t^2\right]\mathrm dt.
    \label{eq:informed_payoff_identity}
\end{equation}

\medskip
\noindent\textit{The informed trader's optimality.}
By \eqref{eq:informed_payoff_identity}, to establish
\eqref{eq:informed_complete_comparison} for
$0<\varepsilon\leq\varepsilon_*$, it suffices to show that
\[
    \mathbb E\int_0^T
    \left[-\lambda(t)w(t)\psi_t k_t
    -\lambda(t)b(t)w(t)\psi_t^2\right]\mathrm dt
    \leq\frac{\kappa_I}{4}\mathbb E\int_0^T k_t^2\,\mathrm dt.
\]
We first derive an upper bound for $Q$.
By \eqref{eq:coefficient_bounds},
$A(t),b(t),K(t)>0$ and $Q(t)=S(t)-K(t)\geq0$,
so the last two terms in \eqref{eq:proof_variance_gap} are nonpositive.
The equation for $K$ in \eqref{eq:variance_pricing_assumptions} then yields
$Q'(t)\leq\varepsilon A(t)^2K(t)^2=-(\varepsilon/\chi)K'(t)$.
Integrating over $[0,t]$ and using $Q(0)=0$ and $K(0)=\Sigma_0$, we find
\[
    0\leq Q(t)\leq\frac{\varepsilon}{\chi}[\Sigma_0-K(t)]
                  \leq\frac{\varepsilon\Sigma_0}{\chi}.
\]

By \eqref{eq:informed_drift_coefficients} and \eqref{eq:informed_response_coefficients}, we have
\[
    \mathcal B(t)=-\chi K(t)A(t)^2-\lambda(t)b(t)[1-r(t)],\qquad
    \mathcal J(t)=\chi K(t)A(t)-\lambda(t)[1-r(t)].
\]
Since $1-r(t)=K(t)/S(t)>0$ and $K(t),A(t),b(t),\lambda(t)>0$ by
\eqref{eq:coefficient_bounds}, we have $\mathcal B(t)\leq0$.
Substituting $\sigma^2\lambda(t)=S(t)[A(t)+b(t)r(t)]$ and $1-r(t)=K(t)/S(t)$
into the expression for $\mathcal J(t)$, we obtain
\[
    \mathcal J(t)=\chi K(t)A(t)-\sigma^{-2}K(t)[A(t)+b(t)r(t)]
              =\varepsilon K(t)A(t)-\sigma^{-2}K(t)b(t)r(t).
\]
Since $\varepsilon K(t)A(t),\sigma^{-2}K(t)b(t)r(t)\geq0$ and
$K(t)r(t)=[K(t)/S(t)]Q(t)\leq Q(t)$,
we have $|\mathcal J(t)|\leq\max\{\varepsilon K(t)A(t),\sigma^{-2}b(t)Q(t)\}$.
By \eqref{eq:coefficient_bounds},
$\varepsilon K(t)A(t)\leq\varepsilon\Sigma_0/\kappa_I$.
The upper bound for $Q(t)$, together with $b(t)\leq1/\kappa_B$
and $\sigma^{-2}\leq\chi$, implies
$\sigma^{-2}b(t)Q(t)\leq(\varepsilon\Sigma_0/\kappa_B)(\sigma^{-2}/\chi)
\leq\varepsilon\Sigma_0/\kappa_B$.
It follows that
\[
    |\mathcal J(t)|\leq\varepsilon\Sigma_0\max\{\kappa_I^{-1},\kappa_B^{-1}\}
    =\varepsilon C_J,
\]
where $C_J$ is defined in \eqref{eq:precision_threshold}.

By \eqref{eq:informed_deviation_moments},
$k\in L^2(0,T)$ almost surely.
Applying the variation of constants formula to
\eqref{eq:informed_deviation_dynamics} pathwise and using
$\mathcal B(t)\leq0$ and $|\mathcal J(t)|\leq\varepsilon C_J$,
we obtain
\[
    |\psi_t|
    =\left|\int_0^t\exp\left(\int_s^t\mathcal B(u)\,\mathrm du\right)
                        \mathcal J(s)k_s\,\mathrm ds\right|
    \leq\varepsilon C_J\int_0^t|k_s|\,\mathrm ds.
\]
By the Cauchy--Schwarz inequality,
$|\psi_t|^2\leq\varepsilon^2 C_J^2 T\int_0^T k_s^2\,\mathrm ds$.
With $\gamma:=\varepsilon C_JT$, integrating the bound for
$|\psi_t|^2$ over $[0,T]$ and applying the Cauchy--Schwarz
inequality to $\int_0^T|\psi_t k_t|\,\mathrm dt$, we obtain
\[
    \int_0^T\psi_t^2\,\mathrm dt
    \leq\gamma^2\int_0^T k_t^2\,\mathrm dt,\qquad
    \int_0^T|\psi_t k_t|\,\mathrm dt
    \leq\gamma\int_0^T k_t^2\,\mathrm dt.
\]
By \eqref{eq:coefficient_bounds} and \eqref{eq:precision_threshold},
$0\leq-\lambda(t)w(t)\leq N_{\max}$ and $0\leq-2\lambda(t)b(t)w(t)\leq R_{\max}$.
Applying these bounds and the preceding integral estimates
to \eqref{eq:informed_payoff_identity}, we obtain
\[
    \mathbb E[W_T^\alpha]-\mathbb E[W_T^{\widehat\alpha}]
    \leq\left(-\frac{\kappa_I}{2}+N_{\max}\gamma
                   +\frac{R_{\max}}{2}\gamma^2\right)
         \mathbb E\int_0^T k_t^2\,\mathrm dt.
\]
The constant $\gamma_*$ in \eqref{eq:precision_threshold} is the
positive root of $N_{\max}\gamma+R_{\max}\gamma^2/2=\kappa_I/4$.
If $0<\varepsilon\leq\varepsilon_*$, then
$\gamma=\varepsilon C_JT\leq\gamma_*$, so the coefficient of
$\mathbb E\int_0^T k_t^2\,\mathrm dt$ is at most $-\kappa_I/4$.
This proves \eqref{eq:informed_complete_comparison}.

For $0<\varepsilon\leq\varepsilon_*$,
\eqref{eq:informed_complete_comparison} and
\eqref{eq:back_runner_complete_comparison} imply that
the candidate strategies $\widehat\alpha$ and $\widehat\beta$
attain the respective suprema in \eqref{eq:trader_values} and hence satisfy \eqref{eq:feedback_nash}.
Together with admissibility and rational pricing, this proves that
$\bigl((H^*,\lambda),\widehat\alpha,\widehat\beta\bigr)$ is a market
equilibrium in the sense of Definition~\ref{def:market_equilibrium}.
Finally, under the candidate pair $(\widehat\alpha,\widehat\beta)$,
$\widehat\beta_t=b(t)q_t$ and \eqref{eq:candidate_conditional_moments}
imply $\mathbb E[\widehat\beta_t^2]=b(t)^2Q(t)$.
By Proposition~\ref{prop:coefficient_existence}, $b(t)>0$ and
$Q(t)>0$ for $0<t<T$.
\end{proof}

\appendix

\section{Derivation of the marginal-value equations}
\label{app:marginal_value_equations}

We derive \eqref{eq:informed_marginal_equations} from the formal
HJB equation \eqref{eq:informed_hjb} and the ansatz
\eqref{eq:informed_marginal_ansatz}.
The coefficients $h,C$ are defined in
\eqref{eq:informed_drift_coefficients}, $L$ in
\eqref{eq:informed_filter_definitions}, $r$ in
\eqref{eq:variance_ratio}, and $\theta$ in
\eqref{eq:theta_definition}.
Throughout this appendix, we suppress the arguments of functions
and their partial derivatives whenever clear from the context.

To simplify \eqref{eq:informed_hjb}, let $\mathcal L$ denote its
second-order operator and $G$ the coefficient of $u$.
For a sufficiently smooth function $\phi(t,e,f)$, we write
\[
 \mathcal L\phi:=\frac{\sigma^2}{2}
   \left[\lambda^2\partial_{ee} \phi-2\lambda L\partial_{ef} \phi+L^2\partial_{ff} \phi\right],
 \qquad G:=e-\lambda \partial_e U_I+h\partial_f U_I.
\]
Since $\kappa_I>0$, the function
$u\mapsto G u-\kappa_Iu^2/2$ attains its maximum
$G^2/(2\kappa_I)$ at $u^*=G/\kappa_I$.
Thus \eqref{eq:informed_hjb} becomes
\begin{equation}
 0=\partial_t U_I-\lambda bf\partial_e U_I+Cf\partial_f U_I+\mathcal L U_I
                           +\frac{G^2}{2\kappa_I}.
 \label{eq:app_marginal_optimized_hjb}
\end{equation}

Using $u^*=G/\kappa_I$ and the definition of $G$, we obtain
\[
 \partial_e\!\left(\frac{G^2}{2\kappa_I}\right)
   =u^*(1-\lambda \partial_{ee} U_I+h\partial_{ef} U_I),\qquad
 \partial_f\!\left(\frac{G^2}{2\kappa_I}\right)
   =u^*(-\lambda \partial_{ef} U_I+h\partial_{ff} U_I).
\]
Since the coefficients of $\mathcal L$ depend only on $t$,
$\partial_e(\mathcal L U_I)=\mathcal L(\partial_e U_I)$ and
$\partial_f(\mathcal L U_I)=\mathcal L(\partial_f U_I)$.
Taking the partial derivatives of \eqref{eq:app_marginal_optimized_hjb} with
respect to $e$ and $f$,
we obtain
\begin{equation}
 \begin{aligned}
 0={}&\partial_{et} U_I-\lambda(u^*+bf)\partial_{ee} U_I
              +(hu^*+Cf)\partial_{ef} U_I+\mathcal L(\partial_e U_I)+u^*,\\
 0={}&\partial_{ft} U_I-\lambda(u^*+bf)\partial_{ef} U_I
              +(hu^*+Cf)\partial_{ff} U_I+\mathcal L(\partial_f U_I)
              -\lambda b\partial_e U_I+C\partial_f U_I.
 \end{aligned}
 \label{eq:app_marginal_differentiated_hjb}
\end{equation}

For $t<T$, applying It\^o's formula to $\phi(t,e_t,f_t)$ using
\eqref{eq:informed_pricing_error_dynamics} and
\eqref{eq:informed_separated_state} yields
\[
 \begin{aligned}
 \mathrm d\phi(t,e_t,f_t)
 ={}&\bigl[\partial_t \phi-\lambda(t)(\alpha_t+b(t)f_t)\partial_e \phi
                   +(h(t)\alpha_t+C(t)f_t)\partial_f \phi+\mathcal L\phi\bigr]\,\mathrm dt\\
 &+\sigma(-\lambda(t)\partial_e \phi+L(t)\partial_f \phi)\,\mathrm d\mathcal I_t^I.
 \end{aligned}
\]
Taking $\phi=\partial_e U_I$ and $\phi=\partial_f U_I$,
respectively, and using \eqref{eq:app_marginal_differentiated_hjb}
with $\alpha_t=u^*(t,e_t,f_t)$, we obtain
\begin{equation}
 \begin{aligned}
 \mathrm d\bigl[(\partial_e U_I)(t,e_t,f_t)\bigr]
   &=-\alpha_t\,\mathrm dt
     +\sigma(-\lambda(t) \partial_{ee} U_I+L(t)\partial_{ef} U_I)\,\mathrm d\mathcal I_t^I,\\
 \mathrm d\bigl[(\partial_f U_I)(t,e_t,f_t)\bigr]
   &=(\lambda(t)b(t)\partial_e U_I-C(t)\partial_f U_I)\,\mathrm dt
     +\sigma(-\lambda(t) \partial_{ef} U_I+L(t)\partial_{ff} U_I)\,\mathrm d\mathcal I_t^I.
 \end{aligned}
 \label{eq:app_marginal_value_dynamics}
\end{equation}

Under the candidate strategies $(\widehat\alpha,\widehat\beta)$
and rational pricing \eqref{eq:rational_pricing},
we have $f_t=r(t)e_t$ and
$\mathrm de_t=-\theta(t)e_t\,\mathrm dt
-\sigma\lambda(t)\,\mathrm d\mathcal I_t^I$
by \eqref{eq:candidate_informed_filter} and
\eqref{eq:informed_pricing_error_dynamics}.
It follows from \eqref{eq:informed_marginal_ansatz} that
$(\partial_e U_I)(t,e_t,f_t)=v(t)e_t$ and
$(\partial_f U_I)(t,e_t,f_t)=w(t)e_t$.
Applying the product rule, we obtain
\begin{equation}
    \begin{gathered}
    \mathrm d[v(t)e_t]=v'(t)e_t\,\mathrm dt+v(t)\,\mathrm de_t=[v'(t)-\theta(t)v(t)]e_t\,\mathrm dt-\sigma\lambda(t)v(t)\,\mathrm d\mathcal I_t^I,
\\
    \mathrm d[w(t)e_t]=w'(t)e_t\,\mathrm dt+w(t)\,\mathrm de_t=[w'(t)-\theta(t)w(t)]e_t\,\mathrm dt-\sigma\lambda(t)w(t)\,\mathrm d\mathcal I_t^I.
    \end{gathered}
    \label{eq:app_marginal_product_rule}
\end{equation}
As in Section~\ref{subsec:coefficient_system}, suppose that
the informed trader's candidate rate $A(t)e$ attains the
supremum in \eqref{eq:informed_hjb} along $f=r(t)e$.
Substituting $\alpha_t=A(t)e_t$ and using
\eqref{eq:informed_marginal_ansatz} in
\eqref{eq:app_marginal_value_dynamics}, we compare
the coefficients of $e_t$ in the drift terms with those in
\eqref{eq:app_marginal_product_rule} and obtain
the differential equations in \eqref{eq:informed_marginal_equations},
\[
 v'(t)=-A(t)+\theta(t)v(t),\qquad
 w'(t)=\lambda(t)b(t)v(t)+[\theta(t)-C(t)]w(t).
\]

Differentiating \eqref{eq:informed_marginal_ansatz} with
respect to $e$ along $f=r(t)e$, we obtain
$\partial_{ee}U_I+r(t)\partial_{ef}U_I=v(t)$ and
$\partial_{ef}U_I+r(t)\partial_{ff}U_I=w(t)$ by the chain rule.
Using $L(t)=-r(t)\lambda(t)$ from \eqref{eq:candidate_informed_filter},
we find that the diffusion coefficients in
\eqref{eq:app_marginal_value_dynamics} reduce to
$-\sigma\lambda(t)v(t)$ and $-\sigma\lambda(t)w(t)$, respectively,
which coincide with those in
\eqref{eq:app_marginal_product_rule}.

Finally, $U_I(T,e,f)=0$ for every $(e,f)$ implies
$(\partial_e U_I)(T,e,f)=(\partial_f U_I)(T,e,f)=0$.
Setting $t=T$ in \eqref{eq:informed_marginal_ansatz},
we obtain $v(T)e=w(T)e=0$ for every $e$, and hence
the terminal conditions $v(T)=w(T)=0$ in
\eqref{eq:informed_marginal_equations}.

\section{Regularity of the shooting map}
\label{app:residual_map_regularity}

We prove the continuous differentiability of the shooting map
$\mathcal R$ used in Lemma~\ref{lem:zero_precision_nondegeneracy}.
For $z=(S,K,v,w,H_B)$, let $\Delta(z,\varepsilon)$ denote
the expression in \eqref{eq:coefficient_denominator} evaluated at $z$
and $\varepsilon$. Let $\mathbf F(z,\varepsilon)$ denote the
right-hand side of the differential equations in
\eqref{eq:coupled_coefficient_system}.
For $a=(a_1,a_2,a_3)\in\mathbb R^3$, we replace the terminal
conditions $v(T)=w(T)=H_B(T)=0$ by the initial conditions
$(v(0),w(0),H_B(0))=a$. The resulting initial-value problem is
\begin{equation}
    z'(t)=\mathbf F(z(t),\varepsilon),\qquad
    z(0)=(\Sigma_0,\Sigma_0,a_1,a_2,a_3).
    \label{eq:shooting_initial_value_problem}
\end{equation}
Set $p:=(a,\varepsilon)\in\mathbb R^4$ and write $z_p(t):=z(t;a,\varepsilon)$.
Whenever $z_p$ exists on $[0,T]$, we have
$\mathcal R(a,\varepsilon)=(v(T),w(T),H_B(T))$.
Thus $z_p$ solves the boundary-value problem
\eqref{eq:coupled_coefficient_system} if and only if
$\mathcal R(a,\varepsilon)=0$.

Let $z^0$ be the zero-precision solution in
Lemma~\ref{lem:zero_precision_coefficients} and
$a^0:=(v^0(0),w^0(0),H_B^0(0))$.
The implicit function theorem used in the proof of
Proposition~\ref{prop:coefficient_uniqueness} requires $\mathcal R$
to be defined on an open neighborhood of $(a^0,0)$.
We therefore allow small negative values of $\varepsilon$ only in
the deterministic coefficient equations.

\begin{lemma}
\label{lem:residual_map_regularity}
There is an open neighborhood $\mathcal V_0\subset\mathbb R^4$
of $(a^0,0)$ such that, for every $p\in\mathcal V_0$,
the initial-value problem \eqref{eq:shooting_initial_value_problem}
has a unique solution $z_p$ on $[0,T]$ satisfying
$S(t),K(t),\Delta(z_p(t),\varepsilon)>0$ for all $t\in[0,T]$.
For some constant $C_0$ independent of $p$,
\begin{equation}
    \|z_p-z^0\|_\infty
    \leq C_0\bigl(|a-a^0|+|\varepsilon|\bigr).
    \label{eq:residual_solution_dependence}
\end{equation}
The solution map $p\mapsto z_p$ from $\mathcal V_0$ into
$C([0,T];\mathbb R^5)$ equipped with the supremum norm
is continuously differentiable.
The Jacobian matrix
$M_p(t):=\partial_p z_p(t)\in\mathbb R^{5\times4}$ satisfies
\begin{equation}
    M_p'(t)
    =\partial_z\mathbf F(z_p(t),\varepsilon)M_p(t)
     +\bigl(0_{5\times3},\partial_\varepsilon\mathbf F(z_p(t),\varepsilon)\bigr),
    \qquad
    M_p(0)=\begin{pmatrix}
        0_{2\times3}&0_{2\times1}\\
        I_3&0_{3\times1}
    \end{pmatrix},
    \label{eq:residual_parameter_variations}
\end{equation}
where $I_3$ denotes the $3\times3$ identity matrix.
In particular, the shooting map $\mathcal R$ is $C^1$ on $\mathcal V_0$.
\end{lemma}

\begin{proof}
By \eqref{eq:variance_ratio}, \eqref{eq:coefficient_recovery} and
\eqref{eq:coupled_coefficient_system}, the components of $\mathbf F$
are rational functions of $(z,\varepsilon)$ whose only variable
denominator factors are $S$ and $\Delta(z,\varepsilon)$.
Thus $\mathbf F$ is smooth on the open set
\[
    \mathcal D_{\mathbf F}:=
    \{(z,\varepsilon)\in\mathbb R^5\times\mathbb R:
      S>0,\ K>0,\ \Delta(z,\varepsilon)>0\}.
\]
By Lemma~\ref{lem:zero_precision_coefficients},
$S^0(t)=K^0(t)\geq S^0(T)$ and
$\Delta(z^0(t),0)\geq\kappa_B\sigma^2\kappa_I$ for all $t\in[0,T]$.
Hence
\[
    \min_{0\leq t\leq T}
    \min\{S^0(t),K^0(t),\Delta(z^0(t),0)\}
    \geq\min\{S^0(T),\kappa_B\sigma^2\kappa_I\}>0.
\]
Since $z^0$ is continuous on $[0,T]$, its image $z^0([0,T])$ is compact.
We can therefore choose $\rho>0$ such that
\begin{equation}
    \mathcal N_\rho:=
    \left\{(z,\varepsilon):
        \operatorname{dist}\bigl(z,z^0([0,T])\bigr)\leq\rho,
        \quad |\varepsilon|\leq\rho
    \right\}\subseteq\mathcal D_{\mathbf F},
    \label{eq:shooting_neighborhood}
\end{equation}
where
$\operatorname{dist}(z,z^0([0,T])):=\min_{0\leq u\leq T}|z-z^0(u)|$.
On the compact set $\mathcal N_\rho$, the first and second derivatives
of $\mathbf F$ are bounded. In particular, for some $L_0\geq1$,
\begin{equation}
    \sup_{(z,\varepsilon)\in\mathcal N_\rho}
    \bigl(\|\partial_z\mathbf F(z,\varepsilon)\|
          +|\partial_\varepsilon\mathbf F(z,\varepsilon)|\bigr)\leq L_0.
    \label{eq:shooting_derivative_bound}
\end{equation}

Fix $p=(a,\varepsilon)$ such that $|a-a^0|<\rho$ and
$|\varepsilon|<\rho$.
By the initial conditions in \eqref{eq:shooting_initial_value_problem},
$|z_p(0)-z^0(0)|=|a-a^0|<\rho$, so
$(z_p(0),\varepsilon)\in\mathcal N_\rho$ by
\eqref{eq:shooting_neighborhood}.
Since $\mathbf F$ is smooth on $\mathcal D_{\mathbf F}$,
the Picard--Lindel\"of~theorem ensures a unique local solution $z_p$
of \eqref{eq:shooting_initial_value_problem}.
Let $[0,\tau_{\max})$ be the maximal forward interval of existence of $z_p$.

Consider any $t\in[0,T]$ with $t<\tau_{\max}$ such that
$\sup_{0\leq u\leq t}|z_p(u)-z^0(u)|\leq\rho$.
For every $u\in[0,t]$ and $\vartheta\in[0,1]$, we have
$\vartheta|z_p(u)-z^0(u)|\leq\rho$ and $|\vartheta\varepsilon|\leq\rho$.
Hence $\bigl(z^0(u)+\vartheta(z_p(u)-z^0(u)),\vartheta\varepsilon\bigr)
\in\mathcal N_\rho$.
Subtracting the integral forms of \eqref{eq:shooting_initial_value_problem}
for $z_p$ and $z^0$ and applying the mean value inequality along
the line segment joining $(z^0(u),0)$ and $(z_p(u),\varepsilon)$
with the derivative bound \eqref{eq:shooting_derivative_bound}, we obtain
\[
    \begin{aligned}
        |z_p(t)-z^0(t)|
        &\leq |a-a^0|+
          \int_0^t|\mathbf F(z_p(u),\varepsilon)-\mathbf F(z^0(u),0)|\,\mathrm du\\
        &\leq |a-a^0|+
          L_0\int_0^t|z_p(u)-z^0(u)|\,\mathrm du+L_0t|\varepsilon|.
    \end{aligned}
\]
Gronwall's inequality implies
\begin{equation}
    |z_p(t)-z^0(t)|
    \leq\bigl(|a-a^0|+L_0T|\varepsilon|\bigr)e^{L_0T}
    \leq C_0\bigl(|a-a^0|+|\varepsilon|\bigr),
    \label{eq:shooting_gronwall_bound}
\end{equation}
where $C_0:=e^{L_0T}\max\{1,L_0T\}$.
Choose $\delta_0>0$ such that $C_0\delta_0<\rho/2$ and set
$\mathcal V_0:=\{(a,\varepsilon):|a-a^0|+|\varepsilon|<\delta_0\}$.

Fix $p\in\mathcal V_0$.
Suppose that $t_*\in[0,T]$ with $t_*<\tau_{\max}$ is the first time
at which $|z_p(t_*)-z^0(t_*)|=\rho$.
Since $\sup_{0\leq u\leq t_*}|z_p(u)-z^0(u)|=\rho$,
\eqref{eq:shooting_gronwall_bound} at $t=t_*$ implies
\mbox{$\rho\leq C_0(|a-a^0|+|\varepsilon|)<\rho/2$}, a contradiction.
By continuity, $|z_p(t)-z^0(t)|<\rho$ for every
$t\in[0,T]\cap[0,\tau_{\max})$.
Applying \eqref{eq:shooting_gronwall_bound} again, we obtain
$|z_p(t)-z^0(t)|<\rho/2$.
Since $C_0\geq1$, we also have $|\varepsilon|<\delta_0<\rho/2$.
Thus
\[
    (z_p(t),\varepsilon)\in\mathcal N_{\rho/2}\subseteq\mathcal D_{\mathbf F},
    \qquad t\in[0,T]\cap[0,\tau_{\max}).
\]
If $\tau_{\max}\leq T$, then $(z_p(t),\varepsilon)$ remains in the
compact set $\mathcal N_{\rho/2}$ for every $t\in[0,\tau_{\max})$.
The ODE continuation theorem would then extend $z_p$ beyond
$\tau_{\max}$, contradicting the definition of $\tau_{\max}$.
Hence $\tau_{\max}>T$, and $z_p$ satisfies \eqref{eq:residual_solution_dependence}
and $S,K,\Delta>0$ on $[0,T]$.

We next prove that the solution map $p\mapsto z_p$ is $C^1$.
While \eqref{eq:residual_solution_dependence} compares $z_p$ with
$z^0$, we now compare the solutions corresponding to any two parameters
$p=(a,\varepsilon)$ and $\widetilde p=(\widetilde a,\widetilde\varepsilon)$
in $\mathcal V_0$.
For each $t\in[0,T]$ and $\vartheta\in[0,1]$, we have
\[
    |(1-\vartheta)z_p(t)+\vartheta z_{\widetilde p}(t)-z^0(t)|
    \leq (1-\vartheta)|z_p(t)-z^0(t)|
         +\vartheta|z_{\widetilde p}(t)-z^0(t)|<\rho/2.
\]
Since $|(1-\vartheta)\varepsilon+\vartheta\widetilde\varepsilon|<\rho/2$,
the segment joining $(z_p(t),\varepsilon)$ and
$(z_{\widetilde p}(t),\widetilde\varepsilon)$ lies in
$\mathcal N_\rho$ defined in \eqref{eq:shooting_neighborhood}.
Applying the same argument as in the derivation of
\eqref{eq:shooting_gronwall_bound} to $z_p$ and $z_{\widetilde p}$,
we obtain
\begin{equation}
    \|z_{\widetilde p}-z_p\|_\infty
    \leq C_0\bigl(|\widetilde a-a|+|\widetilde\varepsilon-\varepsilon|\bigr)
    \leq C_1|\widetilde p-p|,
    \qquad C_1:=2C_0.
    \label{eq:shooting_solution_lipschitz}
\end{equation}

Fix $p\in\mathcal V_0$.
Formally differentiating \eqref{eq:shooting_initial_value_problem}
with respect to $p$ yields the linear variational equation
\eqref{eq:residual_parameter_variations}.
We show that its unique solution $M_p$ satisfies
$M_p(t)=\partial_p z_p(t)$.
For the coefficients in \eqref{eq:residual_parameter_variations}, set
$G_p(t):=\partial_z\mathbf F(z_p(t),\varepsilon)$ and
$B_p(t):=(0_{5\times3},\partial_\varepsilon\mathbf F(z_p(t),\varepsilon))$.
Since $G_p$ and $B_p$ are continuous, this linear system has a unique
solution on $[0,T]$.
By \eqref{eq:shooting_derivative_bound} and $\|M_p(0)\|=1$,
we have $\|M_p(t)\|\leq 1+L_0T+
L_0\int_0^t\|M_p(u)\|\,\mathrm du$.
Gronwall's inequality therefore yields the uniform bound
\begin{equation}
    \|M_p\|_\infty\leq C_M:=(1+L_0T)e^{L_0T}.
    \label{eq:shooting_variation_bound}
\end{equation}

For $\delta p=(\delta a,\delta\varepsilon)$ such that
$p+\delta p\in\mathcal V_0$, set
$\Delta z(t):=z_{p+\delta p}(t)-z_p(t)$.
For each $t\in[0,T]$, define
$\phi_t(\vartheta):=\mathbf F(z_p(t)+\vartheta\Delta z(t),
\varepsilon+\vartheta\delta\varepsilon)$ for $\vartheta\in[0,1]$.
Subtracting the equations for $z_{p+\delta p}$ and $z_p$ in
\eqref{eq:shooting_initial_value_problem} and applying
Taylor's formula with integral remainder, we obtain
\begin{equation}
    \Delta z'(t)=\phi_t(1)-\phi_t(0)
    =G_p(t)\Delta z(t)+B_p(t)\delta p+\mathcal T(t),
    \qquad
    \mathcal T(t):=\int_0^1(1-\vartheta)\phi_t''(\vartheta)\,\mathrm d\vartheta.
    \label{eq:shooting_taylor_expansion}
\end{equation}
As shown in the derivation of
\eqref{eq:shooting_solution_lipschitz},
the segment joining $(z_p(t),\varepsilon)$ and
$(z_{p+\delta p}(t),\varepsilon+\delta\varepsilon)$
lies in the compact set $\mathcal N_\rho$ defined in
\eqref{eq:shooting_neighborhood}.
Since the second derivatives of $\mathbf F$ are bounded
on $\mathcal N_\rho$, applying the chain rule twice to
$\phi_t(\vartheta)$ yields
\[
    |\phi_t''(\vartheta)|
    \leq C_2\bigl(|\Delta z(t)|^2
        +2|\Delta z(t)|\,|\delta\varepsilon|+|\delta\varepsilon|^2\bigr),
\]
where $C_2$ is independent of $p,\delta p,t$ and $\vartheta$.
Using the definition of $\mathcal T(t)$ in
\eqref{eq:shooting_taylor_expansion},
$\|\Delta z\|_\infty\leq C_1|\delta p|$ from
\eqref{eq:shooting_solution_lipschitz} and
$|\delta\varepsilon|\leq|\delta p|$, we obtain
\begin{equation}
    |\mathcal T(t)|
    \leq \frac{C_2}{2}\bigl(|\Delta z(t)|+|\delta\varepsilon|\bigr)^2
    \leq C_3|\delta p|^2,
    \qquad C_3:=\frac{C_2(C_1+1)^2}{2},
    \qquad 0\leq t\leq T.
    \label{eq:shooting_taylor_remainder}
\end{equation}

To estimate the error in the linear approximation, set
$\mathcal E(t):=\Delta z(t)-M_p(t)\delta p$.
By the initial conditions in \eqref{eq:shooting_initial_value_problem}
and \eqref{eq:residual_parameter_variations},
$\Delta z(0)=M_p(0)\delta p=(0,0,\delta a_1,\delta a_2,\delta a_3)^\top$.
Subtracting \eqref{eq:residual_parameter_variations}
multiplied on the right by $\delta p$ from
\eqref{eq:shooting_taylor_expansion}, we obtain
\[
    \mathcal E'(t)=G_p(t)\mathcal E(t)+\mathcal T(t),
    \qquad \mathcal E(0)=0.
\]
By \eqref{eq:shooting_derivative_bound}, $\|G_p(t)\|\leq L_0$.
Integrating the equation for $\mathcal E$ and using
\eqref{eq:shooting_taylor_remainder}, we obtain
$|\mathcal E(t)|\leq L_0\int_0^t|\mathcal E(u)|\,\mathrm du
+TC_3|\delta p|^2$.
Gronwall's inequality therefore yields
\[
    \frac{\|z_{p+\delta p}-z_p-M_p\delta p\|_\infty}{|\delta p|}
    =\frac{\|\mathcal E\|_\infty}{|\delta p|}
    \leq TC_3 e^{L_0T}|\delta p|\longrightarrow0
    \quad\text{as }\delta p\to0.
\]
Thus the solution map $p\mapsto z_p$ is differentiable
in the supremum norm, and
$\partial_p z_p(t)=M_p(t)$ for every $t\in[0,T]$.

We next show that $M_{\widetilde p}$ converges uniformly to $M_p$
as $\widetilde p\to p$.
By \eqref{eq:shooting_solution_lipschitz},
$(z_{\widetilde p}(t),\widetilde\varepsilon)$ converges to
$(z_p(t),\varepsilon)$ uniformly in $t\in[0,T]$.
Since the first derivatives of $\mathbf F$ are continuous on the
compact set $\mathcal N_\rho$, they are uniformly continuous there.
Hence
\[
    \|G_{\widetilde p}-G_p\|_\infty\longrightarrow0,\qquad
    \|B_{\widetilde p}-B_p\|_\infty\longrightarrow0
    \quad\text{as }\widetilde p\to p.
\]
Subtracting the variational equations
\eqref{eq:residual_parameter_variations} for $\widetilde p$ and $p$,
we obtain
\[
    (M_{\widetilde p}-M_p)'
    =G_{\widetilde p}(M_{\widetilde p}-M_p)
     +(G_{\widetilde p}-G_p)M_p
     +(B_{\widetilde p}-B_p).
\]
Since $M_{\widetilde p}(0)=M_p(0)$, integrating and applying
Gronwall's inequality with the bounds in
\eqref{eq:shooting_derivative_bound} and
\eqref{eq:shooting_variation_bound} yields
\[
    \|M_{\widetilde p}-M_p\|_\infty
    \leq T e^{L_0T}\bigl(C_M\|G_{\widetilde p}-G_p\|_\infty
                       +\|B_{\widetilde p}-B_p\|_\infty\bigr)
    \longrightarrow0
    \quad\text{as }\widetilde p\to p.
\]
Since $\|(M_{\widetilde p}-M_p)\delta p\|_\infty
\leq\|M_{\widetilde p}-M_p\|_\infty|\delta p|$
for every $\delta p\in\mathbb R^4$,
the derivative of the solution map is continuous in the operator norm.
Hence $p\mapsto z_p$ is $C^1$ on $\mathcal V_0$.

Finally, $\partial_p z_p(T)=M_p(T)$ and
$\|M_{\widetilde p}(T)-M_p(T)\|\leq
\|M_{\widetilde p}-M_p\|_\infty\to0$ as $\widetilde p\to p$.
Thus $p\mapsto z_p(T)$ is continuously differentiable.
Since $\mathcal R(a,\varepsilon)$ consists of the last three
components of $z_p(T)$, it is $C^1$ on $\mathcal V_0$.
\end{proof}

\section{Proofs of the comparative statics}
\label{app:financial}

We follow the notation in Sections~\ref{sec:main} and~\ref{sec:financial},
as well as Appendix~\ref{app:residual_map_regularity}.
As shown in the proof of Proposition~\ref{prop:coefficient_uniqueness},
the map $\varepsilon\mapsto a(\varepsilon)$ is $C^1$ near zero.
By Lemma~\ref{lem:residual_map_regularity}, the solution map
$(a,\varepsilon)\mapsto z_{(a,\varepsilon)}$ is $C^1$ near $(a^0,0)$
in the supremum norm. The chain rule and \eqref{eq:coefficient_recovery}
therefore imply that both $\varepsilon\mapsto z_{(a(\varepsilon),\varepsilon)}$
and $\varepsilon\mapsto(A^\varepsilon,b^\varepsilon,\lambda^\varepsilon)$
are $C^1$ near zero.
The variational equations below follow by differentiating the integral
form of \eqref{eq:coupled_coefficient_system} with respect to $\varepsilon$.
The same regularity also justifies differentiation under
the integral sign in \eqref{eq:gross_trading_profits} and
\eqref{eq:net_trading_profits}.

To simplify the proofs, we normalize time, prices and orders
by $T$, $\sqrt{\Sigma_0}$ and $\sigma\sqrt T$, respectively.
We use tildes to denote the normalized variables and parameters.
For $t\in[0,T]$, set $\widetilde t:=t/T$ and
\[
    \widetilde V:=\frac{V}{\sqrt{\Sigma_0}},\qquad
    \widetilde P_{\widetilde t}:=\frac{P_t}{\sqrt{\Sigma_0}},\qquad
    (\widetilde\alpha_{\widetilde t},\widetilde\beta_{\widetilde t})
    :=\frac{\sqrt T}{\sigma}(\alpha_t,\beta_t).
\]
Set $(\widetilde Y_{\widetilde t},\widetilde R_{\widetilde t}):=(Y_t,R_t)/(\sigma\sqrt T)$.
By Brownian scaling in \eqref{eq:observations},
$\widetilde\sigma=1$ and $\widetilde\varepsilon=\sigma^2\varepsilon$.
Thus $\widetilde T=\widetilde\Sigma_0=\widetilde\sigma=1$.
We write $\widetilde\varepsilon_*:=\sigma^2\varepsilon_*$
and $\widetilde\varepsilon_{\mathrm{uni}}:=\sigma^2\varepsilon_{\mathrm{uni}}$.
Substituting into \eqref{eq:net_profit}, we obtain
$\widetilde\kappa_I=\sigma\kappa_I/\sqrt{T\Sigma_0}$ and
$\widetilde\kappa_B=\sigma\kappa_B/\sqrt{T\Sigma_0}$.
The coefficient system \eqref{eq:coupled_coefficient_system} has the same form
with $(\widetilde v,\widetilde w,\widetilde H_B)(\widetilde t)
=\sqrt{\Sigma_0}(v,w,H_B)(t)/(\sigma\sqrt T)$.
The corresponding equilibrium coefficients and variances satisfy
\[
    (\widetilde A,\widetilde b)(\widetilde t)
    =\frac{\sqrt{T\Sigma_0}}{\sigma}(A,b)(t),\qquad
    \widetilde\lambda(\widetilde t)
    =\frac{\sigma\sqrt T}{\sqrt{\Sigma_0}}\lambda(t),\qquad
    (\widetilde S,\widetilde K,\widetilde Q)(\widetilde t)
    =\frac{(S,K,Q)(t)}{\Sigma_0}.
\]
Normalization divides gross and net profits by $\sigma\sqrt{T\Sigma_0}$
and the expected integrated squared trading rate by $\sigma^2$.
Since all these factors are positive and independent of signal precision
and trading costs, it suffices to prove the comparisons in the normalized model.
The comparisons hold in the original units with $\tau=T\widetilde\tau$
and each precision bound divided by $\sigma^2$.
A dot denotes differentiation with respect to $\widetilde\varepsilon$
at $\widetilde\varepsilon=0$.
Throughout this appendix, we suppress the arguments of functions
whenever clear from the context.

We first derive several identities for the precision
derivatives used in the proofs below.
For arbitrary $\widetilde\kappa_I,\widetilde\kappa_B>0$,
we set $\ell:=\widetilde\lambda^0$ and $\widetilde s:=\widetilde S^0(1)=s/\Sigma_0$
to simplify the subsequent expressions, where $s$ is defined in
\eqref{eq:zero_precision_terminal_variance}.
By \eqref{eq:zero_precision_coefficients},
$\ell$ is constant, $\widetilde s=\widetilde\kappa_I\ell=1-\ell^2$ and $\widetilde A^0=\ell/\widetilde S^0$.
Since $\widetilde Q^0\equiv0$, differentiating \eqref{eq:proof_variance_gap} yields
\begin{equation}
    \dot{\widetilde Q}'=\ell^2-2\ell(\widetilde A^0+\widetilde b^0)\dot{\widetilde Q},\qquad \dot{\widetilde Q}(0)=0.
    \label{eq:precision_gap_variation}
\end{equation}
Hence $\dot{\widetilde Q}(\widetilde t)>0$ for $\widetilde t>0$.

Set $U:=\widetilde S\widetilde v$ and $W:=\widetilde S\widetilde w$. By \eqref{eq:theta_definition},
\eqref{eq:algebraic_compatibility} and \eqref{eq:coupled_coefficient_system},
\begin{equation}
    U'=-\widetilde A\widetilde S=\widetilde b\widetilde Q-\widetilde\lambda,
    \quad W'=\widetilde\lambda\widetilde b U-\widetilde C W,\quad
    \widetilde\kappa_I(\widetilde\lambda-\widetilde b\widetilde Q)
    =\widetilde S-\widetilde\lambda U+\widetilde h W,
    \label{eq:precision_auxiliary_system}
\end{equation}
where $\widetilde h=(1+\widetilde\varepsilon)\widetilde K\widetilde A-\widetilde\lambda
=\widetilde\varepsilon\widetilde\lambda-(1+\widetilde\varepsilon)(\widetilde A+\widetilde b)\widetilde Q$.
Let $\mathcal Z(\widetilde t):=\int_0^{\widetilde t}\dot{\widetilde\lambda}(u)\,\mathrm du$ and
$\mathcal M:=\widetilde\kappa_I+U^0=\widetilde S^0/\ell$. By \eqref{eq:public_pricing_compatibility},
$\dot{\widetilde S}=-2\ell \mathcal Z$. Differentiating the last identity in
\eqref{eq:precision_auxiliary_system} at zero precision and using
$\widetilde h^0=0$, we obtain
\begin{equation}
    \mathcal M\mathcal Z'+\ell(2\mathcal Z+\dot U)=\widetilde\kappa_I\widetilde b^0\dot{\widetilde Q}+
    W^0[\ell-(\widetilde A^0+\widetilde b^0)\dot{\widetilde Q}].
    \label{eq:precision_pressure_variation}
\end{equation}
Differentiating $(2\mathcal Z+\dot U)/\mathcal M$ and using
\eqref{eq:precision_gap_variation}, \eqref{eq:precision_auxiliary_system}
and \eqref{eq:precision_pressure_variation}, together with
$\mathcal M'=-\ell$ and $\dot U'=\widetilde b^0\dot{\widetilde Q}-\mathcal Z'$, we obtain
\[
    \left(\frac{2\mathcal Z+\dot U}{\mathcal M}\right)'
    =\frac{2\widetilde\kappa_I\widetilde b^0\dot{\widetilde Q}}{\mathcal M^2}+\frac{(W^0\dot{\widetilde Q})'}{\ell \mathcal M^2}.
\]
Since $\dot U(1)=0$,
$\dot U(0)=\mathcal Z(1)-\int_0^1\widetilde b^0\dot{\widetilde Q}\,\mathrm d\widetilde t$.
Integrating by parts and using $W^0(1)=0$, $\mathcal M(0)=1/\ell$ and
$\mathcal M(1)=\widetilde\kappa_I$, we obtain
\begin{equation}
    \frac{2-\widetilde s}{\widetilde\kappa_I}\mathcal Z(1)=\int_0^1
    \left[\left(\frac{2\widetilde\kappa_I}{\mathcal M^2}-\ell\right)\widetilde b^0
    -\frac{2W^0}{\mathcal M^3}\right]\dot{\widetilde Q}\,\mathrm d\widetilde t.
    \label{eq:precision_integral_identity}
\end{equation}

Make the change of variables
$x:=\widetilde S^0(\widetilde t)=1-\ell^2\widetilde t$.
For $\widetilde s\leq x\leq1$, define
\[
    B(x):=\frac{\widetilde b^0(\widetilde t)}{\ell},\quad
    y(x):=xB(x),\quad
    \nu(x):=-\frac{\ell W^0(\widetilde t)}{x},\quad
    \varphi(x):=\frac{\dot{\widetilde Q}(\widetilde t)}{x},
\]
and set
\begin{equation}
    \Pi:=2\int_{\widetilde s}^1(\widetilde s B+\nu)\varphi\,\frac{\mathrm dx}{x},\qquad
    N:=\int_{\widetilde s}^1y\varphi\,\mathrm dx=\ell\int_0^1 \widetilde b^0\dot{\widetilde Q}\,\mathrm d\widetilde t.
    \label{eq:precision_integrals}
\end{equation}
Using \eqref{eq:precision_integral_identity} and evaluating
\eqref{eq:precision_pressure_variation} at $\widetilde t=0$, we obtain
\begin{equation}
    \mathcal Z(1)=\frac{\widetilde\kappa_I(\Pi-N)}{2-\widetilde s},\qquad
    \dot{\widetilde\lambda}(0)=\ell[N-\nu(1)-\ell \mathcal Z(1)].
    \label{eq:precision_endpoint_identities}
\end{equation}
Let $c_0:=1/(\widetilde\kappa_B\ell)$. By \eqref{eq:zero_precision_compatibility},
\eqref{eq:zero_precision_remaining_coefficients} and
\eqref{eq:precision_gap_variation},
\begin{equation}
    xB'=2(c_0-B)-xB^2,\quad
    x\nu'=y(1-\widetilde s/x)-(2+y)\nu,\quad x\varphi'=(1+2y)\varphi-1,
    \label{eq:comparison_system}
\end{equation}
with $B(\widetilde s)=c_0$ and $\nu(\widetilde s)=\varphi(1)=0$.
By \eqref{eq:zero_precision_compatibility} and the bound
$0\leq\lambda^0 H_B^0<1$ established in the proof of
Lemma~\ref{lem:zero_precision_coefficients}, we have
$0<\widetilde\kappa_B\widetilde b^0=1-\ell\widetilde H_B^0\leq1$
and hence $0<B\leq c_0$. Moreover,
by \eqref{eq:comparison_system}, $\nu\geq0$, and
\eqref{eq:precision_gap_variation} implies $\varphi(x)>0$ for $\widetilde s\leq x<1$.

\begin{proof}[Proof of Proposition~\ref{prop:weak_learning}]
We show that $\dot{\widetilde S}(1)<0$ and
$\dot{\widetilde\lambda}(0)<0$.
By \eqref{eq:precision_endpoint_identities} and
$\dot{\widetilde S}(1)=-2\ell \mathcal Z(1)$,
it suffices to prove that $\Pi>N$ and $\nu(1)>N$.
Since $\widetilde\kappa_I=\widetilde\kappa_B$, $y(\widetilde s)=\widetilde s c_0=1$ and $xy'=2c_0x-y-y^2$.
Differentiating, we obtain $xy''+2(1+y)y'=2c_0$ with $y'(\widetilde s)=0$.
Hence $y'(x)>0$ for $x>\widetilde s$ and $y\geq1$.

We first show that $\Pi>N$.
Integrating $(\varphi/x)'$ and $(x\varphi)'$ and using
\eqref{eq:precision_integrals} and \eqref{eq:comparison_system}, we obtain
\[
    \Pi\geq2\widetilde s\int_{\widetilde s}^1 B\varphi\,\frac{\mathrm dx}{x}=1-\widetilde s-\varphi(\widetilde s),\qquad
    2N=1-\widetilde s-\widetilde s\varphi(\widetilde s)-2\int_{\widetilde s}^1\varphi\,\mathrm dx.
\]
Since $y\geq1$, comparison backward from $\varphi(1)=0$ with the solution
$(1-x^3)/3$ for $y\equiv1$ yields $\varphi(\widetilde s)\leq(1-\widetilde s^3)/3$.
Hence $2(\Pi-N)\geq1-\widetilde s-(2-\widetilde s)\varphi(\widetilde s)
\geq(1-\widetilde s)^3(1+\widetilde s)/3>0$.
By \eqref{eq:precision_endpoint_identities}, $\dot{\widetilde S}(1)=-2\ell \mathcal Z(1)<0$.

We next show that $\nu(1)>N$.
Let $\bar y:=(1-\widetilde s)^{-1}\int_{\widetilde s}^1y\,\mathrm dx$.
We compare $x\nu$ and $\varphi$ with the solutions $R_0$ and $\varphi_0$ obtained
by replacing $y$ with $\bar y$ in their equations. Thus
\[
    xR_0'=\bar y(x-\widetilde s-R_0)-R_0,\quad R_0(\widetilde s)=0,\qquad
    x\varphi_0'=(1+2\bar y)\varphi_0-1,\quad \varphi_0(1)=0.
\]
Set $N_0:=\bar y\int_{\widetilde s}^1\varphi_0\,\mathrm dx$, $d(x):=x-\widetilde s-R_0(x)$ and
$\Psi(x):=\exp(-\int_x^1 y(z)\,\mathrm dz/z)$.
Let $\omega$ solve $x\omega'=\bar y-2(1+\bar y)\omega$ with $\omega(\widetilde s)=0$.
By \eqref{eq:comparison_system},
\[
    \bigl[x\Psi\,(x\nu-R_0)\bigr]'=(y-\bar y)\Psi d,\qquad
    \bigl[x\omega\,(\varphi-\varphi_0)\bigr]'=\bar y(\varphi-\varphi_0)+2\omega(y-\bar y)\varphi.
\]
Integrating and using $\Psi(1)=1$, $\nu(\widetilde s)=R_0(\widetilde s)=\omega(\widetilde s)=0$
and $\varphi(1)=\varphi_0(1)=0$, we obtain
\[
    \nu(1)-R_0(1)=\int_{\widetilde s}^1(y-\bar y)\Psi d\,\mathrm dx,\qquad
    N-N_0=\int_{\widetilde s}^1(y-\bar y)\varphi(1-2\omega)\,\mathrm dx.
\]

From the equation for $R_0$, we obtain $xd'=2x-\widetilde s-(1+\bar y)d$.
Thus $xd''+(2+\bar y)d'=2$ with $d'(\widetilde s)=1$, so $d'>0$.
Since $d(\widetilde s)=0$ and $\Psi$ is positive and increasing, $\Psi d$ is increasing.
Differentiating the equation for $\varphi$ in \eqref{eq:comparison_system}
yields $x\varphi''=2y\varphi'+2y'\varphi$ with $\varphi'(1)=-1$.
Since $y'\varphi\geq0$, backward comparison implies $\varphi'<0$.
The equation for $\omega$ yields $0\leq\omega<\bar y/[2(1+\bar y)]<1/2$
and $\omega'>0$. Hence $\varphi(1-2\omega)$ is decreasing.
Since $y-\bar y$ is increasing and has zero integral, Chebyshev's integral
inequality implies $\nu(1)\geq R_0(1)$ and $N\leq N_0$.
Solving for $R_0$ and integrating by parts in $N_0$ using
$\varphi_0(x)=(1-x^{1+2\bar y})/(1+2\bar y)$, we obtain
\[
    \nu(1)\geq R_0(1)=\bar y\int_{\widetilde s}^1(x-\widetilde s)x^{\bar y}\,\mathrm dx
    >\bar y\int_{\widetilde s}^1(x-\widetilde s)x^{2\bar y}\,\mathrm dx=N_0\geq N.
\]

As $\widetilde S(0)=1$ and $\widetilde Q(0)=0$, \eqref{eq:public_pricing_compatibility} implies
$\dot{\widetilde A}(0)=\dot{\widetilde\lambda}(0)<0$. By joint continuity in time and precision, there exist $0<\widetilde\tau<1$
and $0<\widetilde\delta_d\leq\widetilde\varepsilon_{\mathrm{uni}}$ such that $\partial_{\widetilde\varepsilon}\widetilde A<0$
and $\partial_{\widetilde\varepsilon}\widetilde\lambda<0$ on $[0,\widetilde\tau]\times[0,\widetilde\delta_d]$ and
$\partial_{\widetilde\varepsilon} \widetilde S(1)<0$ on $[0,\widetilde\delta_d]$.
By the mean value theorem, we obtain the comparisons for $\widetilde A$, $\widetilde\lambda$ and $\widetilde S(1)$.
Since $\widetilde\lambda>0$, the strict comparison for
$\widetilde S(\widetilde t)$ on $(0,\widetilde\tau]$ follows by
integrating $\widetilde S'=-\widetilde\lambda^2$.
\end{proof}

\begin{proof}[Proof of Proposition~\ref{prop:weak_profits}]
Let $\widetilde\kappa_I,\widetilde\kappa_B>0$ be arbitrary.
We first show that $\dot{\widetilde G}_I,\dot{\widetilde J}_I<0$
and $\dot{\widetilde G}_B,\dot{\widetilde J}_B>0$.
Recall that $0<\widetilde\kappa_B\widetilde b^0\leq1$.
By \eqref{eq:precision_gap_variation},
$\dot{\widetilde Q}(\widetilde t)>0$ for $\widetilde t>0$.
Differentiating \eqref{eq:gross_trading_profits} and
\eqref{eq:net_trading_profits} at zero precision and using
$\widetilde Q^0\equiv0$ and \eqref{eq:precision_integrals}, we obtain
\begin{equation}
    \dot{\widetilde G}_B=\int_0^1 \widetilde b^0\dot{\widetilde Q}\,\mathrm d\widetilde t=\frac{N}{\ell}>0,\qquad
    \dot{\widetilde J}_B=\int_0^1(1-\widetilde\kappa_B\widetilde b^0/2)\widetilde b^0\dot{\widetilde Q}\,\mathrm d\widetilde t>0.
    \label{eq:back_runner_profit_variations}
\end{equation}

For the informed trader, $\widetilde A\widetilde S=\widetilde\lambda-\widetilde b\widetilde Q$ and
\eqref{eq:precision_endpoint_identities} imply
$\ell\dot{\widetilde G}_I=\ell \mathcal Z(1)-N=(\widetilde s\Pi-2N)/(2-\widetilde s)$.
To show that $\widetilde s\Pi<2N$, set $f(x):=(x-\widetilde s)B(x)$.
By \eqref{eq:comparison_system} and $B\leq c_0$,
\[
    xf'+(2+y)f-y(1-\widetilde s/x)=xB+(x-\widetilde s)(2c_0-B)>0.
\]
Since $f(\widetilde s)=\nu(\widetilde s)=0$, comparison yields
$\nu(x)<f(x)=(x-\widetilde s)B(x)$ for $x>\widetilde s$.
Hence $\widetilde s B+\nu<xB$ on $(\widetilde s,1]$, and \eqref{eq:precision_integrals} implies
$\widetilde s\Pi<2\widetilde s\int_{\widetilde s}^1 B\varphi\,\mathrm dx<2\int_{\widetilde s}^1 xB\varphi\,\mathrm dx=2N$.
Thus $\dot{\widetilde G}_I<0$.

Differentiating \eqref{eq:net_trading_profits} using
$\widetilde A^2\widetilde S=(\widetilde\lambda-\widetilde b\widetilde Q)^2/\widetilde S$ and $\dot{\widetilde S}=-2\ell \mathcal Z$, we obtain
\[
    \begin{aligned}
        \dot{\widetilde J}_I&=\int_0^1\big[(1-\widetilde\kappa_I\widetilde A^0)(\mathcal Z'-\widetilde b^0\dot{\widetilde Q})
                        -\widetilde\kappa_I\ell(\widetilde A^0)^2\mathcal Z\big]\,\mathrm d\widetilde t\\
        &=-\int_0^1(1-\widetilde\kappa_I\widetilde A^0)\widetilde b^0\dot{\widetilde Q}\,\mathrm d\widetilde t<0.
    \end{aligned}
\]
For the second equality, we integrate by parts using
$(\widetilde A^0)'=\ell(\widetilde A^0)^2$, $\mathcal Z(0)=0$ and
$\widetilde\kappa_I\widetilde A^0(1)=1$.
The inequality is strict since $\widetilde\kappa_I\widetilde A^0=\widetilde s/\widetilde S^0<1$
on $[0,1)$. By continuity, the signs of all four derivatives
remain unchanged on $[0,\widetilde\delta_p]$ for some
$0<\widetilde\delta_p\leq\widetilde\varepsilon_{\mathrm{uni}}$.

For the comparison with zero precision, take any regular solution
covered by Theorem~\ref{thm:market_equilibrium_existence}
with $0<\widetilde\varepsilon\leq\widetilde\varepsilon_*$.
To bound $\widetilde J_I$ from above, set $X:=\widetilde A\widetilde S$ and
$V_*(\widetilde t):=1-\int_0^{\widetilde t} X(u)^2\,\mathrm du$.
For $\widetilde t>0$, Proposition~\ref{prop:coefficient_existence} implies that
$\widetilde\lambda(\widetilde t)=X(\widetilde t)+\widetilde b(\widetilde t)
\widetilde Q(\widetilde t)>X(\widetilde t)>0$.
Hence $V_*(\widetilde t)>\widetilde S(\widetilde t)>0$.
By \eqref{eq:gross_trading_profits} and the Cauchy--Schwarz inequality,
$\widetilde G_I^2=(\int_0^1X\,\mathrm d\widetilde t)^2
\leq\int_0^1X^2\,\mathrm d\widetilde t<1$.
Using $V_*'=-X^2$, we obtain
\[
    \widetilde J_I=\widetilde G_I-\frac{\widetilde\kappa_I}{2}\int_0^1\frac{X^2}{\widetilde S}\,\mathrm d\widetilde t
    <\widetilde G_I+\frac{\widetilde\kappa_I}{2}\log V_*(1)
    \leq\widetilde G_I+\frac{\widetilde\kappa_I}{2}\log(1-\widetilde G_I^2).
\]
The function $g\mapsto g+\widetilde\kappa_I\log(1-g^2)/2$ is strictly
concave on $(0,1)$ and attains its maximum at $g=\ell$ since
$1-\ell^2=\widetilde\kappa_I\ell$.
At zero precision $X=\ell$
and $V_*=\widetilde S^0$, so the maximum equals $\widetilde J_I^0$.
\end{proof}

\begin{proof}[Proof of Proposition~\ref{prop:cost_use}]
Fix $\widetilde\kappa_I>0$ and $0<\widetilde\kappa_B^{(1)}<\widetilde\kappa_B^{(2)}$.
We consider sufficiently small $\widetilde\varepsilon\geq0$
within the common uniqueness range of
Proposition~\ref{prop:coefficient_uniqueness}.
We first show that $\dot{\widetilde Q}^{(1)}(\widetilde t)
<\dot{\widetilde Q}^{(2)}(\widetilde t)$ for $0<\widetilde t\leq1$.
By \eqref{eq:zero_precision_coefficients}, $\ell$ and $\widetilde A^0$ are independent
of $\widetilde\kappa_B$. For $j=1,2$, let $(\widetilde b_j,\widetilde H_j)$
denote $(\widetilde b^0,\widetilde H_B^0)$ evaluated at
$\widetilde\kappa_B=\widetilde\kappa_B^{(j)}$.
By \eqref{eq:zero_precision_compatibility} and
\eqref{eq:zero_precision_remaining_coefficients},
\[
    \widetilde b_j'=2\ell \widetilde A^0(\widetilde b_j-1/\widetilde\kappa_B^{(j)})+\ell \widetilde b_j^2,\qquad \widetilde b_j(1)=1/\widetilde\kappa_B^{(j)}.
\]
Since $1/\widetilde\kappa_B^{(1)}>1/\widetilde\kappa_B^{(2)}$, comparison backward from $\widetilde t=1$ yields $\widetilde b_1>\widetilde b_2$.

For $f\in C([0,1])$, let $q_f$ solve
$q_f'=\ell^2-2\ell(\widetilde A^0+f)q_f$, $q_f(0)=0$.
By \eqref{eq:precision_gap_variation},
$\dot{\widetilde Q}^{(j)}=q_{\widetilde b_j}$.
Since $\widetilde b_1>\widetilde b_2$ and
$q_f(\widetilde t)>0$ for $\widetilde t>0$,
forward comparison yields
$q_{\widetilde b_1}<q_{\widetilde b_2}$ on $(0,1]$.
For each $0<\widetilde\tau<1$,
$\min_{\widetilde t\in[\widetilde\tau,1]}(q_{\widetilde b_2}(\widetilde t)-q_{\widetilde b_1}(\widetilde t))>0$ by continuity.
Since the expansion $\widetilde Q^{(j)}=\widetilde\varepsilon q_{\widetilde b_j}+o(\widetilde\varepsilon)$ holds in the
supremum norm, there exists $\widetilde\delta_{\widetilde\tau}>0$ such that
$\widetilde Q^{(1)}(\widetilde t)<\widetilde Q^{(2)}(\widetilde t)$ for all $\widetilde t\in[\widetilde\tau,1]$ and
$0<\widetilde\varepsilon\leq\widetilde\delta_{\widetilde\tau}$.

To compare trading activity and net profits, set
\[
    E(f):=\int_0^1 f^2q_f\,\mathrm d\widetilde t,\qquad
    F_j(f):=\int_0^1(f-\widetilde\kappa_B^{(j)} f^2/2)q_f\,\mathrm d\widetilde t.
\]
For $j=1,2$, the derivative of
$\int_0^1(\widetilde b^{(j)})^2\widetilde Q^{(j)}\,\mathrm d\widetilde t$ at zero
precision is $E(\widetilde b_j)$ since $\widetilde Q^0\equiv0$. By
\eqref{eq:back_runner_profit_variations}, $\dot{\widetilde J}_B^{(j)}=F_j(\widetilde b_j)$.
By \eqref{eq:zero_precision_remaining_coefficients} and the equation for $q_f$,
$(\widetilde H_j q_f/2)'=\ell^2\widetilde H_j/2-(\widetilde\kappa_B^{(j)}\widetilde b_j^2/2+\ell \widetilde H_j f)q_f$.
Integrating with $\widetilde H_j(1)=q_f(0)=0$ and completing the square
using $\ell \widetilde H_j=1-\widetilde\kappa_B^{(j)}\widetilde b_j$, we obtain
\[
    F_j(f)=\frac{\ell^2}{2}\int_0^1 \widetilde H_j\,\mathrm d\widetilde t
    -\frac{\widetilde\kappa_B^{(j)}}{2}\int_0^1(f-\widetilde b_j)^2q_f\,\mathrm d\widetilde t.
\]
Since $\widetilde b_1>\widetilde b_2$ and $q_f>0$ on $(0,1]$,
we have $F_1(\widetilde b_1)>F_1(\widetilde b_2)$ and
$F_2(\widetilde b_2)>F_2(\widetilde b_1)$.
Adding these inequalities and using
$F_1(f)-F_2(f)
=(\widetilde\kappa_B^{(2)}-\widetilde\kappa_B^{(1)})E(f)/2$,
we obtain $E(\widetilde b_1)>E(\widetilde b_2)$.
As $E(\widetilde b_2)>0$, we also have
$F_1(\widetilde b_1)>F_1(\widetilde b_2)>F_2(\widetilde b_2)$.
Since $\widetilde J_B^{(j)}$ and
$\int_0^1(\widetilde b^{(j)})^2\widetilde Q^{(j)}
\,\mathrm d\widetilde t$ vanish at zero precision for $j=1,2$,
the strict inequalities between their derivatives imply that
there exists $\widetilde\delta_c>0$ such that, for all
$0<\widetilde\varepsilon\leq\widetilde\delta_c$,
\[
    \widetilde J_B^{(1)}>\widetilde J_B^{(2)},\qquad
    \int_0^1(\widetilde b^{(1)})^2\widetilde Q^{(1)}
    \,\mathrm d\widetilde t
    >
    \int_0^1(\widetilde b^{(2)})^2\widetilde Q^{(2)}
    \,\mathrm d\widetilde t. \qedhere
\]
\end{proof}

\end{document}